\pdfoutput=1
\PassOptionsToPackage{dvipsnames}{xcolor}
\documentclass[a4paper,11pt]{article}
\usepackage{amsmath,amssymb,amsfonts}

\usepackage{jheppub}
\usepackage{dsfont}
\usepackage{graphicx}
\usepackage[dvipsnames]{xcolor}

\usepackage[latin,safe]{armtex}
\providecommand{\kq}{\mtarmken}
\providecommand{\Kq}{\mtArmken}
\providecommand{\xiD}{\xi_{\text{1D}}}

\newcommand{\dif}{\mathrm{d}}
\newcommand{\dlog}{\operatorname{dlog}}
\newcommand{\Km}{\operatorname{Km}}
\renewcommand{\Im}{\operatorname{Im}}
\newcommand{\uhat}{\hat u}

\renewcommand{\afterTocRuleSpace}{\clearpage}

\title{Single-valued iterated K3 integrals and double-copy of spectra in lower-dimensional Fishnet Theories}
\author[]{Mehregan Doroudiani,${}^{\mathcal{C}}$}
\author[]{\"Omer G\"urdo\u{g}an,${}^{\mathcal{C}}$}
\author[]{Julius Julius${}^{\mathcal{D}}$}
\affiliation[]{${}^{\mathcal{C}}$School of Physics and Astronomy, University of Southampton,
Highfield, Southampton SO17 1BJ, United Kingdom}
\affiliation[]{${}^{\mathcal{D}}$Laboratoire de Physique de l'\'Ecole Normale Sup\'erieure,
Universit\'e Paris Sciences et Lettres, Centre National de la Recherche
Scientifique, Sorbonne Universit\'e, Universit\'e Paris Cit\'e,
24 rue Lhomond, 75005 Paris, France}
\emailAdd{m.doroudiani@soton.ac.uk}
\emailAdd{o.c.gurdogan@soton.ac.uk}
\emailAdd{julius.julius@phys.ens.fr}
\abstract{We study the anomalous dimensions of length-three operators in one- and two-dimensional Fishnet Models
  by solving the relevant Quantum Spectral Curve analytically. Our results are exact for certain operators and perturbative in the coupling for others. In perturbative cases, the  solutions for the Baxter equation and the anomalous dimensions they produce are described in terms of ``K3 iterated integrals'' after the underlying geometry of the problem which we identify. We show that anomalous dimensions in two-dimensional Fishnet Theories are particular double-copy-like pairings in the one-dimensional spectrum. This double-copy pairing realises the single-valued map from the one-dimensional spectrum to the two-dimensional one, giving us a natural construction of the latter in terms of single-valued K3 iterated integrals.
  }

\begin{document}

\maketitle

\section{Introduction}
\label{sec:introduction}
Observables in Quantum Field Theory exhibit much more structure than
is apparent in established first principles, such as Lagrangians or
Feynman integrals. A key step in describing Quantum Field Theory (QFT)
through the properties of its observables is to understand the
geometry that characterises them, and in particular determines what kind of
a period a given observable is~\cite{KontsevichZagier2001,Brown2017CosmicGalois,Bourjaily2022BeyondMPL,Weinzierl2022Feynman,BrownSchnetz2012}.

Such a geometrical picture has a number of benefits. One can often
write bases for the spaces of numbers or functions that one expects
in the results, which is the basis of the symbol bootstrap approach~\cite{Goncharov2010Classical,Dixon2011Hexagon,CaronHuot2020Steinmann} that
circumvents often impossible calculations involving Feynman
integrals. More importantly, with control of the underlying geometry
of the periods, one can uplift them to their motivic versions~\cite{Brown2015MotivicPeriods,Brown2017CosmicGalois,Goncharov2005Galois}. This
endows observables with new algebraic structures. It is only in the
light of such structures that one can express otherwise hidden
properties of observables. This is a broad phenomenon, and examples
include the motivic constraints on the space of periods in
$\phi^4$ theory~\cite{PanzerSchnetz2017Coaction}, and the motivic structures observed in the
four-dimensional bi-scalar Fishnet Model~\cite{Gurdogan2021CosmicWheels}.

It is by now well known that four-dimensional observables at low loop
orders are typically expressed in terms of iterated integrals on the
moduli space of punctured Riemann spheres~\cite{Brown2009ModuliSpaces}. Such integrals yield
Hyperlogarithms and Multiple Zeta Values (MZVs) as their special values, and
motivic versions of these are the best established example of this
approach~\cite{Brown2012MixedTate,Brown2012Decomposition}. It is also well known that hyperlogarithms are not enough to
express observables in QFT, and generalisations that are broadly
described as hyperelliptic periods begin to show up as more and more
computations become available~\cite{Bourjaily2022BeyondMPL,Weinzierl2022Feynman,Bourjaily2019BoundedCollection}. Scattering amplitudes with high
multiplicities or internal masses~\cite{Bourjaily2018EllipticDoubleBox}, Feynman integrals with external
masses~\cite{BlochKerrVanhove2015}, or correlators in two-dimensional Fishnet Models~\cite{DuhrEtAl2023,DuhrEtAl2024BassoDixon} are a few
settings where such less-understood periods show up.

Integrable QFTs are period factories in the sense
that  it is possible to generate a vast
amount of analytic data, provided that one has the tools to solve the
equations that describe integrable systems, such as Baxter finite
difference equations
(FDE)~\cite{GromovKazakovLeurentVolin2014,GromovKazakovLeurentVolin2015,Kazakov2018QSCReview}. Four-dimensional
maximally supersymmetric Yang--Mills (MSYM) and the Fishnet Models are
prime examples for such models where it is, for example, well
understood that one obtains MZVs by solving the Quantum Spectral Curve
(QSC) perturbatively~\cite{MarboeVolin2015,Grabner2018}. The
bi-scalar Fishnet Theories are integrable theories with conformal
observables whose planar Feynman graphs are regular square
lattices. The integrability of fishnet graphs dates back to earlier
work of Zamolodchikov~\cite{Zamolodchikov1980}. In four dimensions
they arise as a double-scaling limit of the $\gamma$-deformed
$\mathcal N=4$ super Yang--Mills
theory~\cite{GurdoganKazakov2016,SiegWilhelm2016,CaetanoGurdoganKazakov2018,Grabner2018},
whose QSC gives their Baxter equations and
quantisation condition~\cite{Gromov2018Fishnet}, and they exist in any
dimension~\cite{KazakovOlivucci2018}.

Two-dimensional Fishnet Theories have an important role to play in
expanding the picture on periods in QFT. Already at low loop orders
they invoke periods that are much more complicated than iterated
integrals on the punctured
sphere~\cite{DuhrEtAl2023,DuhrEtAl2024BassoDixon,DerkachovKazakovOlivucci2019}. In
fact, as we show with this paper, they are an excellent lab to study
the iterated integrals of meromorphic modular forms of the $\Gamma(2)$
subgroup of the modular group, and their single-valued versions.  A
QSC for this model has been developed
in~\cite{Ekhammar2025,Bercini2026}, in fact with advantages over the
four-dimensional one such as better understanding of the origin of
quantisation conditions.  However, solving the QSC in two dimensions
analytically and perturbatively has not been straightforward because
of the requirement of new classes of functions.

In this paper we find this geometry in the QSC of
the length-three operators. We write the Q-functions as Mellin
transforms, and the Baxter equations become third-order differential
equations in Mellin space, as for the non-compact spin chains of
high-energy QCD~\cite{DerkachovKorchemskyKotanskiManashov2002}. At
zero coupling the solutions are the periods of a family of Kummer K3
surfaces, products of two elliptic periods of the Legendre
curve~\cite{Doran2000}, and the perturbative corrections are iterated
integrals of these periods, with letters that, up to exact forms, can
be chosen as meromorphic modular forms for $\Gamma(2)$. Iterated
integrals of modular forms~\cite{Manin2006,Brown2014MMV} also describe
elliptic Feynman integrals~\cite{AdamsWeinzierl2018} and the
three-loop banana integral~\cite{BroedelEtAl2019Banana}, whose
geometry is a family of K3 surfaces~\cite{BlochKerrVanhove2015}. The
properties that define the Q-functions, their poles and their
asymptotic behaviour come from the endpoints of the Mellin
integral. Moreover we extract the values of the Q-functions that enter
the quantisation conditions from the endpoint which corresponds to the
location where the elliptic curve has a square period lattice.

For the states with vanishing transfer charges the Mellin densities
are hypergeometric functions for every value of the dimension, and we
find agreement with the equation found from the coordinate wave
function in ref.~\cite{Bercini2026}. The $m$-th weak-coupling
coefficient of these states is the $m$-th power of the leading
coefficient, which is rational or a rational multiple of $\pi^2$ times
the square of the K3 period at the square torus, times a polynomial in
$\log2$, even Dirichlet beta values and odd zeta values, and all these
numbers are single-valued periods. For five pairs of states with
non-zero transfer charges we obtain the Mellin densities at zero
coupling from the K3 periods by differential operators with rational
coefficients. This gives the leading anomalous dimension of these pairs
and, at spin three, the next coefficient in terms of two integrals of
products of K3 periods.

In addition to solving for the spectrum with two-dimensional
calculations, as
one of the main results of this paper we also show that the spectrum in two dimensions is a
single-valued pairing of the spectrum of the Fishnet Model in one dimension. The QSC for the one-dimensional
Fishnet Model is almost identical to that in two dimensions, the
difference being that half of the quantities and their respective
equations (the dotted versions) are absent. Furthermore the
quantisation conditions are more ad-hoc due to the lack of a natural
pairing of two sets of solutions. To demonstrate this ``double copy''-like
procedure, we provide examples where anomalous dimensions in one
dimension, evaluated with different parameters, combine to give single-valued
anomalous dimensions in two dimensions.

Whilst we advocate for tackling Baxter FDEs as ODEs through Mellin
transforms~\cite{DerkachovKorchemskyKotanskiManashov2002} for reasons
of both practicality and transparency on the geometry, we also present
how the four-dimensional perturbative
methods~\cite{LeurentVolin2013,MarboeVolin2015,Gurdogan2021CosmicWheels}
for solving them should be adapted to two dimensions. In particular we
identify the generalisation of Multiple Hurwitz Zeta Functions (also
known as the $\eta$ functions) that are suitable for solving the
Baxter FDEs for two dimensions, at least for length-3 operators.

The paper is organised as
follows. Section~\ref{sec:review-qsc-fishnet} reviews the QSC of the
one- and two-dimensional Fishnet Models.  Section~\ref{sec:mellin-approach} sets up
the two-dimensional problem in Mellin space.
Section~\ref{sec:solution-geometry} identifies the class of K3 forms
whose iterated integrals are used to describe perturbative solutions
to the Baxter ODE. In this section we also show that the values of the
Q-functions that enter the quantisation conditions can be read off from
the endpoint expansions of their Mellin
densities. Sections~\ref{sec:even-spectrum} and~\ref{sec:odd-spin}
apply the construction to the states with zero and with non-zero
transfer charge. We find that with zero charge it is possible to
obtain exact solutions for the Q-functions and the anomalous
dimensions. Finally Section~\ref{sec:even-spin-single-valuedness} discusses
single-valuedness and the pairing procedure of one-dimensional
observables to form two-dimensional ones.
Appendix~\ref{app:mellin-endpoints} deals with the regularisation procedure of the endpoint singularities of the Mellin integrals.
Appendix~\ref{sec:multiple-gamma-sums} describes the ``Multiple Gamma Sums'' that one would encounter if one solved the Baxter equation in $u$ space. This generalises the well-known $\eta$ functions that are used to solve the QSC in four dimensions.
Appendix~\ref{app:odd-mellin} contains calculational details related to Sections~\ref{sec:even-spectrum} and~\ref{sec:odd-spin}.

\section{Review of the QSC for one- and two-dimensional Fishnet Models}
\label{sec:review-qsc-fishnet}
In this section we review the QSC of the one- and two-dimensional bi-scalar
Fishnet Theories~\cite{KazakovOlivucci2018}, developed in two dimensions in \cite{Ekhammar2025,Bercini2026}. Instead of spelling out almost identical setups for one- or two-dimensional theories, we present them together and highlight the differences.

In both cases, the theory has two complex $N\times N$ matrix scalars $\phi_1$ and
$\phi_2$. In $D$ dimensions the single-trace Lagrangian is
\begin{equation}
 \mathcal L=N\operatorname{tr}\Bigl(\phi_1^\dagger(-\partial^2)^{D/4}\phi_1
   +\phi_2^\dagger(-\partial^2)^{D/4}\phi_2
   +(4\pi)^{D/2}\xi^2\phi_1^\dagger\phi_2^\dagger\phi_1\phi_2\Bigr)
 \label{eq:paper-lagrangian}
\end{equation}
in the conventions of these references, with $D=1,2$. We write $\xiD$ for
the 1D coupling~\cite{KazakovOlivucci2018}. The
scalars have dimension $D/4$, and the operator
$\operatorname{tr}(\phi_1^3)$ has dimension $3D/4$ at zero coupling.

We work in the planar limit at
fixed coupling and study the primary operators of length three, which are
schematically of the form~\cite{Ekhammar2025}
\begin{equation*}
 \partial^{\,n_\partial}\bar\partial^{\,n_{\bar\partial}}
 \operatorname{tr}\bigl(\phi_1^3\,
 (\phi_1\phi_1^\dagger)^{n_1}(\phi_2^\dagger\phi_2)^{n_2}\bigr),\qquad
 n_\partial,n_{\bar\partial},n_1,n_2=0,1,\ldots,
\end{equation*}
up to the order of the fields and the placement of derivatives. Here $\partial$ and $\bar\partial$ are
the holomorphic and antiholomorphic derivatives, which in one dimension
reduce to a single derivative, and the neutral pairs
$\phi_1\phi_1^\dagger$ and $\phi_2^\dagger\phi_2$ change only the free
dimension. In all these operators the number of fields $\phi_1$
exceeds the number of fields $\phi_1^\dagger$ by three. This
difference is the length of the operator, the number of sites of the
spin chain that describes it~\cite{Ekhammar2025}. The simplest of
these operators is the vacuum $\operatorname{tr}(\phi_1^3)$.

For these operators the QSC comprises one Baxter equation~\cite{Baxter1972} in 1D and two in 2D,
one for the undotted and one
for the dotted sector, and quantisation
conditions~\cite{Ekhammar2025}. The Q-functions are solutions of the
Baxter equations with power-like asymptotics at large $u$, and the
quantisation conditions glue the two sectors together in 2D, introduce the
coupling and select the single-trace operators. Following
ref.~\cite{Ekhammar2025}, we write the Baxter equation of the undotted
sector as
\begin{equation}
 (u-\tfrac{i}{4})^3q(u-i)-t(u)q(u)+(u+\tfrac{i}{4})^3q(u+i)=0,
 \label{eq:paper-baxter}
\end{equation}
where the transfer polynomial $t$, the eigenvalue of the transfer matrix of this sector, is
\begin{equation}
 t(u)=2u^3-\left(h(h-1)+\frac9{16}\right)u+c_{-1},
 \label{eq:paper-undotted-transfer}
\end{equation}
and $h$ is the conformal weight.

The Baxter equation is a second-order difference equation, so it has
two linearly independent solutions, and any other solution is a
combination of them with $i$-periodic coefficients. The dotted sector
has the same equation for $\dot q$, with a transfer polynomial
$\dot t$ in which the conformal weight $\dot h$ and the constant term
$\dot c_{-1}$ replace $h$ and $c_{-1}$. The constant terms $c_{-1}$
and $\dot c_{-1}$ are further conserved charges, and we will refer to
them as the transfer charges.

The conformal weights are related to the quantum-corrected dimension
$\Delta$ and the spin $S$ as
\begin{equation}
 h=\frac{\Delta-S}{2},\qquad \dot h=\frac{\Delta+S}{2}.
 \label{eq:paper-primary-dictionary}
\end{equation}
We write $\Delta=\Delta_0+\gamma$, where the free dimension $\Delta_0$ is
the value of $\Delta$ at zero coupling and $\gamma$ is the anomalous
dimension. It is convenient to parametrise both Baxter equations by
\begin{equation}
 d:=\Delta-\frac32-S=\Delta_0-\frac32-S+\gamma,
 \label{eq:paper-dimension-parameter}
\end{equation}
since in terms of $d$ the conformal weights are
\begin{equation}
 h=\frac34+\frac d2,\qquad
 \dot h=\frac34+\frac{d+2S}{2}.
 \label{eq:paper-weights-from-d}
\end{equation}
The dotted Baxter equation is therefore the undotted one with $d+2S$ in
place of $d$ and $\dot c_{-1}$ in place of $c_{-1}$. For the lowest
states studied here we have $\Delta_0=3/2+S$, and therefore $d=\gamma$.

In 1D the only Baxter equation is the undotted one, with the dimension of the operator
$\Delta_{\mathrm{1D}}$ and the transfer charge $c_{-1,\mathrm{1D}}$ in place of $h$
and $c_{-1}$. We also use the shorthand $d_{\mathrm{1D}}$ for the difference
$d_{\mathrm{1D}}:=2\Delta_{\mathrm{1D}}-3/2$.

For perturbative calculations throughout this paper we expand the
anomalous dimension in the coupling as
\begin{equation}
 \gamma=\sum_{m\geq1}\gamma_{6m}\xi^{6m},
 \label{eq:paper-anomalous-expansion}
\end{equation}
where the subscript records the power of $\xi$. We label states with vanishing
transfer charges with their free dimension $\Delta_0$ and spin $S$, and write their perturbative anomalous dimensions as $\gamma_{6m}(\Delta_0,S)$. States with non-zero
charges also carry the charge in the label (see
Section~\ref{sec:odd-spin}).

For each Baxter equation we choose two bases of solutions, one analytic
in the upper half-plane and one in the lower half-plane. We denote them
by $q_i^\downarrow$ and $q_i^\uparrow$, respectively, with $i=1,2$, and
by $\dot q_i^\downarrow$ and $\dot q_i^\uparrow$ in the dotted sector.
To distinguish them from their two-dimensional counterparts, we denote the solutions of the 1D Baxter equation by $\kq_i^\downarrow$ and $\kq_i^\uparrow$, using the Armenian letter $\kq$ (``ken'' or ``gen'').
The
possible poles of the Q-functions are at
\begin{equation}
 \begin{gathered}
 q_i^\downarrow,\ \dot q_i^\downarrow,\ \kq_i^\downarrow:\qquad u=-i(3/4+n),\\
 q_i^\uparrow,\ \dot q_i^\uparrow,\ \kq_i^\uparrow:\qquad u=i(3/4+n),
 \end{gathered}
 \qquad n=0,1,\ldots,
 \label{eq:paper-physical-pole-lattices}
\end{equation}
with order at most three. Furthermore, each solution is \emph{pure},
that is, its complete large-$u$ expansion is a single power of $u$ times
a series in integer inverse powers of $u$. The leading powers are
\begin{equation}
 (q_1,q_2)\sim(u^{h-3/4},u^{1/4-h}),\qquad
 (\dot q_1,\dot q_2)\sim(u^{\dot h-3/4},u^{1/4-\dot h}),
 \label{eq:paper-pure-asymptotics}
\end{equation}
where the powers are continued from positive real $u$ into the
half-plane in which the solution is analytic, and we normalise each
solution to unit leading coefficient. These conditions fix both
bases~\cite{Ekhammar2025}, and the two bases are related by periodic
connection matrices $\Omega$ and $\dot\Omega$,
\begin{equation}
 \begin{gathered}
 q_i^\uparrow=\Omega_i{}^j q_j^\downarrow,\qquad
 \dot q_i^\uparrow=\dot\Omega_i{}^j\dot q_j^\downarrow,\\
 \Omega(u+i)=\Omega(u),\qquad\dot\Omega(u+i)=\dot\Omega(u),
 \end{gathered}
 \label{eq:paper-connections}
\end{equation}
where repeated solution indices are summed.

\subsection{Quantisation conditions in 2D}
\label{sec:quantisation-2d}
The undotted and dotted sectors combine into the eigenvalue
$\mathbb Q_+$ of the Baxter Q-operator of ref.~\cite{Ekhammar2025},
which is defined as for the non-compact $SL(2,\mathbb C)$ spin chains of
high-energy QCD~\cite{DerkachovKorchemskyManashov2001}. This eigenvalue
has two representations~\cite{Ekhammar2025},
\begin{equation}
 \mathbb Q_+(u,\dot u)\propto
 q_1^\downarrow(u)\dot q_1^\uparrow(\dot u)+c\,q_2^\downarrow(u)\dot q_2^\uparrow(\dot u)
 =q_1^\uparrow(u)\dot q_1^\downarrow(\dot u)+c\,q_2^\uparrow(u)\dot q_2^\downarrow(\dot u),
 \label{eq:paper-q-operator}
\end{equation}
where $\dot u$ is the spectral parameter of the dotted sector and $c$ is
the gluing parameter, eventually fixed by quantisation. For the residue conditions we set $u=\dot u$, as allowed by the
constraint $u-\dot u\in i\mathbb Z$ on the spectral parameters, and write
$\mathbb Q_+(u)$. Requiring the two representations to agree for all allowed $u,\dot u$ is the
first quantisation condition~\cite{Ekhammar2025}. It glues the two
sectors together, and in components it gives the following gluing
equations,
\begin{equation}
 \begin{gathered}
 \Omega_1{}^1=\dot\Omega_1{}^1,\qquad
 \Omega_2{}^2=\dot\Omega_2{}^2,\\
 \Omega_1{}^2=c\,\dot\Omega_2{}^1,\qquad
 \dot\Omega_1{}^2=c\,\Omega_2{}^1.
 \end{gathered}
 \label{eq:paper-gluing-components}
\end{equation}

The other two quantisation conditions introduce the coupling and select
the single-trace operators~\cite{Ekhammar2025}. They involve the third-order poles of
$\mathbb Q_+$ at $u=\pm3i/4$. For a function $f$ with such a pole we denote the coefficient
of the pole by
\begin{equation}
 \langle f\rangle_\pm:=\lim_{\epsilon\to0}\epsilon^3f\bigl(\pm(3i/4-i\epsilon)\bigr),
 \label{eq:paper-pole-coefficient}
\end{equation}
and the two conditions read
\begin{equation}
 \xi^6=\frac{\langle\mathbb Q_+\rangle_+}{\mathbb Q_+(i/4)},\qquad
 U=\frac{\langle\mathbb Q_+\rangle_-}{\langle\mathbb Q_+\rangle_+}=1,
 \label{eq:paper-source-residues}
\end{equation}
where $U$ is the eigenvalue of the cyclic shift of the fields in the
trace. We will call the first relation the coupling condition,
since it is the only equation in which $\xi$ enters, and the second the
cyclicity condition. Together, the quantisation conditions fix the
transfer charges, the gluing parameter $c$ and the anomalous dimension as
functions of $\xi$.

\subsection{Quantisation conditions in 1D}
\label{sec:quantisation-1d}

In the 1D quantisation  there is no dotted sector to form a natural pairing with the undotted
one.
The 1D counterpart of $\mathbb Q_+$ in \eqref{eq:paper-q-operator} is the eigenvalue $\Kq$ (capital $\kq$) of a
Q-operator that is defined as for the non-compact $SL(2,\mathbb R)$ spin chain~\cite{KirchManashov2004}. This chain
has two Q-operators, and the Baxter equation couples them~\cite{KirchManashov2004}. We denote the eigenvalue of the
second one by $\widetilde{\Kq}$. Thus, $\Kq$ does not solve the Baxter equation \eqref{eq:paper-baxter} by itself,
and the two eigenvalues obey
\begin{equation}
 \begin{gathered}
 t(u)\,\Kq(u)=(u-\tfrac{i}{4})^3\,\widetilde{\Kq}(u-i)+(u+\tfrac{i}{4})^3\,\widetilde{\Kq}(u+i),\\
 t(u)\,\widetilde{\Kq}(u)=(u-\tfrac{i}{4})^3\,\Kq(u-i)+(u+\tfrac{i}{4})^3\,\Kq(u+i).
 \end{gathered}
 \label{eq:paper-1d-coupled}
\end{equation}
The sum $\Kq^+:=\Kq+\widetilde{\Kq}$ solves \eqref{eq:paper-baxter}. The difference $\Kq^-:=\Kq-\widetilde{\Kq}$
solves it with $-t$ in place of $t$, so that $e^{-\pi u}\Kq^-$ solves \eqref{eq:paper-baxter} as well. Both are
therefore combinations of $\kq_1^\downarrow$ and $\kq_2^\downarrow$,
\begin{equation}
 \begin{gathered}
 \Kq^\pm(u)=A_1^\pm(u)\,\kq_1^\downarrow(u)+A_2^\pm(u)\,\kq_2^\downarrow(u),\qquad
 A_j^\pm(u+i)=\pm A_j^\pm(u),\qquad j=1,2,\\
 \Kq=\tfrac12\bigl(\Kq^++\Kq^-\bigr),\qquad
 \widetilde{\Kq}=\tfrac12\bigl(\Kq^+-\Kq^-\bigr),
 \end{gathered}
 \label{eq:paper-1d-q-operator}
\end{equation}
where the coefficients $A_j^+$ are periodic and the coefficients $A_j^-$ antiperiodic. The four coefficients $A_j^\pm$
play the role that the dotted Q-functions and the gluing parameter have in \eqref{eq:paper-q-operator}.

The analytic properties of the two eigenvalues constrain these coefficients. The eigenvalues $\Kq$ and $\widetilde{\Kq}$ have poles only at $u=\pm i(3/4+n)$, $n=0,1,\ldots$, of order at most three. The eigenvalue $\Kq$ has poles of third
order at $u=\pm3i/4$, where $\widetilde{\Kq}$ is regular, and neither has a pole at $u=-i/4$. Accordingly, the
functions $A_j^\pm$ have poles only at $u\in3i/4+i\mathbb Z$, of order at most three. We also require that neither
$\Kq$ nor $\widetilde{\Kq}$ grows faster than a power of $u$ as $|\operatorname{Re}u|\to\infty$, as for
$\mathbb Q_+$ in 2D~\cite{Ekhammar2025}. These properties fix the coefficients up to two constants.

Then, we impose the quantisation conditions to obtain the spectrum.
The first is the coupling condition, the 1D counterpart of the first relation in \eqref{eq:paper-source-residues}:
\begin{equation}
 \xiD^6=\frac{\pi^{3/2}}8\frac{\langle\Kq\rangle_+}{\Kq(i/4)}.
 \label{eq:paper-1d-coupling}
\end{equation}

Next, we impose the cyclicity condition:
the eigenvalue $U$ of the cyclic shift of the fields in the trace is one. The Q-operator gives $U$ at two places~\cite{Ekhammar2025,KirchManashov2004}. We impose
\begin{equation}
 \frac{\langle\Kq\rangle_-}{\langle\Kq\rangle_+}=1,\qquad
 \frac{\Kq(-i/4)}{\Kq(i/4)}=1.
 \label{eq:paper-1d-cyclicity}
\end{equation}
Together with the coupling condition, this completes the
quantisation of
states with non-zero transfer charge.

At zero charge, $\Kq$ is even under $u\to-u$ and both relations in \eqref{eq:paper-1d-cyclicity} hold identically. We are still left with a
one-parameter family of solutions for $\Kq$ at every $\Delta_{\mathrm{1D}}$.
To fix a solution for $\Kq$, we expand the Q-operator one order further at its pole at $u=3i/4$, where its leading term is a multiple of the identity.
The first correction to the identity is an operator that acts on neighbouring sites. On the states with zero charge it is, up to an additive constant, minus one half of the Hamiltonian of the chain~\cite{KirchManashov2004}.
In addition to the pole at $u=3i/4$, its eigenvalue can be read off at
 $u=-i/4$.
 Here, the kernel of the Q-operator is a product of propagators and, by the star-triangle relation,
the same operator acts on it as a derivative with respect to $u$, up to a constant. Equating the two readings, we
get the third quantisation condition, which we call the energy condition~\cite{KirchManashov2004,DerkachovKorchemskyManashov2001}:
\begin{equation}
 \lim_{\epsilon\to0}\frac{d}{d\epsilon}\log\bigl[\epsilon^3\Kq(3i/4-i\epsilon)\bigr]
 =3\Bigl(\frac\pi2+2\log2\Bigr)+i\,\frac{\Kq'(-i/4)}{\Kq(-i/4)}.
 \label{eq:paper-1d-energy}
\end{equation}
Equation \eqref{eq:paper-1d-energy} is a quadratic equation on the one-parameter family, and its two roots give two states with zero charge (see Section~\ref{sec:even-exact-spectrum}).

\section{Mellin approach to the QSC}
\label{sec:mellin-approach}
\label{sec:scalar-geometry}
In this section we present an approach to the Baxter difference equations
such as \eqref{eq:paper-baxter} by considering the solutions $q(u)$ as
Mellin transforms of a Mellin density $Q(\omega)$. In practice this
results in a differential equation for $Q(\omega)$, which may be solved
more easily. A two-dimensional version of this transform turns the
Baxter equation of the non-compact spin chains of high-energy QCD into a
Fuchsian differential
equation~\cite{DerkachovKorchemskyKotanskiManashov2002}. The analytic
solutions of the Baxter equation of the length-two operators in terms of
the generalised hypergeometric function ${}_3F_2$ were derived in this
way~\cite{Ekhammar2025}. We find that this approach also describes the
algebraic and geometric properties of the solutions. In particular, the
two endpoints of the Mellin integral give the properties of
Section~\ref{sec:review-qsc-fishnet} that select the Q-functions, namely
their asymptotics and normalisation at $\omega=0$ and their poles at
$\omega=1$.

We parametrise the solutions as Mellin transforms,\footnote{The standard
Mellin transform would be an integration against $(1-\omega)^u$, but due to
the imaginary shifts in the Baxter equation we choose to call this a
Mellin transform.}
\begin{equation}
 q(u)=\int_0^1\dlog\omega\,(1-\omega)^{-iu-1/4}Q(\omega),
 \label{eq:paper-mellin-transform}
\end{equation}
where we call the functions $Q(\omega)$ \emph{Mellin densities}
associated to the Q-function $q(u)$. By using the property of the Mellin
transform
\begin{equation}
 p(u)q(u+i n)\longleftrightarrow
 (1-\omega)^n p\left(-i\left(\vartheta+n+\frac1\omega-\frac14\right)\right)Q(\omega),
 \label{eq:paper-mellin-rule}
\end{equation}
where $\vartheta:=(\omega-1)\partial_\omega$ is the Euler derivative in $1-\omega$, one
finds from the Baxter equation \eqref{eq:paper-baxter} the equation
$\mathcal L_{d,c_{-1}}Q=0$ for the Mellin density itself, with the
operator
\begin{equation}
 \mathcal L_{d,c_{-1}}:=\vartheta^3-(1-\omega)(\vartheta+\tfrac12)^3
 -\frac{1-\omega}{\omega}\left[\frac{d(d+1)}4
       \left(\vartheta+\frac1\omega-\frac14\right)-i c_{-1}\right]
 \label{eq:paper-joint-operator}
\end{equation}
and $d$ of \eqref{eq:paper-dimension-parameter}. Since the dotted Baxter
equation is the undotted one at $d+2S$ and $\dot c_{-1}$, its Mellin
densities obey $\mathcal L_{d+2S,\dot c_{-1}}Q=0$, and the 1D ones obey
\mbox{$\mathcal L_{d_{\mathrm{1D}},c_{-1,\mathrm{1D}}}Q=0$}. We note that for $d=c_{-1}=0$ the
Mellin density obeys the hypergeometric equation
\begin{equation}
 \mathcal L_0Q=0,\qquad
 \mathcal L_0:=\mathcal L_{0,0}=\vartheta^3-(1-\omega)(\vartheta+\tfrac12)^3,
 \label{eq:paper-free-geometric-operator}
\end{equation}
whose solutions are the K3 periods of Section~\ref{sec:solution-geometry}.

In principle the Q-functions $q(u)$ that solve the Baxter equation can be
found by performing the integral \eqref{eq:paper-mellin-transform}, but
the integrals may diverge at $\omega=0$. Therefore, in practice a
regularisation is needed, and we define a divergent integral by analytic
continuation in the exponent of $Q$ at $\omega=0$
(see Appendix~\ref{app:mellin-regularization}).

The Mellin transforms encode the large-$u$ asymptotics of the Q-functions
as well as their analytic structure. The large-$u$ behaviour is captured by applying Watson's lemma~\cite{DLMF} to
the behaviour of $Q(\omega)$ near $\omega=0$. Let $\rho$ be the exponent
that controls it,
\begin{equation*}
 Q(\omega)=\omega^\rho\left(1+\mathcal{O}(\omega)\right).
\end{equation*}
In the variable $y:=-\log(1-\omega)$ the endpoint $\omega=0$ is at $y=0$,
where the integrand of \eqref{eq:paper-mellin-transform} is
$e^{iuy}y^{\rho-1}(1+\mathcal O(y))$. For $\operatorname{Re}\rho>0$ and
$\operatorname{Im}u>0$ the transform of the leading term yields
\begin{gather}
 \int_0^\infty e^{iuy}y^{\rho-1}\,\dif y=\Gamma(\rho)(-iu)^{-\rho},
 \label{eq:paper-mellin-leading-watson}\\
 (-iu)^{-\rho}=e^{i\pi\rho/2}u^{-\rho},
 \label{eq:paper-mellin-leading-phase}
\end{gather}
on the branch continued from positive real $u$, with the subleading
terms in $\mathcal O(\omega)$ giving terms subleading at large $u$.
One gets the full asymptotic
large-$u$ expansion by applying it to every order of the expansion near
the endpoint $\omega=0$.

The exponents that can occur follow from the Mellin equation. Applying
the operator \eqref{eq:paper-joint-operator} to $\omega^\rho$,
multiplying by $\omega^{2-\rho}$ and setting $\omega=0$, one finds
the indicial equation at $\omega=0$,
\begin{equation}
 -(\rho-1)\left(\rho+\frac d2\right)\left(\rho-\frac{1+d}2\right)=0.
 \label{eq:paper-omega-one-indicial}
\end{equation}
For the undotted equation its two roots other than $\rho=1$ are
\begin{equation}
 \rho_1:=\frac34-h=-\frac d2,\qquad
 \rho_2:=h-\frac14=\frac{1+d}2,
 \label{eq:paper-mellin-endpoint-exponents}
\end{equation}
and the dotted and 1D ones follow with $h\to\dot h$ and
$h\to\Delta_{\mathrm{1D}}$. We will label the Mellin
densities by these exponents. By \eqref{eq:paper-mellin-leading-watson}
and \eqref{eq:paper-mellin-leading-phase}, the normalised transform of
a local solution with unit leading coefficient,
\begin{equation}
 \begin{gathered}
 Q_j(\omega)\sim\omega^{\rho_j},\qquad \omega\to0,\\
 q_j^\downarrow(u)=
 \frac{e^{-i\pi\rho_j/2}}{\Gamma(\rho_j)}
 \int_0^1\dlog\omega\,(1-\omega)^{-iu-1/4}Q_j(\omega),
 \end{gathered}
 \label{eq:paper-mellin-normalized-endpoint}
\end{equation}
is the pure solution $q_j^\downarrow\sim u^{-\rho_j}$ of
\eqref{eq:paper-pure-asymptotics}, with unit leading coefficient.

We can also extract the pole structure of $q(u)$ from $Q(\omega)$, at
the other endpoint $\omega=1$. There the indicial equation of
\eqref{eq:paper-joint-operator} has a triple root at zero, so the local
solutions are power series in $1-\omega$ times at most two powers of
$\log(1-\omega)$. The Mellin transform of each term,
\begin{equation}
 \int_0^1 \dif\omega\,
 (1-\omega)^{n-iu-1/4}\log^k(1-\omega)
 =\frac{(-1)^kk!}{(3/4+n-iu)^{k+1}},
 \label{eq:paper-general-cusp-poles}
\end{equation}
shows that the order of a pole is controlled by the power of
$\log(1-\omega)$. Therefore $q(u)$ has a string of poles of order at most
three at $u=-i(3/4+n)$, as required by
\eqref{eq:paper-physical-pole-lattices}.

The solutions $q_j^\uparrow$, analytic in the lower half-plane, follow
from $q_j^\downarrow$ by the reflection of ref.~\cite{Ekhammar2025}:
\begin{equation}
 q_j^\uparrow(u;d,c_{-1})=e^{i\pi\rho_j}\,q_j^\downarrow(-u;d,-c_{-1}),
 \qquad j=1,2.
 \label{eq:paper-charge-reflection}
\end{equation}
The phases $e^{i\pi\rho_j}$ cancel those acquired by the powers in
\eqref{eq:paper-pure-asymptotics} under $u\to-u$, and reversing the
charge ensures that the reflected function solves the Baxter equation
with the charge $c_{-1}$.

\section{K3 periods and their iterated integrals}
\label{sec:solution-geometry}

In this section we solve the Mellin equation with the periods of a family
of K3 surfaces. The solutions of the vacuum equation
\eqref{eq:paper-free-geometric-operator} are already such periods, and from
their behaviour at the endpoint $\omega=0$ we read off the values of the
Q-functions at $u=\pm i/4$ that enter the quantisation conditions. Away from the free vacuum we write the solutions as
iterated integrals of the K3 periods, expanding either around the vacuum
or around solutions that a rational map produces from the K3 periods.
The letters of these iterated integrals are built from Eisenstein series
of the group $\Gamma(2)$, and around the vacuum they can be chosen as
modular forms, up to exact forms.

\subsection{K3 periods at leading order}
\label{sec:free-elliptic-periods}

The leading-order vacuum equation $\mathcal{L}_0 Q=0$ is solved by products of two
complete elliptic integrals of the first kind~\cite{DLMF},
\begin{equation*}
  K(m)^2,\qquad K(m)K(1-m),\qquad K(1-m)^2,
\end{equation*}
where the elliptic integral $K$ is defined as
\begin{equation}
  K(m):=\int_0^{\pi/2}\frac{\dif\phi}{\sqrt{1-m \sin^2 \phi}},\qquad
  \omega = (1-2m)^2,\qquad 0<m<\frac12,
  \label{eq:paper-omega-modulus}
\end{equation}
and $m$ is the modulus of the Legendre family of elliptic curves
\begin{equation}
  E_m:\qquad y^2 =x(x-1)(x-m).
  \label{eq:paper-geometric-kummer}
\end{equation}
The solution that is analytic at $\omega=1$ and normalised to 1 at that point is given by Clausen's formula~\cite{Clausen1828,DLMF}, namely,
\begin{equation}
 H(\omega):={}_3F_2\!\left(\begin{matrix}\tfrac12,\tfrac12,\tfrac12\\1,1\end{matrix};1-\omega\right)
 =\sum_{n\geq0}\frac{(\tfrac12)_n^3}{(n!)^3}(1-\omega)^n
 =\left(\frac{2}{\pi}K(m)\right)^2,
 \label{eq:paper-clausen}
\end{equation}
where $(x)_n:=\Gamma(x+n)/\Gamma(x)$ is the rising factorial. With the
ratio of periods
\begin{equation}
  \tau:=i\frac{K(1-m)}{K(m)},
 \label{eq:paper-periods}
\end{equation}
the same solution space is spanned by
\begin{equation}
  H,\qquad i\pi\tau H,\qquad \frac{(i\pi\tau)^2}{2}H,
  \label{eq:solutionbasish}
\end{equation}
which contain no, one and two powers of $\log(1-\omega)$ at $\omega=1$, respectively.

The products of elliptic integrals have a geometric origin. The Kummer
surface $X_m=\Km(E_m\times E_m)$ is built from two copies of the curve
\eqref{eq:paper-geometric-kummer}~\cite{Huybrechts2016,ClingherDoran2007}.
In $X_m$ each point of the product is identified with its image under the
simultaneous sign reversal $(y_1,y_2)\to(-y_1,-y_2)$. The resulting
surface has sixteen singular points, which are blown up by replacing each
with a Riemann sphere. This gives a K3 surface with the nowhere vanishing holomorphic two-form
\begin{equation*}
  \frac{\dif x_1}{y_1}\wedge\frac{\dif x_2}{y_2}.
\end{equation*}
Its periods, the integrals over closed two-dimensional cycles, follow from
those of the curve,
\begin{equation*}
  \oint_A\frac{\dif x}{y} = 4K(m),\qquad
  \oint_B\frac{\dif x}{y} = 4\tau K(m),
\end{equation*}
with $A$ a closed loop around the cut $[0,m]$ and $B$ a loop around
$[m,1]$. On the pushforwards of the product cycles $A\times A$, $A\times B$ and $B\times B$ the two-form has the periods $16K(m)^2$, $16\tau K(m)^2$ and
$16\tau^2K(m)^2$, and these span the solutions of the vacuum equation.
The vacuum equation is therefore the Picard--Fuchs equation of the K3
surface, the differential equation satisfied by its periods. As for other
families of K3 surfaces of this type~\cite{Doran2000}, it is the
``symmetric square'' of the second-order equation for the periods of
$E_m$, the third-order equation solved by the products of two solutions
of the second-order one. Dividing both periods of $E_m$ by the first, we
can write the curve as the torus
\begin{equation}
 E_m\simeq\mathbb C/(\mathbb Z+\tau\mathbb Z).
 \label{eq:paper-elliptic-torus}
\end{equation}
K3 surfaces have appeared in quantum field theory before, in the point
counts of graph hypersurfaces in $\phi^4$ theory~\cite{BrownSchnetz2012}
and as the geometry of the three-loop banana
integral~\cite{BlochKerrVanhove2015}.

The endpoint $\omega=0$ of the Mellin integral corresponds to the point
$m=1/2$, where $\tau=i$ and the torus \eqref{eq:paper-elliptic-torus} is
square. There
\begin{equation}
 \begin{gathered}
 K(1/2)=\frac{\Gamma(1/4)^2}{4\sqrt\pi},\qquad
 H(0)=\left(\frac{2K(1/2)}{\pi}\right)^2=\frac{\Gamma(1/4)^4}{4\pi^3},\\
 F(1/2):=\pi^{3/2}H(0)=\frac{4K(1/2)^2}{\sqrt\pi}
       =\frac{\pi^{5/2}}{\Gamma(3/4)^4}.
 \end{gathered}
 \label{eq:paper-cm-period}
\end{equation}
We express the values of the Q-functions through $F(1/2)$, which is also
the value at $1/2$ of the Multiple Gamma Sum $\mathcal G_g$ of
\eqref{eq:paper-dixon}.

Since we read off the values of the Q-functions at $\omega=0$, in
Section~\ref{sec:charged-values}, we also need the solutions with
definite exponents there. At $d=0$ the exponents
\eqref{eq:paper-mellin-endpoint-exponents} are $\rho_1=0$ and
$\rho_2=1/2$, and the third root of \eqref{eq:paper-omega-one-indicial} is
$1$. We choose K3 periods with these exponents and leading coefficient one,
and mark them with the superscript $(0)$ for zero
coupling. For the three solutions we have
\begin{equation}
    \begin{aligned}[b]
    Q_1^{(0)}(\omega)&=\frac{(K(m)+K(1-m))^2}{4K(1/2)^2}=1+\frac{\omega}{4}+O(\omega^2)\,,\\
    Q_2^{(0)}(\omega)&=\frac{K(1-m)^2-K(m)^2}{\pi}=\sqrt\omega\,\bigl(1+O(\omega)\bigr)\,,\\
    Q_3^{(0)}(\omega)&=\frac{4K(1/2)^2}{\pi^2}\bigl(K(m)-K(1-m)\bigr)^2=\omega+O(\omega^2)\,,
    \end{aligned}
    \label{eq:paper-vacuum-free-periods}
\end{equation}
where we noted their behaviour near $\omega=0$ as it will be relevant for quantisation.

These solutions \eqref{eq:paper-vacuum-free-periods} are related to the basis of solutions (\ref{eq:solutionbasish}) through $H=4K(m)^2/\pi^2$ and $i\pi\tau=-\pi K(1-m)/K(m)$ as:
\begin{equation}
 \begin{aligned}[b]
 \pi^{3/2}H&=F(1/2)\,Q_1^{(0)}-2\sqrt\pi\,Q_2^{(0)}
            +\frac{\pi}{F(1/2)}\,Q_3^{(0)},\\
 \pi^{3/2}\,i\pi\tau H&=-\pi F(1/2)\,Q_1^{(0)}
            +\frac{\pi^2}{F(1/2)}\,Q_3^{(0)},\\
 \pi^{3/2}\,\frac{(i\pi\tau)^2}2H&=\frac{\pi^2F(1/2)}2\,Q_1^{(0)}
            +\pi^{5/2}\,Q_2^{(0)}+\frac{\pi^3}{2F(1/2)}\,Q_3^{(0)}.
 \end{aligned}
 \label{eq:paper-charged-cusp-decomposition}
\end{equation}

\subsection{The values at \texorpdfstring{$u=\pm i/4$}{u=+-i/4} from the endpoint \texorpdfstring{$\omega=0$}{omega=0}}
\label{sec:charged-values}

The coupling condition \eqref{eq:paper-source-residues} requires the evaluation of Q-functions at the regular point $u=i/4$ and near the pole $u=3i/4$. The coefficient of the pole is encoded in the expansion of the Mellin density at $\omega=1$, by the identity \eqref{eq:paper-general-cusp-poles}. By the reflection
\eqref{eq:paper-charge-reflection}, the values of $q^\uparrow$ at $u=i/4$
are those of $q^\downarrow$ at $u=-i/4$ with the charge reversed and the
reflection phase included. We read the latter off at the
other endpoint $\omega=0$ as we describe here. For a solution $q$ given by a Mellin transform
\eqref{eq:paper-mellin-transform}, the generating function of the
differences of its values at the points $u=i(n-1/4)$ is a Mellin
integral,
\begin{equation}
 \mathcal N_q(\omega)
 :=\sum_{n\geq0}\Bigl(q\bigl(i(n-\tfrac14)\bigr)
                     -q\bigl(i(n+\tfrac34)\bigr)\Bigr)(1-\omega)^n
 =\int_0^1\frac{\dif\omega'}{\sqrt{1-\omega'}}
       \frac{Q_q(\omega')}{\omega+(1-\omega)\omega'},
 \label{eq:paper-charged-cauchy}
\end{equation}
where $Q_q$ is the Mellin density of $q$, with the phase and the Gamma
factor of the normalised transform \eqref{eq:paper-mellin-normalized-endpoint}
included. If $q$ solves the Baxter equation with the parameter $d$ and the
charge $c_{-1}$, then $\mathcal N_q$ solves the Mellin equation with the
opposite charge and a source proportional to $q(-i/4)$
(Appendix~\ref{app:charged-cauchy}),
\begin{equation}
 \mathcal L_{d,-c_{-1}}\bigl(\mathcal N_q-q(-i/4)\bigr)
 =\frac{1-\omega}{8}\,q(-i/4).
 \label{eq:paper-charged-cauchy-source}
\end{equation}
The sources of $q_1^\downarrow$ and $q_2^\downarrow$ cancel in the
combination
\begin{equation}
 q_1^\downarrow(-i/4)\,\mathcal N_{q_2^\downarrow}
 -q_2^\downarrow(-i/4)\,\mathcal N_{q_1^\downarrow}
 =(d+1/2)e^{-i\pi/4}\,Q_{\rm reg},
 \label{eq:paper-charged-cauchy-regular}
\end{equation}
where $Q_{\rm reg}$ is the solution of $\mathcal L_{d,-c_{-1}}Q=0$ that is
analytic at $\omega=1$, normalised by $Q_{\rm reg}(1)=\pi^{3/2}$. We solve this equation near
$\omega=0$, where it has the form
\begin{equation}
 Q_{\rm reg}(\omega)=\alpha_{\rm g}\omega^{-d/2}\bigl(1+O(\omega)\bigr)
 +\alpha_{\rm d}\omega^{(1+d)/2}\bigl(1+O(\omega)\bigr)
 +\bigl(\text{analytic at }\omega=0\bigr),
 \label{eq:paper-charged-growing-amplitude}
\end{equation}
with the coefficient $\alpha_{\rm g}$ of the growing power and
$\alpha_{\rm d}$ of the decaying power. Their exponents are $\rho_1$ and
$\rho_2$ of \eqref{eq:paper-mellin-endpoint-exponents} and are fixed by
$d$, so $Q_{\rm reg}$ enters the values only through $\alpha_{\rm g}$ and
$\alpha_{\rm d}$. On the left-hand side of
\eqref{eq:paper-charged-cauchy-regular} these powers come from the
endpoint $\omega'=0$ of the integral in \eqref{eq:paper-charged-cauchy},
where Euler's beta integral applies. Matching the two sides gives the values
(Appendix~\ref{app:charged-cauchy})
\begin{equation}
 \begin{gathered}
 q_2^\downarrow(-i/4)=\frac{(d+1/2)e^{-i\pi/4}}
                          {e^{i\pi d/4}\Gamma(1+d/2)}\,\alpha_{\rm g},\\
 q_1^\downarrow(-i/4)=-\frac{(d+1/2)e^{-i\pi/4}}
                     {e^{-i\pi(1+d)/4}\Gamma\bigl((1-d)/2\bigr)}\,\alpha_{\rm d}.
 \end{gathered}
 \label{eq:paper-charged-cauchy-amplitudes}
\end{equation}

For the vacuum at zero coupling, $d=c_{-1}=0$, the regular solution is the
K3 period itself, $Q_{\rm reg}=\pi^{3/2}H$. Its decomposition
\eqref{eq:paper-charged-cusp-decomposition} gives $\alpha_{\rm g}=F(1/2)$,
its value at $\omega=0$, and $\alpha_{\rm d}=-2\sqrt\pi$, its coefficient
of $\sqrt\omega$. With \eqref{eq:paper-charged-cauchy-amplitudes} we
find
\begin{equation}
 q_1^\downarrow(-i/4)\big|_{\xi=0}=1,\qquad
 q_2^\downarrow(-i/4)\big|_{\xi=0}=\frac{e^{-i\pi/4}}{2}F(1/2).
 \label{eq:paper-vacuum-value-k3}
\end{equation}
The second value is the K3 period $H$ at $\omega=0$ times
$e^{-i\pi/4}\pi^{3/2}/2$.

\subsection{Iterated integrals around the free vacuum solution}
\label{sec:iterated-k3-periods}

Away from zero coupling we expand the
solutions of the Mellin equation $\mathcal L_{d,c_{-1}}Q=0$, for small $d$ and $c_{-1}$, in the basis
of K3 periods. The Mellin equation can be written as a system of
first-order equations, resembling a Knizhnik--Zamolodchikov (KZ) equation
with a connection built from the K3 periods. Its solutions are
iterated integrals of K3 periods, and the values at $u=-i/4$ follow from
them at $\omega=0$. To cast the equation in this form we define the
matrix of the K3 periods and their Euler derivatives,
\begin{equation}
  \Phi(\omega):=
  \left(
  \begin{array}{rrr}
 H&i\pi\tau H&(i\pi\tau)^2H/2\\
 \vartheta H&\vartheta(i\pi\tau H)&
                         \vartheta((i\pi\tau)^2H/2)\\
 \vartheta^2 H&\vartheta^2(i\pi\tau H)&
                         \vartheta^2((i\pi\tau)^2H/2)
 \end{array}\right).
 \label{eq:paper-geometric-period-matrix}
\end{equation}
Upon a change of basis through the matrix $\Phi$,
\begin{equation*}
  \left(
  \begin{array}{r}
    Q\\
    \vartheta Q\\
    \vartheta^2 Q
  \end{array}\right)
  =\Phi\,\mathbf f,
\end{equation*}
with coefficients $\mathbf f$ that are constant at $d=c_{-1}=0$, the Mellin
equation $\mathcal L_{d,c_{-1}}Q=0$ becomes the first-order system
\begin{equation}
 \dif\mathbf f=\mathcal A\mathbf f
 \label{eq:paper-geometric-connection}
\end{equation}
with the connection
\begin{equation}
 \mathcal A(\omega;\xi):=-\frac{\dif\omega}{\omega^2}\,
 \Phi^{-1}
 \left(
 \begin{array}{ccc}
 0&0&0\\0&0&0\\
 \dfrac{d(d+1)}4
       \left(\dfrac1\omega-\dfrac14\right)-i c_{-1}
       &\dfrac{d(d+1)}4&0
 \end{array}\right)\Phi,
 \label{eq:paper-geometric-connection-form}
\end{equation}
in which the matrix between $\Phi^{-1}$ and $\Phi$ collects the terms of
\eqref{eq:paper-joint-operator} with $d$ and $c_{-1}$. The period matrix $\Phi$ is multi-valued on the punctured $\omega$-sphere.
On its universal cover the solutions of \eqref{eq:paper-geometric-connection} can be written as formal
iterated integrals of $\mathcal{A}$,
\begin{equation}
 \mathbf f(\omega;\xi)=\Bigg(\mathds 1+
   \int_{\omega_0}^{\omega}\mathcal A(\omega_1;\xi)
   +\int_{\omega_0}^{\omega}\mathcal A(\omega_1;\xi)
           \int_{\omega_0}^{\omega_1}\mathcal A(\omega_2;\xi)
   +\cdots\Bigg)\mathbf f(\omega_0;\xi),
 \label{eq:paper-geometric-iterated-transport}
\end{equation}
with a base point $\omega_0$. We take $\omega_0=1$, where the entries of
$\mathcal A$ have at most logarithmic singularities. The
regular solution, which is analytic at $\omega=1$, has $\mathbf f(1)=(\pi^{3/2},0,0)^{\top}$.

The
solution of the Mellin equation is the first entry of $\Phi\mathbf f$. In
terms of the components $f_1$, $f_2$, $f_3$ of $\mathbf f$,
\begin{equation}
 Q=H f_1+i\pi\tau H f_2+\frac{(i\pi\tau)^2}2H f_3 .
 \label{eq:paper-geometric-solution}
\end{equation}
The series \eqref{eq:paper-geometric-iterated-transport} is an expansion
in powers of $d(d+1)/4$ and $c_{-1}$. When both are of order $\xi^6$, as
for the undotted Baxter equation of Section~\ref{sec:odd-spin}, each order in $\xi^6$ needs only
finitely many of its terms. For the corresponding dotted equation
$\mathcal L_{d+2S,\dot c_{-1}}Q=0$ they are not small, all terms
contribute, and in Section~\ref{sec:iterated-away-vacuum} we expand
around other solutions instead.

Only the last row of the matrix in
\eqref{eq:paper-geometric-connection-form} is non-zero, so $\mathcal A$ is
the last column of $\Phi^{-1}$ times a row, a combination of the first two
rows of $\Phi$. With $\det\Phi=\omega^{-3/2}$ and the derivative of
the ratio of periods,
\begin{equation}
 i\pi\,\vartheta\tau=\frac{1}{\sqrt\omega\,H},
 \label{eq:paper-tau-derivative}
\end{equation}
this column is $\omega$ times a column of K3 periods, and the
connection is a matrix of rank one,
\begin{equation}
 \mathcal A=-\dlog\omega
 \begin{pmatrix}(i\pi\tau)^2H/2\\-i\pi\tau H\\H\end{pmatrix}
 \left(\frac{d(d+1)}4\left(\frac1\omega-\frac14
       +\vartheta\right)-ic_{-1}\right)
 \begin{pmatrix}H&i\pi\tau H&(i\pi\tau)^2H/2\end{pmatrix}.
 \label{eq:paper-geometric-rank-one}
\end{equation}
The row in the last factor of (\ref{eq:paper-geometric-rank-one}) is the first row of $\Phi$, and the operator that precedes it acts
on each of its three periods. An entry of $\mathcal A$ is thus a product of two K3
periods, one from the column and one from the row, and the second may be
differentiated. In the last row and the first column, for example, it is
\begin{equation}
 \mathcal A_{31}=-H^2\dlog\omega\left[
 \frac{d(d+1)}4\left(\frac1\omega-\frac14+\frac{\vartheta H}{H}\right)
 -ic_{-1}\right].
 \label{eq:paper-geometric-connection-entry}
\end{equation}

At each order in $d(d+1)/4$ and $c_{-1}$, the iterated integrals of
$\mathcal A$ are therefore Chen iterated integrals~\cite{Chen1977},
\begin{equation}
 \int_{\omega_0}^{\omega}\sigma_1\cdots\sigma_r
 :=(-1)^r\!\int_{\omega<\omega_1<\dots<\omega_r<\omega_0}
 \sigma_r(\omega_1)\,\sigma_{r-1}(\omega_2)\cdots\sigma_1(\omega_r),
 \label{eq:paper-chen-convention}
\end{equation}
of length $r$, whose letters $\sigma_j$ are one-forms built from products
of K3 periods. By \eqref{eq:paper-geometric-rank-one} and
\eqref{eq:paper-tau-derivative},
the entries of $\mathcal A$ are linear combinations, with the coefficients
$d(d+1)/4$ and $c_{-1}$, of the twelve one-forms
\begin{equation}
 \begin{gathered}
  \lambda_n:=(i \pi \tau)^n H^2\dlog\omega,\qquad n=0,\dotsc,4,\\
  \tilde \lambda_n:=(i \pi \tau)^n\left(\frac1\omega-\frac14
          +\frac{\vartheta H}{H}\right) H^2\dlog\omega,
          \qquad n=0,\dotsc,3,\\
  \mu_n:=(i \pi \tau)^n \frac{H}{\sqrt\omega}\dlog\omega,\qquad n=0,1,2,
 \end{gathered}
 \label{eq:paper-k3-letters}
\end{equation}
and of the combination $\tilde\lambda_4+2\mu_3$, defined by the same
formulas at $n=4$ and $n=3$. These thirteen one-forms are the letters, and
we call them the ``vacuum letters''.

The Q-functions are the Mellin transforms \eqref{eq:paper-mellin-transform}
of these solutions and are not themselves iterated integrals of K3
periods. The coupling condition \eqref{eq:paper-source-residues}, however,
needs them only at special points. Their poles follow from the expansion
at $\omega=1$, and their values at $u=-i/4$ are given by
\eqref{eq:paper-charged-cauchy-amplitudes} through the coefficients
$\alpha_{\rm g}$ and $\alpha_{\rm d}$ of the regular solution
$Q_{\rm reg}$ at $\omega=0$. There the natural basis consists of the
periods $Q_j^{(0)}$ of \eqref{eq:paper-vacuum-free-periods}. Inserting
the change of basis
\eqref{eq:paper-charged-cusp-decomposition} into
\eqref{eq:paper-geometric-solution}, we write the solution in this basis,
with coefficients $v_j$ that are linear in the components of $\mathbf f$,
\begin{equation}
 \begin{gathered}
 Q=\sum_{j=1}^3v_j\,Q_j^{(0)},\qquad
 v_1=\frac{F(1/2)}{\pi^{3/2}}\left(f_1-\pi f_2+\frac{\pi^2}2f_3\right),\\
 v_2=\frac{-2\sqrt\pi\,f_1+\pi^{5/2}f_3}{\pi^{3/2}},\qquad
 v_3=\frac{f_1+\pi f_2+\pi^2f_3/2}{\sqrt\pi\,F(1/2)}.
 \end{gathered}
 \label{eq:paper-geometric-endpoint-coefficients}
\end{equation}
At $d=c_{-1}=0$ the periods $Q_1^{(0)}$ and $Q_2^{(0)}$ carry the growing and
the decaying power at $\omega=0$, so $\alpha_{\rm g}$ and
$\alpha_{\rm d}$ are the values of $v_1$ and $v_2$ there. At higher orders
\eqref{eq:paper-geometric-iterated-transport} gives these values as
iterated integrals of the vacuum letters from $\omega=1$ to $\omega=0$.

These iterated integrals diverge at $\omega=0$ when their letters have
poles there, as the $\tilde\lambda_n$ do, and their expansions at
$\omega=0$ then contain negative powers of $\sqrt\omega$ and powers
of $\log\omega$. The logarithms come from the dependence of the
exponents at $\omega=0$ on $d$,
\begin{equation*}
 \omega^{-d/2}=1-\frac d2\log\omega+O(d^2).
\end{equation*}
Throughout the
paper we regularise such an integral by replacing its value at $\omega=0$
with the constant term $c_{0,0}$ of its expansion there,
\begin{equation}
 \begin{gathered}
 \int_1^\omega\sigma_1\cdots\sigma_r
 =\sum_{a,k}c_{a,k}\,\omega^a\log^k\omega,\\
 \int_1^0\sigma_1\cdots\sigma_r:=c_{0,0},
 \end{gathered}
 \label{eq:paper-regularization}
\end{equation}
where $a$ runs over integers and half-integers bounded from below and
$k\geq0$. The values of the $v_j$ at $\omega=0$ are regularised in the
same way. The coefficients $\alpha_{\rm g}$ and $\alpha_{\rm d}$ follow
from these values after a correction for the dependence of the exponents
on $d$ (to first order, see Appendix~\ref{app:odd-dotted-green}). We give examples in
Section~\ref{sec:spin-three-second-order}.

\subsection{Iterated integrals around generic solutions}
\label{sec:iterated-away-vacuum}

For special values of $d$ and $c_{-1}$ that are not small, we know the sum
of all terms of \eqref{eq:paper-geometric-iterated-transport} in closed
form, because the solutions are obtained from the K3 periods by a
differential operator with rational coefficients. In the cases of
Section~\ref{sec:odd-spin}, $d=2S$ with the spin $S$, and $c_{-1}=c_0$ is
a transfer charge of a charged state. The dotted equation at zero charge
also has a parameter $d+2S$ that is not small, but its Mellin equation is
hypergeometric, and we solve it at every value of $d$ in
Section~\ref{sec:even-spectrum}. The map
\begin{equation}
 G_{S,c_0}(Q):=\frac{p_0(\omega)Q+p_1(\omega)\vartheta Q
                       +p_2(\omega)\vartheta^2Q}{\omega^S},
 \label{eq:paper-odd-mellin-map}
\end{equation}
with polynomials $p_0$, $p_1$, $p_2$ of degree at most $S$ and
$p_0(1)=1$, takes the solutions of the vacuum equation to solutions
of the Mellin equation at $d=2S$ and $c_{-1}=c_0$,
\begin{equation}
 \mathcal L_0Q=0\ \Longrightarrow\
 \mathcal L_{2S,c_0}G_{S,c_0}(Q)=0.
 \label{eq:paper-odd-mellin-map-property}
\end{equation}
The polynomials solve a finite linear system
(Appendix~\ref{app:odd-mellin-free}). Together with its first two Euler
derivatives, the map acts on a K3 period $Q$ through a $3\times3$ matrix
$\mathbf G_{S,c_0}$ with rational entries,
\begin{equation}
 \begin{pmatrix}G_{S,c_0}(Q)\\\vartheta G_{S,c_0}(Q)\\
                \vartheta^2G_{S,c_0}(Q)\end{pmatrix}
 =\mathbf G_{S,c_0}\begin{pmatrix}Q\\\vartheta Q\\\vartheta^2Q\end{pmatrix},
 \label{eq:paper-dotted-map-matrix}
\end{equation}
and $\det\mathbf G_{S,c_0}=1$ in these cases. The first row of
$\mathbf G_{S,c_0}\Phi$ therefore holds the images of the three K3
periods, which are three independent solutions of
$\mathcal L_{2S,c_0}Q=0$, and its other rows hold their Euler
derivatives. In the basis of K3 periods,
$(Q,\vartheta Q,\vartheta^2Q)^{\top}=\Phi\mathbf f$, the vectors
$\mathbf f$ of these solutions are the columns of
$\Phi^{-1}\mathbf G_{S,c_0}\Phi$. The iterated integrals at $d=2S$ and
$c_{-1}=c_0$ therefore sum to
\begin{equation}
 \Phi^{-1}\mathbf G_{S,c_0}\Phi
 =\Bigg(\mathds 1+\int_1^\omega\mathcal A(\omega_1)
   +\int_1^\omega\mathcal A(\omega_1)\int_1^{\omega_1}\mathcal A(\omega_2)
   +\cdots\Bigg)\,C,
 \label{eq:paper-dotted-closed-sum}
\end{equation}
where $C$ is the constant matrix to which the left-hand side tends at
$\omega=1$.

Near $d=2S$ and $c_{-1}=c_0$ we expand around the solutions
$G_{S,c_0}(Q)$ instead of around the vacuum, in powers of
\begin{equation}
 \delta\kappa:=\frac{d(d+1)}4-\frac{S(2S+1)}2,\qquad
 \delta c:=c_{-1}-c_0,
 \label{eq:paper-dotted-deviations}
\end{equation}
which are small, of order $\xi^6$ in Section~\ref{sec:odd-spin}. For
simplicity we drop the subscripts of $G_{S,c_0}$ and $\mathbf G_{S,c_0}$
and write $(Q,\vartheta Q,\vartheta^2Q)^{\top}=\mathbf G\Phi\mathbf f$.
Since the Mellin equation again changes only in the last row of its
first-order form, we repeat the derivation of
\eqref{eq:paper-geometric-connection-form} and
\eqref{eq:paper-geometric-rank-one} with $\mathbf G\Phi$ in place of
$\Phi$ and obtain the connection of rank one
\begin{equation}
 \dif\mathbf f=-\frac{\dif\omega}{\omega^2}\,
 \Phi^{-1}\begin{pmatrix}g_1\\g_2\\g_3\end{pmatrix}
 \left(\delta\kappa\left(\frac1\omega-\frac14+\vartheta\right)
       -i\,\delta c\right)
 \begin{pmatrix}G(H)&G(i\pi\tau H)&G\bigl((i\pi\tau)^2H/2\bigr)\end{pmatrix}
 \mathbf f,
 \label{eq:paper-dotted-connection}
\end{equation}
where $(g_1,g_2,g_3)^{\top}$ is the last column of $\mathbf G^{-1}$, so
that the column is the last column of $(\mathbf G\Phi)^{-1}$, and the row
is the first row of $\mathbf G\Phi$. The vacuum equation
\eqref{eq:paper-free-geometric-operator} gives the first two columns of
$\Phi^{-1}$ as derivatives of its last column
$\mathbf w:=\omega\bigl((i\pi\tau)^2H/2,-i\pi\tau H,H\bigr)^{\top}$.
Hence
\begin{equation}
 \Phi^{-1}\begin{pmatrix}g_1\\g_2\\g_3\end{pmatrix}=g_3\mathbf w
 -g_2\left(\vartheta+\frac{3(1-\omega)}{2\omega}\right)\mathbf w
 +g_1\left(\vartheta\left(\vartheta+\frac{3(1-\omega)}{2\omega}\right)
           -\frac{3(1-\omega)}{4\omega}\right)\mathbf w .
 \label{eq:paper-charged-dotted-column}
\end{equation}

Each entry of \eqref{eq:paper-dotted-connection} is therefore a sum of
products of two entries of $\Phi$, with coefficients rational in
$\omega$. The column applies up to two Euler derivatives to the K3
periods and the row up to three, and the vacuum equation
\eqref{eq:paper-free-geometric-operator} removes the third. Writing out
the derivatives of $\tau$ with \eqref{eq:paper-tau-derivative}, we are
left with products of $H$ and its first two Euler derivatives. We express
the second derivative through $H$ and the first by the second-order
Picard--Fuchs equation of the periods of $E_m$, whose symmetric square is
the vacuum equation. By \eqref{eq:paper-clausen}, $\sqrt H=2K(m)/\pi$ is
a solution of that equation, so that
\begin{equation}
 \begin{gathered}
 \vartheta^2\sqrt H=\frac{1-\omega}{16\omega}\bigl(\sqrt H
   +8\vartheta\sqrt H\bigr),\\
 H\vartheta^2H=\frac{(\vartheta H)^2}2+\frac{(1-\omega)H}{8\omega}\bigl(H
   +4\vartheta H\bigr).
 \end{gathered}
 \label{eq:paper-elliptic-picard-fuchs}
\end{equation}
The entries of the connection are therefore linear combinations, with
coefficients rational in $\omega$, of the letters
\begin{equation}
 \nu^{(l)}_{n,j}:=(i\pi\tau)^n\left(\frac{\vartheta H}{H}\right)^{j}
   \frac{H^{2-l}}{\omega^{l/2}}\,\dlog\omega,\qquad
 l=0,\dotsc,4,\quad n,j=0,\dotsc,4-l,
 \label{eq:paper-dotted-letters}
\end{equation}
which we call the K3 letters. Here $n$ is the power of $i\pi\tau$,
$j$ counts the factors $\vartheta H/H$, and $l$ counts the factors
$1/(\sqrt\omega\,H)$, which appear whenever an Euler derivative lowers the power
of $i\pi\tau$. The
vacuum letters \eqref{eq:paper-k3-letters} are combinations of the K3
letters with $l=0$ and $j\le1$ and with $l=1$ and $j=0$,
\begin{equation}
 \lambda_n=\nu^{(0)}_{n,0},\qquad
 \tilde\lambda_n=\left(\frac1\omega-\frac14\right)\nu^{(0)}_{n,0}
   +\nu^{(0)}_{n,1},\qquad
 \mu_n=\nu^{(1)}_{n,0}.
 \label{eq:paper-vacuum-in-k3-letters}
\end{equation}

Since $G$ is linear, the coefficients $v_j$ of
\eqref{eq:paper-geometric-endpoint-coefficients} are now the coefficients
of the solution along $G(Q_j^{(0)})$. The growing and the decaying powers
of the $G(Q_j^{(0)})$ at $\omega=0$ then give $\alpha_{\rm g}$ and
$\alpha_{\rm d}$ as linear combinations of the values of the $v_j$ at
$\omega=0$, regularised as in Section~\ref{sec:iterated-k3-periods}. We
apply this to the dotted Baxter equation at spin three in
Section~\ref{sec:spin-three-second-order}, where the integrals of the K3
letters give the constants $\mathcal D_{\rm g}$ and $\mathcal D_{\rm d}$ that are used to express the quantities considered in that section.

\subsection{Modular properties of the letters}
\label{sec:general-structure}

The K3 letters \eqref{eq:paper-dotted-letters} are built from Eisenstein
series of the subgroup $\Gamma(2)$ of $SL(2,\mathbb{Z})$, the group of
transformations
\begin{equation}
 \tau\mapsto\frac{p\tau+q}{r\tau+s},\qquad
 \begin{pmatrix}p&q\\r&s\end{pmatrix}\equiv\mathds 1\pmod 2,
 \label{eq:paper-gamma-two}
\end{equation}
so that $p$ and $s$ are odd and $q$ and $r$ are even. A meromorphic
modular form of weight $k$ for $\Gamma(2)$ is a meromorphic function of
$\tau$ in the upper half-plane and at the cusps, which is multiplied by $(r\tau+s)^k$ under
\eqref{eq:paper-gamma-two}. The Eisenstein series of weight two for
$\Gamma(2)$ are the lattice sums
\begin{equation}
 f^{(2)}_2(\tau):=-{\sum_{m,n}}'\frac{(-1)^m}{(m\tau+n)^2},\quad
 f^{(2)}_3(\tau):=-{\sum_{m,n}}'\frac{(-1)^{m+n}}{(m\tau+n)^2},\quad
 f^{(2)}_4(\tau):=-{\sum_{m,n}}'\frac{(-1)^n}{(m\tau+n)^2},
 \label{eq:paper-eisenstein-half-periods}
\end{equation}
where the prime excludes $(m,n)=(0,0)$. Because of the signs, the order
of the two sums does not matter. They are the values
$f^{(2)}(\omega_\mu,\tau)$ of the Kronecker--Eisenstein coefficient of
weight two at the torsion points $\omega_2=1/2$, $\omega_3=(1+\tau)/2$
and $\omega_4=\tau/2$, in the notation of
ref.~\cite{Claasen2026Equivariant}, and we have
$f^{(2)}_2+f^{(2)}_3+f^{(2)}_4=0$. We use this relation to eliminate
$f^{(2)}_2$, and express the letters in terms of the Eisenstein series by
the following identities,
\begin{equation}
 \begin{gathered}
 H=\frac{2}{\pi^2}\bigl(2f^{(2)}_4+f^{(2)}_3\bigr),\qquad
 mH=\frac{2}{\pi^2}\bigl(f^{(2)}_4-f^{(2)}_3\bigr),\qquad
 (1-m)H=\frac{2}{\pi^2}\bigl(f^{(2)}_4+2f^{(2)}_3\bigr),\\
 \dlog(1-\omega)=\frac{6i}{\pi}\,f^{(2)}_3\,\dif\tau,\qquad
 \frac{\vartheta H}{H}=\frac{\pi^2E_2-6f^{(2)}_3}{18f^{(2)}_3},
 \end{gathered}
 \label{eq:paper-eisenstein-dictionary}
\end{equation}
where $E_2(\tau)=1-24\sum_{n\ge1}\sigma_1(n)\,e^{2\pi in\tau}$, with the
sum $\sigma_1(n)$ of the divisors of $n$, is the quasimodular Eisenstein series of
weight two~\cite{KanekoZagier1995} and under \eqref{eq:paper-gamma-two} transforms as
\begin{equation}
 E_2\longmapsto(r\tau+s)^2E_2-\frac{6i}{\pi}\,r(r\tau+s).
 \label{eq:paper-quasimodular-anomaly}
\end{equation}

With \eqref{eq:paper-eisenstein-dictionary} and $\omega=(1-2m)^2$, each
K3 letter is a power of $i\pi\tau$ times a quotient of polynomials in
these Eisenstein series,
\begin{equation}
 \nu^{(l)}_{n,j}=-\frac{32i}{3\pi^5}\left(\frac{\pi^2}{6}\right)^{l}
 (i\pi\tau)^n\left(\frac{\pi^2E_2-6f^{(2)}_3}{18f^{(2)}_3}\right)^{j}
 \frac{\bigl(2f^{(2)}_4+f^{(2)}_3\bigr)^2\bigl(f^{(2)}_4-f^{(2)}_3\bigr)
       \bigl(f^{(2)}_4+2f^{(2)}_3\bigr)}{\bigl(f^{(2)}_3\bigr)^{1+l}}\,\dif\tau .
 \label{eq:paper-k3-letters-eisenstein}
\end{equation}
The one-form that multiplies $(i\pi\tau)^n$ is a meromorphic quasimodular
form for $\Gamma(2)$ of weight $6-2l$ times $\dif\tau$, and it is modular
for $j=0$. Its poles in the upper half-plane are the zeros of
$f^{(2)}_3$, at $\tau=i$, where $\omega=0$, and at the images of $\tau=i$
under $\Gamma(2)$. They are of order $1+l+j$.
Table~\ref{tab:paper-k3-letters} collects these properties.

\begin{table}[t]
\centering
\renewcommand{\arraystretch}{1.4}
\setlength{\tabcolsep}{3.5pt}
\small
\begin{tabular}{@{}c|c|c|c|c|c|c@{}}
 $l$ & weight & $n$ & $j$ & pole order at $\tau=i$ & $E_2$ removed for
 & vacuum letters\\ \hline
 $0$ & $6$ & $0,\dots,4$ & $0,\dots,4$ & $1+j$
 & $j\le2$; $j=3$, $n\le1$; $j=4$, $n=0$ & $\lambda_n$, $\tilde\lambda_n$\\
 $1$ & $4$ & $0,\dots,3$ & $0,\dots,3$ & $2+j$
 & $j\le1$; $j=2$, $n=0$ & $\mu_n$\\
 $2$ & $2$ & $0,1,2$ & $0,1,2$ & $3+j$ & $j=0$ & \\
 $3$ & $0$ & $0,1$ & $0,1$ & $4+j$ & all & \\
 $4$ & $-2$ & $0$ & $0$ & $5$ & all &
\end{tabular}
\caption{The K3 letters $\nu^{(l)}_{n,j}$ of \eqref{eq:paper-dotted-letters}.
For each $l$, the table gives the weight of the quasimodular form in
\eqref{eq:paper-k3-letters-eisenstein}, the ranges of the power $n$ of
$i\pi\tau$ and of the number $j$ of factors $\vartheta H/H$, the order
of the pole at $\tau=i$, the letters from which exact forms remove $E_2$,
by \eqref{eq:paper-modular-letters}, and the vacuum letters, by
\eqref{eq:paper-vacuum-in-k3-letters}. The $\lambda_n$ have $j=0$ and
$n\le4$, the $\tilde\lambda_n$ have $j\le1$ and $n\le3$, and the $\mu_n$
have $j=0$ and $n\le2$. The thirteenth vacuum letter is
$\tilde\lambda_4+2\mu_3$.}
\label{tab:paper-k3-letters}
\end{table}

The letters with $j\ge1$ contain $E_2$, through $\vartheta H/H$, and
integration by parts removes it from most of them. Using
\eqref{eq:paper-tau-derivative} and \eqref{eq:paper-elliptic-picard-fuchs},
we find
\begin{equation}
 \begin{aligned}
 &(5-2l-j)\,\nu^{(l)}_{n,j}
 +\frac{2+(j+l-1)(1-\omega)}{\omega}\,\nu^{(l)}_{n,j-1}
 +\frac{(j-1)(1-\omega)}{4\omega}\,\nu^{(l)}_{n,j-2}
 +2n\,\nu^{(l+1)}_{n-1,j-1}\\
 &\qquad=-2\,\dif\left(\frac{(i\pi\tau)^n\,(1-\omega) H^{2-l}}{\omega^{1+l/2}}
   \left(\frac{\vartheta H}{H}\right)^{j-1}\right),
 \end{aligned}
 \label{eq:paper-modular-letters}
\end{equation}
for $j\geq1$, where terms with a negative index are absent. For $j\neq5-2l$, this
identity expresses $\nu^{(l)}_{n,j}$, up to an exact form, through K3
letters with fewer factors $\vartheta H/H$. Repeating it with the product rule
for rational prefactors, we remove $E_2$ from the letters listed in Table~\ref{tab:paper-k3-letters}. For $l=0$ and $j=1$
it shows, with \eqref{eq:paper-vacuum-in-k3-letters}, that all thirteen
individual vacuum letters can be chosen, up to exact forms, as modular one-forms of
weights six and four, times $(i\pi\tau)^n$ with $0\le n\le k-2$ at weight
$k$. This is the range of the powers of $\tau$ in the iterated integrals
of modular forms of weight $k$~\cite{Manin2006,Brown2014MMV}.

The reduction stops at $j=5-2l$, at the letters $\nu^{(1)}_{n,3}$ and
$\nu^{(2)}_{n,1}$, and the other letters missing from
Table~\ref{tab:paper-k3-letters} are those whose reduction produces them.
No derivative of a polynomial in $i\pi\tau$ with meromorphic quasimodular
coefficients for $\Gamma(2)$ removes $E_2$ from these letters. Since
$\partial_\tau E_2=2\pi i(E_2^2-E_4)/12$, with the Eisenstein series $E_4$
of weight four, and $\partial_\tau g-2\pi i\,wE_2\,g/12$ is modular for a
modular form $g$ of weight $w$~\cite{Zagier2008Modular}, the derivative of
$E_2^a g$ contains $E_2^{a+1}g$ with the coefficient $2\pi i(a+w)/12$.
The derivative of a quasimodular form of weight $k-2$ therefore never has
$E_2^{k-1}$ as its highest power of $E_2$, while $\nu^{(1)}_{n,3}$ and
$\nu^{(2)}_{n,1}$, of weights $k=4$ and $k=2$, have it. Exact forms with
higher powers of $i\pi\tau$ do not change this, because a quasimodular
form of positive weight whose derivative is modular is itself a
derivative.

The iterated integrals of the K3 letters thus extend the iterated
integrals of holomorphic Eisenstein series for $\Gamma(2)$ to
meromorphic and quasimodular one-forms, with poles at $\tau=i$. For
$\Gamma(2)$, ref.~\cite{Claasen2026Equivariant} proposed combining iterated
Eisenstein integrals of arbitrary depth into equivariant iterated
Eisenstein integrals, which are non-holomorphic modular forms, and
constructing their single-valued versions. The periods that enter them are called
multiple modular values of $\Gamma(2)$. Iterated integrals of this
kind are also closely related to elliptic multiple
polylogarithms~\cite{BroedelDuhrDulatTancredi2018}.

\section{The zero-charge spectrum at all orders}
\label{sec:even-spectrum}

In this section we solve the QSC exactly for the states with vanishing
transfer charges. Reversing the order of the fields in the trace and
exchanging $\phi_2\leftrightarrow\phi_2^\dagger$ is a symmetry of the
theory that reverses the signs of both transfer
charges~\cite{Ekhammar2025}. The states invariant under this exchange have
\begin{equation}
 c_{-1}=\dot c_{-1}=0,
 \label{eq:paper-selected-zero-charges}
\end{equation}
and the other states form pairs with opposite charges, which we study in
Section~\ref{sec:odd-spin}. For the zero-charge states the Mellin equation
\eqref{eq:paper-joint-operator} is hypergeometric, so we can find the
Mellin densities and the Q-functions at every value of the coupling.
Their values at $u=i/4$, where the coupling condition needs them, then
give an exact equation for the dimension. We expand this equation at weak
coupling and express its coefficients through the K3 periods of
Section~\ref{sec:free-elliptic-periods}. In Sections~\ref{sec:even-exact-spectrum}
and~\ref{sec:even-weak-coupling} we add the 1D results after the 2D ones.

\subsection{Mellin densities and Q-functions}
\label{sec:endpoint-bases}

Since both charges vanish, the dotted Baxter equation is the undotted
one at $d+2S$ in place of $d$, by \eqref{eq:paper-weights-from-d}. We
therefore only need to solve the undotted equation, at arbitrary $d$, and
its Mellin equation is \eqref{eq:paper-joint-operator} at $c_{-1}=0$,
\begin{equation}
 \mathcal L_{d,0}Q=0.
 \label{eq:paper-zero-charge-mellin}
\end{equation}
To solve it, we change the variable to $x:=-\omega^2/[4(1-\omega)]$ and
divide the density by $\omega^{2a-1/2}(1-\omega)^{-a}$, with a constant
$a$. Writing $\theta_x:=x\partial_x$, we find from
\eqref{eq:paper-zero-charge-mellin} that the quotient, as a function of
$x$, obeys the generalised hypergeometric equation~\cite{DLMF}
\begin{equation}
 \bigl(\theta_x(\theta_x+2a-\tfrac34)(\theta_x+a-\tfrac34)
 -x(\theta_x+a)^3\bigr)\bigl(\omega^{1/2-2a}(1-\omega)^aQ\bigr)=0
 \label{eq:paper-zero-charge-hypergeometric}
\end{equation}
when $a$ takes one of the two values
\begin{equation}
 a_1:=\frac{1-d}4,\qquad a_2:=\frac{2+d}4.
 \label{eq:paper-endpoint-parameters}
\end{equation}
This equation is solved by ${}_3F_2(a,a,a;2a+1/4,a+1/4;x)$, which is
analytic at $x=0$ and equals one there. The endpoint $\omega=0$ is at
$x=0$, so the corresponding densities behave there as
$\omega^{2a_j-1/2}$ with unit leading coefficient. Their exponents
$\rho_j=2a_j-1/2$ are the exponents $\rho_1=-d/2$ and $\rho_2=(1+d)/2$ of
\eqref{eq:paper-mellin-endpoint-exponents}, and the two pure solutions of the
Mellin equation normalised at $\omega=0$ are therefore
\begin{equation}
 Q_j(\omega;d)=\frac{\omega^{\rho_j}}{(1-\omega)^{a_j}}\,
 {}_3F_2\!\left(\begin{matrix}a_j,a_j,a_j\\2a_j+\tfrac14,a_j+\tfrac14\end{matrix};
                    -\frac{\omega^2}{4(1-\omega)}\right),
 \qquad j=1,2.
 \label{eq:paper-endpoint-hg}
\end{equation}

As shown in Section~\ref{sec:mellin-approach}, the normalised Mellin
transforms \eqref{eq:paper-mellin-normalized-endpoint} of these densities
are the Q-functions $q_j^\downarrow(u;d)$, with the pure asymptotics
$u^{-\rho_j}$ and the poles that Section~\ref{sec:review-qsc-fishnet}
requires. The reflection \eqref{eq:paper-charge-reflection} gives the
solutions $q_j^\uparrow(u;d)$, analytic in the lower half-plane.

When $d=0$, \eqref{eq:paper-zero-charge-mellin} is the vacuum equation
\eqref{eq:paper-free-geometric-operator}, and the densities
\eqref{eq:paper-endpoint-hg} are the K3 periods normalised at
$\omega=0$ of \eqref{eq:paper-vacuum-free-periods},
$Q_j(\omega;0)=Q_j^{(0)}(\omega)$. The first exponent then
vanishes, and the normalised transform of
$Q_1^{(0)}$ reduces to a contact term at $\omega=0$
(see Appendix~\ref{app:mellin-regularization}). The first Q-function of the
vacuum is therefore one, and the second is the normalised transform
\eqref{eq:paper-mellin-normalized-endpoint} of the K3 period
$Q_2^{(0)}$, with $\rho_2=1/2$,
\begin{equation}
 \begin{gathered}
 q_1^\downarrow(u;0)=q_1^\uparrow(u;0)=1,\\
 q_2^\downarrow(u;0)=\frac{e^{-i\pi/4}}{\sqrt\pi}
 \int_0^1\dlog\omega\,(1-\omega)^{-iu-1/4}Q_2^{(0)}(\omega).
 \end{gathered}
 \label{eq:paper-vacuum-free-q1}
\end{equation}

\subsection{The spectral equation and the states as functions of the coupling}
\label{sec:even-exact-spectrum}

The coupling condition, the first relation in
\eqref{eq:paper-source-residues}, evaluates the eigenvalue
$\mathbb Q_+$ at $u=i/4$ and at its pole at $u=3i/4$. Both are fixed by
the values at $u=i/4$ of $q_1^\uparrow$ and $q_2^\uparrow$, at the
parameter $d$ in the undotted sector and at $d+2S$ in the dotted one,
together with the connection matrices that gluing fixes. By the
reflection \eqref{eq:paper-charge-reflection} these values are
normalised Mellin integrals with the kernel $(1-\omega)^{-1/2}$, and we
evaluate them with Barnes' second lemma
(see Appendix~\ref{app:zero-charge-values}),
\begin{equation}
 q_j^\uparrow(i/4;d)=\frac{e^{i\pi\rho_j/2}\,\pi\Gamma(1/4)\Gamma(2a_j+1/4)}
       {\Gamma(a_j)\Gamma(a_j+1/2)\Gamma(a_j+1/4)^2},
 \qquad j=1,2.
 \label{eq:paper-V}
\end{equation}
In particular $q_1^\uparrow(i/4;0)=1$, in agreement with
\eqref{eq:paper-vacuum-free-q1}. Each
sector enters the spectral equation through the product of its two
values, and one can reduce this product to trigonometric functions of
$d$ and the Gamma functions
\begin{equation}
 \mathcal P(d):=
 \Gamma\!\left(\frac34-\frac d4\right)
 \Gamma\!\left(\frac34+\frac d4\right)
 \Gamma\!\left(\frac12-\frac d4\right)
 \Gamma\!\left(1+\frac d4\right).
 \label{eq:paper-gamma-product}
\end{equation}

To see what the gluing equations \eqref{eq:paper-gluing-components}
require, we evaluate the connection matrices at $u=0$. At zero charge
$t(0)=c_{-1}=0$, so at $u=0$ the Baxter equation \eqref{eq:paper-baxter}
reduces to $q(i)=q(-i)$ for every solution. Together with the reflection
\eqref{eq:paper-charge-reflection}, this relates the solutions in the two
half-planes by the same phases at $u=0$ and at $u=i$,
\begin{equation*}
 q_j^\uparrow(0)=e^{i\pi\rho_j}q_j^\downarrow(0),\qquad
 q_j^\uparrow(i)=e^{i\pi\rho_j}q_j^\downarrow(i).
\end{equation*}
Since $\Omega$ is periodic, $q_i^\uparrow=\Omega_i{}^j(0)\,q_j^\downarrow$
holds at both points as well. The matrices $\Omega(0)$ and
$\operatorname{diag}(e^{i\pi\rho_1},e^{i\pi\rho_2})$ therefore agree on
the vectors $(q_1^\downarrow(0),q_2^\downarrow(0))$ and
$(q_1^\downarrow(i),q_2^\downarrow(i))$. For generic $d$ these vectors are independent,
since their determinant is the Wronskian
$q_1^\downarrow(0)q_2^\downarrow(i)-q_1^\downarrow(i)q_2^\downarrow(0)$ of
the two solutions, which does not vanish. The two matrices are thus
equal, and with the exponents \eqref{eq:paper-mellin-endpoint-exponents},
and $d+2S$ in place of $d$ in the dotted sector,
\begin{equation}
 \begin{gathered}
 \Omega(0)=\operatorname{diag}\bigl(e^{-i\pi d/2},\,ie^{i\pi d/2}\bigr),\\
 \dot\Omega(0)=\operatorname{diag}\bigl(e^{-i\pi(d+2S)/2},\,ie^{i\pi(d+2S)/2}\bigr).
 \end{gathered}
 \label{eq:paper-zero-charge-omega-zero}
\end{equation}
The diagonal gluing equations $\Omega_1{}^1=\dot\Omega_1{}^1$ and
$\Omega_2{}^2=\dot\Omega_2{}^2$ at $u=0$ therefore require $e^{i\pi S}=1$,
so the zero-charge states have even spin. Imposing the remaining gluing
equations, cyclicity and the coupling condition gives the exact spectral equation
\begin{equation}
 \xi^6=\varepsilon_S(d),
 \label{eq:paper-gamma-curve}
\end{equation}
with $d=\Delta-3/2-S$ of \eqref{eq:paper-dimension-parameter}, where
\begin{equation}
 \varepsilon_S(d):=-\frac{\sin(\pi d)}{\pi^2\Gamma(1/4)^4}
                       \mathcal P(d)\mathcal P(d+2S).
 \label{eq:paper-epsilon-S}
\end{equation}
The undotted sector contributes the factor $\mathcal P(d)$ and the dotted
one the factor $\mathcal P(d+2S)$ and their
ratio is rational,
\begin{equation}
 R_S(d):=\frac{\mathcal P(d+2S)}{\mathcal P(d)}
 =\prod_{j=0}^{S/2-1}
       \frac{(d+4j+3)(d+4j+4)}{(d+4j+1)(d+4j+2)},
 \label{eq:paper-rational-spin}
\end{equation}
so the spin enters only through this factor, $\varepsilon_S=\varepsilon_0R_S$.
Ref.~\cite{Bercini2026} recently obtained the same equation for the
lowest state of each even spin, $\Delta_0=3/2+S$, from its coordinate wave
function, and noted that the scalar with $\Delta_0=5/2$ follows another
of its branches. We take $S\geq0$, since
negative spin exchanges the undotted and dotted sectors.

In 1D, where the Baxter equation is the undotted one at $d_{\mathrm{1D}}$, the quantisation conditions of Section~\ref{sec:review-qsc-fishnet} give an exact zero-charge spectral equation that is quadratic in $\xiD^6$,
\begin{equation}
 \xiD^{12}
 -\Bigl(2+\cos\frac{\pi d_{\mathrm{1D}}}2-\sin\frac{\pi d_{\mathrm{1D}}}2\Bigr)
   \frac{\mathcal P(d_{\mathrm{1D}})}{\pi\Gamma(1/4)^2}\,\xiD^6
 -\frac{\sin(\pi d_{\mathrm{1D}})\,\mathcal P(d_{\mathrm{1D}})^2}{8\pi^2\Gamma(1/4)^4}=0.
 \label{eq:paper-dc-spectral}
\end{equation}
The dimensions take their free values at zero coupling only with one of the roots of this equation, which additionally requires
$d_{\mathrm{1D}}\equiv0,1\pmod4$ for $d_{\mathrm{1D}}\geq0$ at zero coupling. We denote this root as $\varepsilon^-_{\mathrm{1D}}(d_{\mathrm{1D}})$ and the other one as
$\varepsilon^+_{\mathrm{1D}}(d_{\mathrm{1D}})$.
At zero coupling we therefore have $d_{\mathrm{1D}}=2\mathcal S+\eta$ with even $\mathcal S$
and $\eta=0,1$, and the free dimensions of the zero-charge states are
\begin{equation}
 \Delta_{0,\mathrm{1D}}=\frac34+\mathcal S+\frac\eta2.
 \label{eq:paper-1d-labels}
\end{equation}
We write $\Delta_{\mathrm{1D}}=\Delta_{0,\mathrm{1D}}+\gamma_{\mathrm{1D}}$ and label the 1D states
by $\mathcal S$ and $\eta$, together with the transfer charge at zero coupling when it does not
vanish. The free dimensions of the charged states in Section~\ref{sec:odd-spin} have the same form,
with even and odd $\mathcal S$. We have $\eta=1$ if the operator contains an odd number of neutral
pairs. There is no spin in 1D, and $\mathcal S$ is only a label. We choose this letter because the
1D states with $\eta=0$ are related to the lowest 2D states of spin $S=\mathcal S$, as will become
clear in Section~\ref{sec:even-spin-single-valuedness}.

\begin{figure}[t]
\centering
\includegraphics[width=\textwidth]{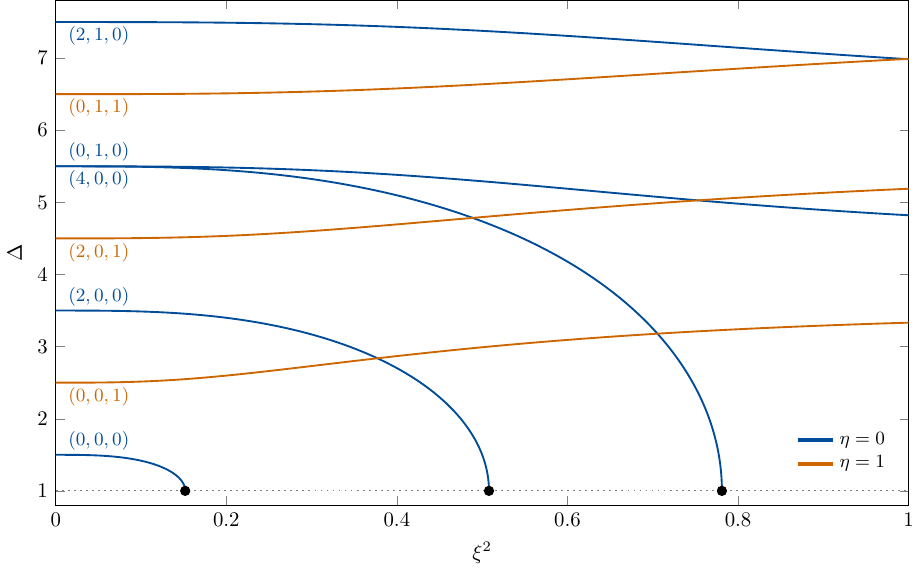}
\caption{2D zero-charge states as functions of the coupling: in this Figure we present $\Delta$ against $\xi^2$ for the
states $(S,n,\eta)$ of \eqref{eq:paper-zero-charge-labels}. The
colour represents the value of $\eta$. Two curves cross
only if the states have different spins $S$.  The lowest state of each spin meets its shadow at $\Delta=1$. The other states asymptote to a fixed value of the dimension as the coupling is taken to infinity.}
\label{fig:paper-spectrum-2d}
\end{figure}

\begin{figure}[t]
\centering
\includegraphics[width=\textwidth]{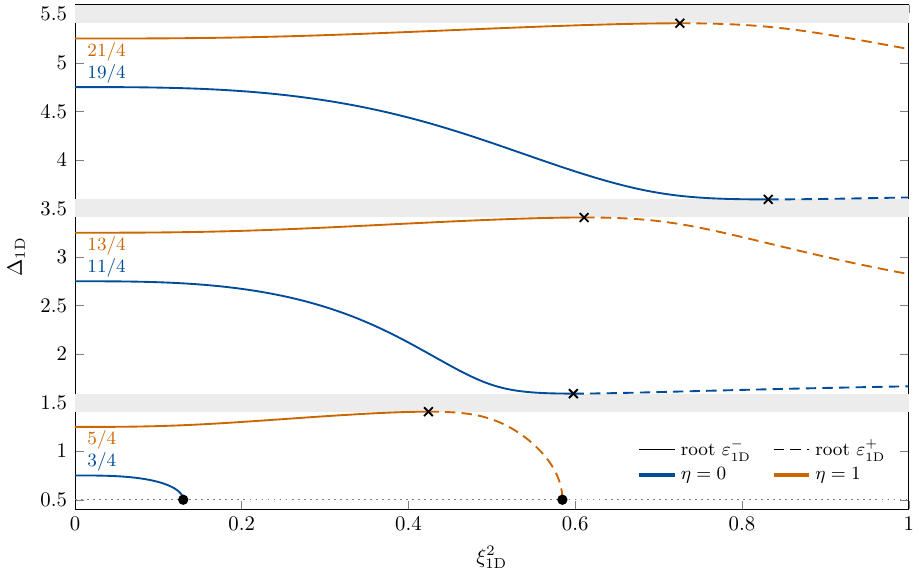}
\caption{Zero-charge states of 1D at finite coupling: $\Delta_{\mathrm{1D}}$ against
$\xiD^2$ for the states with the free dimensions $\Delta_{0,\mathrm{1D}}$ that label the
curves, in blue for $\eta=0$ and in orange for $\eta=1$. A curve is solid on the root
$\varepsilon^-_{\mathrm{1D}}$ of \eqref{eq:paper-dc-spectral} and dashed on
$\varepsilon^+_{\mathrm{1D}}$. A cross marks where the two roots meet, and a point where a
state meets its shadow, at $\Delta_{\mathrm{1D}}=1/2$ (dotted line). In the grey bands both
roots are complex. The states from $11/4$, $13/4$, $19/4$ and $21/4$ leave the panel at
$\xiD^2=1$: their couplings diverge at $\Delta_{\mathrm{1D}}=7/4$, $9/4$, $15/4$ and
$17/4$.}
\label{fig:paper-spectrum-1d}
\end{figure}

Figures~\ref{fig:paper-spectrum-2d} and~\ref{fig:paper-spectrum-1d} show zero-charge
states of both theories at finite coupling.
In 2D the zero-charge states behave in one of two ways, which
ref.~\cite{Ekhammar2025} found numerically at $S=0$. The lowest state of each spin,
$\Delta_0=3/2+S$, meets its ``shadow'', the state of dimension $2-\Delta$, at $\Delta=1$.
Beyond this point its dimension is $\Delta=1\pm i\Im \Delta$ with real $\Im \Delta$, and
\eqref{eq:paper-gamma-curve} gives
\begin{equation}
 \Im \Delta=\frac{\sqrt2\,\Gamma(1/4)^2}{\pi}\,\xi^3+O(\xi^{-3}),\qquad\xi\to\infty,
 \label{eq:paper-2d-strong-coupling}
\end{equation}
at every spin. This is the exact value of the coefficient $5.917350$ that
ref.~\cite{Ekhammar2025} fitted at $S=0$. The dimension of every other zero-charge state stays
real. At strong coupling it approaches the pole of $\varepsilon_S$ at $\Delta_0-1$ for $\eta=0$
and at $\Delta_0+1$ for $\eta=1$, in the labels of \eqref{eq:paper-zero-charge-labels}.

Let us now describe how the 1D states behave as the coupling is varied. At zero coupling every state starts at the free dimension \eqref{eq:paper-1d-labels} which puts it on the $\varepsilon^-_{\mathrm{1D}}$ branch.
The 1D vacuum, with $\Delta_{0,\mathrm{1D}}=3/4$, stays on $\varepsilon^-_{\mathrm{1D}}$: its
dimension decreases until it meets its shadow, the state of dimension
$1-\Delta_{\mathrm{1D}}$, at $\Delta_{\mathrm{1D}}=1/2$. The dimension of a state with
$\eta=1$ grows on $\varepsilon^-_{\mathrm{1D}}$ up to a maximum at the point where the two branches degenerate. As the coupling is increased further the dimension decreases on the $\varepsilon^+_{\mathrm{1D}}$ branch. Similarly the dimension of a state with
$\eta=0$ and $\mathcal S\geq2$ decreases on $\varepsilon^-_{\mathrm{1D}}$ down to
a minimum where the two roots meet, and then grows on $\varepsilon^+_{\mathrm{1D}}$.

At strong coupling every state with $\mathcal S\geq2$ approaches the pole of
$\mathcal P$ at $\Delta_{0,\mathrm{1D}}-1$. The state with $\mathcal S=0$ and $\eta=1$ meets its
shadow after its maximum, and its dimension is then complex, as for the vacuum.

The reason for the existence of  these extrema is that the 1D spectral equation
\eqref{eq:paper-dc-spectral} has real roots only where its discriminant is not negative,
\begin{equation*}
 \Bigl(2+\cos\frac{\pi d_{\mathrm{1D}}}2-\sin\frac{\pi d_{\mathrm{1D}}}2\Bigr)^2+\frac12\sin(\pi d_{\mathrm{1D}})\geq0.
\end{equation*}
This fails for $d^*<d_{\mathrm{1D}}<3-d^*$, where $d^*=1.3139\ldots$ is the zero of the discriminant
between $1$ and $2$, and for the same interval shifted by multiples of four. In terms of
the dimension, the two roots are complex in a band around every
$\Delta_{\mathrm{1D}}=3/2+\mathcal S$ with even $\mathcal S$,
\begin{equation*}
 1.4069\ldots<\Delta_{\mathrm{1D}}-\mathcal{S}<1.5930\ldots,\qquad \mathcal{S}=0,2,\ldots,
\end{equation*}
and the dimensions of states do not take values within these bands when evaluated at real values of $\xiD$. These are represented by the grey bands in
Figure~\ref{fig:paper-spectrum-1d}. Each band has one state on either side. The state with  $\Delta_{0,\mathrm{1D}}=5/4+\mathcal S$ rises towards its lower edge,
and the state with $\Delta_{0,\mathrm{1D}}=11/4+\mathcal S$ falls towards its upper edge. The extrema where the two branches coincide occur at these edges, so the state turns back and continues on the other root. One can interpret this as a repulsion between the two states.

The direction in which a state leaves its free point follows from the sign of the
coupling. Near a free point $\varepsilon^-_{\mathrm{1D}}(d_{\mathrm{1D}})$ is proportional to
$-\sin(\pi d_{\mathrm{1D}})$, which changes sign from one integer to the next.
When we switch on a positive $\xiD^6$, the dimension of a state with $\eta=0$ therefore decreases from
its free value $d_{\mathrm{1D}}=2\mathcal S$, and that of a state with $\eta=1$ increases from
$d_{\mathrm{1D}}=2\mathcal S+1$. The 1D vacuum is the exception: on its
way down it meets no band, and it reaches $\Delta_{\mathrm{1D}}=1/2$ first. This is the value where two
dimensions, namely those of the state and its shadow, coincide at the same value of the coupling and
the dimension becomes complex.
\subsection{Weak coupling and K3 periods}
\label{sec:even-weak-coupling}

At zero coupling the 2D spectral equation reduces to $\varepsilon_S(d)=0$,
and its solutions give the free dimensions of the zero-charge states. By
expanding the spectral equation around them we obtain every weak-coupling
coefficient.

For the operators of Section~\ref{sec:review-qsc-fishnet} the
zero-coupling value $d_0$ of $d$ is a non-negative
integer~\cite{Ekhammar2025}. The sine vanishes at every integer, while
$\mathcal P(d)$ is finite for $d\equiv0,1\pmod4$ and has a pole for
$d\equiv2,3\pmod4$. The zero-charge
states therefore start at $d_0=4n+\eta$, with $\eta=0$ or $1$,
\begin{equation}
 S=0,2,4,\ldots,\qquad
 \Delta_0=\frac32+S+4n+\eta,
 \qquad n=0,1,\ldots,\quad \eta=0,1.
 \label{eq:paper-zero-charge-labels}
\end{equation}
They form two sequences at each even spin, $\eta=0$ and $\eta=1$, whose
members are labelled by $n$. The states with $n=\eta=0$ form the lowest
family, $\Delta_0=3/2+S$, which starts with the vacuum
$\operatorname{tr}(\phi_1^3)$ at $S=0$, and the free dimensions at $\eta=1$
are compatible with one more neutral pair $\phi_2^\dagger\phi_2$~\cite{Ekhammar2025}.

We write $d=4n+\eta+\gamma$, with the anomalous dimension $\gamma$ of
\eqref{eq:paper-anomalous-expansion}. Since $\sin(\pi(d+4n))=\sin(\pi d)$
and $\mathcal P(d+4n)=R_{2n}(d)\mathcal P(d)$, the spectral equation of
each state becomes
\begin{equation}
 \xi^6=\varepsilon_0(\eta+\gamma)
         R_{2n}(\eta+\gamma)R_{2n+S}(\eta+\gamma).
 \label{eq:paper-zero-charge-all-exact}
\end{equation}

The right-hand side vanishes linearly at $\gamma=0$, so the leading
coefficient is the inverse of its derivative there, to which only the
sine contributes. Using $\mathcal P(0)=\sqrt\pi\,\Gamma(3/4)^2$,
$\mathcal P(1)=\sqrt\pi\,\Gamma(1/4)^2/4$ and
$\Gamma(1/4)\Gamma(3/4)=\sqrt2\,\pi$, one finds
$\varepsilon_0'(0)=-\Gamma(3/4)^8/(4\pi^4)$ and $\varepsilon_0'(1)=1/16$,
and hence
\begin{equation}
 \gamma_6(\Delta_0,S)=
 \begin{cases}
 \gamma_6(3/2,0)/\bigl(R_{2n}(0)R_{2n+S}(0)\bigr),&\eta=0,\\[4pt]
 16/\bigl(R_{2n}(1)R_{2n+S}(1)\bigr),&\eta=1,
 \end{cases}
 \label{eq:paper-zero-charge-all-leading}
\end{equation}
where the coefficient of the vacuum is
\begin{equation}
 \gamma_6(3/2,0)=-\frac{4\pi^4}{\Gamma(3/4)^8}=-\frac{64K(1/2)^4}{\pi^2}.
 \label{eq:paper-vacuum-d1}
\end{equation}
This is the value of the two-dimensional wheel graph of
ref.~\cite{DerkachovKazakovOlivucci2019}, in the form given in
ref.~\cite{Ekhammar2025}.
On the lowest family the rational factor is $R_S(0)$, and one finds
\begin{equation}
 \gamma_6(3/2+S,S)=-\frac{2\sqrt2\,\pi^{5/2}}{\Gamma(3/4)^6}
   \frac{\Gamma(S/2+1/4)\Gamma(S/2+1/2)}
        {\Gamma(S/2+3/4)\Gamma(S/2+1)},
 \label{eq:paper-d1-spin}
\end{equation}
the formula that ref.~\cite{Ekhammar2025} conjectured by fitting
numerical solutions up to $S=14$, and that ref.~\cite{Bercini2026}
obtained for every even spin by expanding their equation.

We obtain the higher coefficients from the Lagrange inversion
formula~\cite{DLMF}. If $\xi^6=f(\gamma)$ with $f(0)=0$ and
$f'(0)\neq0$, the coefficients of the inverse series
$\gamma=\sum_{m\geq1}\gamma_{6m}\xi^{6m}$ are
\begin{equation}
 \gamma_{6m}=\frac1m
 \left.\left(\frac{\gamma}{f(\gamma)}\right)^m\right|_{\gamma^{m-1}},
 \label{eq:paper-lagrange-inversion}
\end{equation}
where the bar extracts the coefficient of $\gamma^{m-1}$. In 2D $f$
is the right-hand side of \eqref{eq:paper-zero-charge-all-exact}, a
product of Gamma functions and rational factors, and it is convenient to
expand its logarithm. We therefore define the Taylor coefficients
\begin{equation}
 \ell_k(\Delta_0,S):=\left.\log\frac{\gamma_6(\Delta_0,S)f(\gamma)}{\gamma}
 \right|_{\gamma^k},\qquad k\geq1.
 \label{eq:paper-spin-logarithm}
\end{equation}
Then $\gamma/f(\gamma)=\gamma_6\exp\bigl(-\sum_k\ell_k\gamma^k\bigr)$, and
\eqref{eq:paper-lagrange-inversion} becomes
\begin{equation}
 \gamma_{6m}=\frac{\gamma_6^m}{m}
       \left.\exp\!\left(-m\sum_{k\geq1}\ell_k\gamma^k\right)\right|_{\gamma^{m-1}},
 \label{eq:paper-lagrange}
\end{equation}
which for $m=2,3,4$ gives
\begin{equation}
\begin{gathered}
 \gamma_{12}=-\ell_1\gamma_6^2,\\
 \gamma_{18}=\Bigl(\tfrac32\ell_1^2-\ell_2\Bigr)\gamma_6^3,\\
 \gamma_{24}=\Bigl(-\tfrac83\ell_1^3+4\ell_1\ell_2-\ell_3\Bigr)\gamma_6^4,
\end{gathered}
 \label{eq:paper-lagrange-low-orders}
\end{equation}
with the arguments $(\Delta_0,S)$ suppressed.

We obtain the coefficients $\ell_k$ from the Taylor series of
$\log\Gamma(a+x)$. Its coefficient of $x$ is the digamma function
$\psi(a)$, and its coefficient of $x^k$, $k\geq2$, is
$(-1)^k\zeta(k,a)/k$, with the Hurwitz Zeta Function
$\zeta(k,a)=\sum_{n\geq0}(n+a)^{-k}$~\cite{DLMF}. At the arguments
$a=1/2$, $3/4$ and $1/4$ that occur in $\mathcal P$, the Hurwitz values
reduce to the Riemann zeta and Dirichlet beta values
\begin{equation}
 \zeta(k):=\sum_{j\geq1}\frac1{j^k},\qquad
 \beta(k):=\sum_{j\geq0}\frac{(-1)^j}{(2j+1)^k},\qquad k>1,
 \label{eq:paper-zeta-beta-definitions}
\end{equation}
namely
\begin{equation}
 \zeta(k,1/2)=(2^k-1)\zeta(k),\qquad
 \zeta(k,3/4)=\frac{4^k}{2}\bigl((1-2^{-k})\zeta(k)-\beta(k)\bigr),
 \label{eq:paper-hurwitz-residue-classes}
\end{equation}
and $\zeta(k,1/4)$ is the same with $+\beta(k)$. For the vacuum the even
zeta values cancel, and
\begin{equation}
 \ell_1(3/2,0)=\log2,\qquad
 \ell_k(3/2,0)=\begin{cases}
 -2\beta(k)/k,&k\geq2\text{ even},\\[2pt]
 (2^{k+1}-4)\zeta(k)/(k4^k),&k\geq3\text{ odd},
 \end{cases}
 \label{eq:paper-vacuum-h}
\end{equation}
where $\beta(2)$ is Catalan's
constant. For the scalar with $\Delta_0=5/2$, the first state with
$\eta=1$, the pair $\Gamma(1/4\pm\gamma/4)$ replaces the pair
$\Gamma(3/4\pm\gamma/4)$ of the vacuum, which reverses the sign of the
beta values, and a factor $(1+\gamma)^2$ appears,
\begin{equation}
 \ell_1(5/2,0)=2+\log2,\qquad
 \ell_k(5/2,0)=
 \begin{cases}
 2(\beta(k)-1)/k,&k\geq2\text{ even},\\[2pt]
 (2^{k+1}-4)\zeta(k)/(k4^k)+2/k,&k\geq3\text{ odd}.
 \end{cases}
 \label{eq:paper-zero-charge-second-seed}
\end{equation}
For other $n$ and $S$ the factors $R_{2n}R_{2n+S}$ add finite rational
sums to these values.

Inserting \eqref{eq:paper-vacuum-h} into
\eqref{eq:paper-lagrange-low-orders}, we find the coefficients of the
2D vacuum,
\begin{equation}
 \begin{aligned}
 \gamma_{12}(3/2,0)&=-(\log2)\,\gamma_{6}(3/2,0)^2,\\
 \gamma_{18}(3/2,0)&=\bigl(\beta(2)+\tfrac32\log^22\bigr)\gamma_{6}(3/2,0)^3,\\
 \gamma_{24}(3/2,0)&=-\left(\tfrac83\log^32+4\beta(2)\log2
                 +\tfrac1{16}\zeta(3)\right)\gamma_{6}(3/2,0)^4.
 \end{aligned}
 \label{eq:paper-vacuum-coefficients}
\end{equation}
On the lowest family the factor $R_S$ adds its logarithmic derivative at
zero to $\ell_1(3/2,0)=\log2$, so that the first correction
$\gamma_{12}(3/2+S,S)=-\ell_1(3/2+S,S)\,\gamma_6(3/2+S,S)^2$ is
\begin{equation}
 \begin{aligned}[b]
 \gamma_{12}(3/2+S,S)={}&\gamma_6(3/2+S,S)^2\\
 &\times\left(
 -\log2+\sum_{j=0}^{S/2-1}\left(
 \frac1{4j+1}+\frac1{4j+2}-\frac1{4j+3}-\frac1{4j+4}
 \right)\right).
 \end{aligned}
 \label{eq:paper-d2-spin}
\end{equation}
In the second sequence, for example, the scalar with $\Delta_0=5/2$ has
\begin{equation}
 \left.\gamma\right|_{\Delta_0=5/2,\,S=0}
 =16\xi^6-256(2+\log2)\xi^{12}+O(\xi^{18}).
 \label{eq:paper-zero-charge-weak-examples}
\end{equation}

It remains to express these coefficients through the K3 periods of
Section~\ref{sec:free-elliptic-periods} and their iterated integrals.
The vacuum value $\gamma_6(3/2,0)$ is $-4\pi^2$ times the square of the K3
period $H$ at $\omega=0$, \eqref{eq:paper-cm-period},
\begin{equation}
 \gamma_6(3/2,0)=-4\pi^2H(0)^2=-\frac{4F(1/2)^2}{\pi}.
 \label{eq:paper-gamma6-k3-period}
\end{equation}
Beyond leading order, the expansion in $d$ of the densities
\eqref{eq:paper-endpoint-hg} is the iterated integral
\eqref{eq:paper-geometric-iterated-transport} of the vacuum letters at
$c_{-1}=0$. The values \eqref{eq:paper-V} of their transforms at
$u=i/4$ combine into the Gamma functions of the spectral equation. The
even zeta values and the odd beta values cancel in the coefficients
$\ell_k$, as \eqref{eq:paper-vacuum-h} and
\eqref{eq:paper-zero-charge-second-seed} show, and the rational factors
cannot reintroduce them. By \eqref{eq:paper-lagrange}, the normalised
2D coefficients on both sequences therefore contain only $\log2$, the even
beta values and the odd zeta values,
\begin{equation}
 \frac{\gamma_{6m}(\Delta_0,S)}{\gamma_6(\Delta_0,S)^m}
 \in\mathbb Q[\log2,\beta(2),\beta(4),\ldots,
                       \zeta(3),\zeta(5),\ldots],
 \qquad m\geq1.
 \label{eq:paper-sv-result}
\end{equation}
For the vacuum this ratio has uniform weight $m-1$, where $\log2$
has weight one and $\beta(k)$ and $\zeta(k)$ have weight $k$. In
Section~\ref{sec:even-spin-single-valuedness} we show that all these
constants are single-valued periods.

The 1D zero-charge states start (on the root
$\varepsilon^-_{\mathrm{1D}}$) at the same points, namely $d_{\mathrm{1D}}=2\mathcal S+\eta$ with even $\mathcal S$, and they
form the two sequences $\eta=0$ and $\eta=1$ as in 2D. We
expand $\gamma_{\mathrm{1D}}$ in powers of $\xiD^6$, with coefficients
$\gamma_{6m,\mathrm{1D}}$, as in \eqref{eq:paper-anomalous-expansion}, so that
$d_{\mathrm{1D}}=2\mathcal S+\eta+2\gamma_{\mathrm{1D}}$. The trigonometric coefficients of
\eqref{eq:paper-dc-spectral} have period four in $d_{\mathrm{1D}}$, so both roots obey
$\varepsilon^\pm_{\mathrm{1D}}(d_{\mathrm{1D}}+4)=R_2(d_{\mathrm{1D}})\,\varepsilon^\pm_{\mathrm{1D}}(d_{\mathrm{1D}})$, and the
spectral equation of each 1D zero-charge state becomes
\begin{equation}
 \xiD^6=\varepsilon^-_{\mathrm{1D}}(\eta+2\gamma_{\mathrm{1D}})\,
        R_{\mathcal S}(\eta+2\gamma_{\mathrm{1D}}).
 \label{eq:paper-dc-all-exact-1d}
\end{equation}
The rational factor $R_{\mathcal S}$ raises the free dimension by $\mathcal S$, as $R_{2n}$ raises the weight
$h$ by $2n$ in \eqref{eq:paper-zero-charge-all-exact}. The right-hand side of
\eqref{eq:paper-dc-all-exact-1d} vanishes linearly at $\gamma_{\mathrm{1D}}=0$, as in 2D, and
for the 1D state with the labels $\mathcal S$ and $\eta$ we find
\begin{equation}
 \gamma_{6,\mathrm{1D}}(\Delta_{0,\mathrm{1D}})=
 \begin{cases}
 \gamma_{6,\mathrm{1D}}(3/4)/R_{\mathcal S}(0),&\eta=0,\\[4pt]
 16/\bigl(\sqrt\pi\,R_{\mathcal S}(1)\bigr),&\eta=1,
 \end{cases}
 \label{eq:paper-dc-leading-1d}
\end{equation}
where
\begin{equation}
 \gamma_{6,\mathrm{1D}}(3/4)=-\frac{24\pi^{3/2}}{\Gamma(3/4)^4},
\end{equation}
is the coefficient of the 1D vacuum.

In 1D the higher coefficients follow in the same way as in 2D. For the 1D vacuum, i.e.\ $\mathcal S=\eta=0$,
the condition \eqref{eq:paper-dc-all-exact-1d} reads
$\xiD^6=\varepsilon^-_{\mathrm{1D}}(2\gamma_{\mathrm{1D}})$, and
\eqref{eq:paper-lagrange-low-orders}, applied to this function, gives
\begin{equation}
 \begin{aligned}
 \gamma_{12,\mathrm{1D}}(3/4)&=-\Bigl(\log2+\tfrac{11}{36}\pi\Bigr)\gamma_{6,\mathrm{1D}}(3/4)^2,\\
 \gamma_{18,\mathrm{1D}}(3/4)&=\Bigl(\tfrac32\bigl(\log2+\tfrac{11}{36}\pi\bigr)^2
   +2\beta(2)+\tfrac{37}{288}\pi^2\Bigr)\gamma_{6,\mathrm{1D}}(3/4)^3,\\
 \gamma_{24,\mathrm{1D}}(3/4)&=-\Bigl(\tfrac83\bigl(\log2+\tfrac{11}{36}\pi\bigr)^3
   +4\bigl(2\beta(2)+\tfrac{37}{288}\pi^2\bigr)\bigl(\log2+\tfrac{11}{36}\pi\bigr)\\
   &\qquad\quad+\tfrac14\zeta(3)+\tfrac{967}{69984}\pi^3\Bigr)\gamma_{6,\mathrm{1D}}(3/4)^4.
 \end{aligned}
 \label{eq:paper-dc-vacuum-1d}
\end{equation}
We note that, in addition to the constants of \eqref{eq:paper-sv-result}, the weak coupling expansions of 1D dimensions
contain powers of $\pi$. In Section \ref{sec:paper-dc-sv-map} we will explain how the 1D spectrum generates the 2D one under the single-valued map.

\section{States with non-zero transfer charge}
\label{sec:odd-spin}

At non-zero charge the Mellin equation \eqref{eq:paper-joint-operator} is
no longer hypergeometric, and we construct these states perturbatively in
$\xi^6$ around their zero-coupling limits, with the methods of
Sections~\ref{sec:scalar-geometry} and~\ref{sec:solution-geometry}. In
the cases we study, the undotted Mellin densities at zero coupling are
K3 periods and the dotted ones are their images under the maps of
Section~\ref{sec:iterated-away-vacuum}. The gluing equations
\eqref{eq:paper-gluing-components} and the conditions
\eqref{eq:paper-source-residues} need the values of the Q-functions at
$u=-i/4$. We read them off at $\omega=0$ as in
Section~\ref{sec:charged-values}, and at higher orders we obtain them
from iterated integrals of the K3 periods. After finding the charges
 at zero coupling, we construct their Mellin densities and values
and obtain the leading term of the anomalous dimension for five pairs.
We then compute the next-to-leading term, in detail at spin three and
more briefly for the other four pairs. At the end of
Sections~\ref{sec:charged-state-overview}, \ref{sec:paper-charged-examples}
and~\ref{sec:spin-three-second-order} we add the 1D results.

\subsection{The charged states at zero coupling}
\label{sec:charged-state-overview}

We consider charged states with the lowest free dimension at their spin,
$\Delta_0=3/2+S$, so that $d=\gamma$ vanishes at zero coupling. As for
the anomalous dimension in \eqref{eq:paper-anomalous-expansion}, we expand
the transfer charges and the gluing parameter $c$ in $\xi^6$,
\begin{equation}
 c_{-1}=\sum_{k\geq0}c_{-1}^{(k)}\xi^{6k},\qquad
 \dot c_{-1}=\sum_{k\geq0}\dot c_{-1}^{(k)}\xi^{6k},\qquad
 c=\sum_{k\geq1}c^{(k)}\xi^{6k}.
 \label{eq:paper-geometric-expansion}
\end{equation}
The Q-functions at zero
coupling carry a second subscript $0$, as in $q_{1,0}^\downarrow$. In
this subsection we find the zero-coupling charges $c_{-1}^{(0)}$ and
$\dot c_{-1}^{(0)}$. By
\eqref{eq:paper-pure-asymptotics} the first undotted Q-function at zero
coupling has the leading power $u^{d/2}=u^0$, and on the polynomial branches considered here it is the constant
$q_{1,0}^\downarrow=1$, which solves the undotted Baxter equation
\eqref{eq:paper-baxter} only if $c_{-1}^{(0)}=0$. Hence $c_{-1}^{(0)}=0$, and
the charge of these states is in the dotted sector. There the first
Q-function at zero coupling, $\dot q_{1,0}^\downarrow$, is a monic
polynomial of degree $S$.
With the dotted Baxter operator at zero coupling,
\begin{equation}
 (\mathcal B_Sq)(u):={}(u-\tfrac i4)^3q(u-i)+(u+\tfrac i4)^3q(u+i)-\left(2u^3-\left(S^2+\tfrac S2+\tfrac38\right)u\right)q(u),
 \label{eq:paper-free-baxter-operator}
\end{equation}
the dotted analogue of the Baxter equation \eqref{eq:paper-baxter} reads
\begin{equation}
 \mathcal B_S\dot q_{1,0}^\downarrow
 =\dot c_{-1}^{(0)}\,\dot q_{1,0}^\downarrow .
 \label{eq:paper-charged-free-baxter}
\end{equation}
The operator maps polynomials of degree $S$ to polynomials of degree
$S$ and we can see \eqref{eq:paper-charged-free-baxter} as an eigenvalue problem in the space of polynomials of degree at most $S$. The eigenvalues come in
pairs $\pm\dot c_{-1}^{(0)}$, the two members of a charged pair. A
single-trace operator must also be invariant under the cyclic shift of
its fields, $U=1$ in \eqref{eq:paper-source-residues}, which at zero
coupling reads~\cite{Ekhammar2025}
\begin{equation}
 U=\frac{\dot q_{1,0}^\downarrow(-i/4)}{\dot q_{1,0}^\downarrow(i/4)}=1.
 \label{eq:paper-charged-free-cyclicity}
\end{equation}
For example, at $S=3$ the four eigenvalues obey
$\bigl((\dot c_{-1}^{(0)})^2-1155/64\bigr)
\bigl((\dot c_{-1}^{(0)})^2-75/64\bigr)=0$. The pair with
$(\dot c_{-1}^{(0)})^2=75/64$ has $U=e^{\pm2\pi i/3}$ and does not
describe single-trace operators. The other pair is the spin-three pair,
\begin{equation}
 \begin{gathered}
 \dot c_{-1}^{(0)}=\pm\frac{\sqrt{1155}}8,\quad
 \dot q_{1,0}^\downarrow(u)=u^3+\frac{2\dot c_{-1}^{(0)}}{11}u^2
                    +\frac{u}{16}-\frac{\dot c_{-1}^{(0)}}{616},\quad
 \dot q_{1,0}^\downarrow(\pm i/4)=-\frac{\dot c_{-1}^{(0)}}{77}.
 \end{gathered}
 \label{eq:paper-odd-polynomial}
\end{equation}
Charged pairs also occur at even spin. At $S=6$, for example, the
eigenvalues include $\dot c_{-1}^{(0)}=0$, the lowest zero-charge state of
Section~\ref{sec:even-spectrum}, and the pair
$\dot c_{-1}^{(0)}=\pm\sqrt{21507}/4$, with the same free dimension
$\Delta_0=15/2$. Table~\ref{tab:paper-charged-mellin-examples} lists the
pairs at the spins three, five, six, seven and eight that we study below.

There are no single-trace charged pairs at $S=1$, $2$ and $4$. Reversing the order of the
fields changes the sign of the charge, so a charged pair needs an operator that changes
sign under this reversal. At $S=1$ and $2$ there is none, and at $S=4$ the only one is a
total derivative,
\begin{equation*}
 \operatorname{tr}\bigl(\phi_1\,\bar\partial\phi_1\,\bar\partial^3\phi_1\bigr)
  -\operatorname{tr}\bigl(\bar\partial^3\phi_1\,\bar\partial\phi_1\,\phi_1\bigr)
 =\bar\partial\Bigl(\operatorname{tr}\bigl(\phi_1\,\bar\partial\phi_1\,\bar\partial^2\phi_1\bigr)
  -\operatorname{tr}\bigl(\bar\partial^2\phi_1\,\bar\partial\phi_1\,\phi_1\bigr)\Bigr),
\end{equation*}
which is not a primary operator. At each of $S=3$, $5$, $6$, $7$ and $8$ the same count
gives exactly one pair, so Table~\ref{tab:paper-charged-mellin-examples} has all the
single-trace pairs with $\Delta_0=3/2+S$ and $S\leq8$.

Turning to 1D, we find the charged pairs with $\eta=0$ at zero coupling using the same procedure. At their free dimension $\Delta_{\mathrm{1D}}=3/4+\mathcal S$ the 1D transfer polynomial has the coefficient
$\mathcal S^2+\mathcal S/2+3/8$ of \eqref{eq:paper-free-baxter-operator}, so the first 1D Q-function at
zero coupling solves \eqref{eq:paper-charged-free-baxter} with $\mathcal S$ in place of $S$ and
$c^{(0)}_{-1,\mathrm{1D}}$ in place of $\dot c_{-1}^{(0)}$, and the condition
\eqref{eq:paper-charged-free-cyclicity} selects the same pairs. Each 1D pair therefore
has the charge $c^{(0)}_{-1,\mathrm{1D}}=\dot c_{-1}^{(0)}$ and the Q-functions
$\kq_{i,0}^\downarrow=\dot q_{i,0}^\downarrow$ of the 2D pair with $S=\mathcal S$.

\subsection{Mellin densities and values at \texorpdfstring{$u=-i/4$}{u=-i/4}}
\label{sec:charged-free-solutions}

At zero coupling the undotted sector is the vacuum of
Section~\ref{sec:endpoint-bases}, with the Q-functions
$q_{1,0}^\downarrow=1$ and the normalised transform of the K3 period
$Q_2^{(0)}$ of \eqref{eq:paper-vacuum-free-periods}. In the dotted sector
the polynomial $\dot q_{1,0}^\downarrow$ is, in the Mellin representation,
a sum of contact terms at $\omega=0$
(Appendix~\ref{app:mellin-regularization}), and the second dotted
Q-function $\dot q_{2,0}^\downarrow$ remains to be constructed. The dotted
Mellin equation at zero coupling is
$\mathcal L_{2S,\dot c_{-1}^{(0)}}Q=0$, and its parameters
$d(d+1)/4=S(2S+1)/2$ and $\dot c_{-1}^{(0)}$ are not small, as in
Section~\ref{sec:iterated-away-vacuum}.
Appendix~\ref{app:odd-mellin-free} constructs the map
$G_{S,\dot c_{-1}^{(0)}}$ of \eqref{eq:paper-odd-mellin-map} explicitly
at spin three and gives the system that defines it for the other four
pairs of Table~\ref{tab:paper-charged-mellin-examples}, and
we use it to write the solutions of this equation as combinations of the
K3 periods and their derivatives with rational coefficients.

The second dotted Q-function has the asymptotics $u^{-S-1/2}$. By
Watson's lemma its Mellin density near $\omega=0$ is
$\omega^{S+1/2}$ times a power series in $\omega$. This density is
$G_{S,\dot c_{-1}^{(0)}}(Q_2^{(0)})$ divided by its coefficient of
$\omega^{S+1/2}$, because the map has rational
coefficients and $Q_2^{(0)}$ is the K3 period with only half-integer
powers of $\omega$, and $\dot q_{2,0}^\downarrow$ is its normalised
transform \eqref{eq:paper-mellin-normalized-endpoint}.

By
\eqref{eq:paper-charged-cauchy-amplitudes}, the values of the Q-functions at $u=-i/4$ follow from the
coefficients $\alpha_{\rm g}$ and $\alpha_{\rm d}$ of the growing and the
decaying power of the regular solution $Q_{\rm reg}$ of
\eqref{eq:paper-charged-cauchy-regular}. In the
dotted sector the equation $\mathcal L_{2S,-\dot c_{-1}^{(0)}}Q=0$ of $Q_{\rm reg}$ is
solved by $G_{S,-\dot c_{-1}^{(0)}}(Q)$ for every K3 period $Q$, according to \eqref{eq:paper-odd-mellin-map-property}. Since $p_0(1)=H(1)=1$, by \eqref{eq:paper-clausen}, we have
\begin{equation}
 Q_{\rm reg}=G_{S,-\dot c_{-1}^{(0)}}\bigl(\pi^{3/2}H\bigr).
 \label{eq:paper-charged-regular-solution}
\end{equation}
Applying
$G_{S,-\dot c_{-1}^{(0)}}$ to the decomposition
\eqref{eq:paper-charged-cusp-decomposition} of $\pi^{3/2}H$ gives
\begin{equation}
 Q_{\rm reg}=F(1/2)\,G_{S,-\dot c_{-1}^{(0)}}\bigl(Q_1^{(0)}\bigr)
 +\frac{\pi}{F(1/2)}\,G_{S,-\dot c_{-1}^{(0)}}\bigl(Q_3^{(0)}\bigr)
 -2\sqrt\pi\,G_{S,-\dot c_{-1}^{(0)}}\bigl(Q_2^{(0)}\bigr).
 \label{eq:paper-charged-regular-decomposition}
\end{equation}
The map $G_{S,-\dot c_{-1}^{(0)}}$ takes $Q_1^{(0)}$ and $Q_3^{(0)}$
to solutions whose leading power at $\omega=0$ is the growing power
$\omega^{-S}$, and $Q_2^{(0)}$ to a solution with half-integer powers
of $\omega$ only. Hence, at $d=2S$,
\begin{equation}
 \begin{gathered}
 \alpha_{\rm g}^{(0)}=
   F(1/2)\left.G_{S,-\dot c_{-1}^{(0)}}(Q_1^{(0)})\right|_{\omega^{-S}}
   +\frac{\pi}{F(1/2)}
    \left.G_{S,-\dot c_{-1}^{(0)}}(Q_3^{(0)})\right|_{\omega^{-S}},\\
 \dot q_{2,0}^\downarrow(-i/4)
   =\frac{(2S+\frac12)e^{-i\pi/4}}{i^S S!}\,\alpha_{\rm g}^{(0)},
 \end{gathered}
 \label{eq:paper-charged-free-endpoint-readout}
\end{equation}
which follows
from the polynomials $p_j$ and the
expansions \eqref{eq:paper-vacuum-free-periods}. For example, at $S=3$ these
coefficients are
\begin{equation}
 \left.G_{3,-\dot c_{-1}^{(0)}}\bigl(Q_1^{(0)}\bigr)\right|_{\omega^{-3}}
 =\frac{4i\dot c_{-1}^{(0)}}3,\qquad
 \left.G_{3,-\dot c_{-1}^{(0)}}\bigl(Q_3^{(0)}\bigr)\right|_{\omega^{-3}}
 =\frac{462}5,
 \label{eq:paper-charged-spin-three-coefficients}
\end{equation}
and \eqref{eq:paper-charged-free-endpoint-readout} becomes
\begin{equation}
 \dot q_{2,0}^\downarrow(-i/4)
 =e^{i\pi/4}\left(\frac{13i\dot c_{-1}^{(0)}F(1/2)}9
                   +\frac{1001\pi}{10F(1/2)}\right),
 \label{eq:paper-odd-mellin-free-endpoint-value}
\end{equation}
so the Q-functions at such special values are expressed in terms of K3 periods.
\subsection{The leading anomalous dimension}
\label{sec:paper-charged-examples}

At order $\xi^{6m}$, we write the 2D anomalous dimension as
$\gamma_{6m}(\Delta_0,S,\dot c_{-1}^{(0)})$ for both signs
of the charge. At order $\xi^6$ the coupling condition \eqref{eq:paper-source-residues} fixes $c^{(1)}$. The gluing equations
\eqref{eq:paper-gluing-components} then give one complex linear equation
for the real unknowns $\gamma_6(\Delta_0,S,\dot c_{-1}^{(0)})$ and $c_{-1}^{(1)}$,
with the zero-coupling values of Section~\ref{sec:charged-free-solutions}
as coefficients. Its real and imaginary parts determine both unknowns. The value
$\dot q_{1,0}^\downarrow(i/4)$ that enters is real, because the
polynomial has real coefficients and the cyclicity condition
\eqref{eq:paper-charged-free-cyclicity} equates its values at $\pm i/4$.
The solution is
\begin{equation}
 \begin{aligned}[b]
 \gamma_6(\Delta_0,S,\dot c_{-1}^{(0)})&=-\frac{4F(1/2)}{\pi}\,
          \dot q_{1,0}^\downarrow(i/4)\,
          \operatorname{Re}\frac{\alpha_{\rm g}^{(0)}}{i^SS!},\\
 c_{-1}^{(1)}&=-\frac{\dot q_{1,0}^\downarrow(i/4)}{F(1/2)}\,
          \operatorname{Im}\frac{\alpha_{\rm g}^{(0)}}{i^SS!},\qquad
 c^{(1)}=-\frac{2\dot q_{1,0}^\downarrow(i/4)^2}{2S+\frac12}.
 \end{aligned}
 \label{eq:paper-charged-leading-mellin}
\end{equation}
For example, at spin three, $\dot q_{1,0}^\downarrow(i/4)$ of
\eqref{eq:paper-odd-polynomial} and $\alpha_{\rm g}^{(0)}$ of
\eqref{eq:paper-charged-free-endpoint-readout} give
\begin{equation}
 \begin{aligned}[b]
 \gamma_6(9/2,3,\dot c_{-1}^{(0)})&=-\frac{5F(1/2)^2}{24\pi}
                           =\frac5{96}\gamma_6(3/2,0),\\
 c_{-1}^{(1)}&=\pm\frac{\sqrt{1155}\,\pi}{40F(1/2)^2},\\
 c^{(1)}&=-\frac{15}{16016},
 \end{aligned}
 \label{eq:paper-odd-first-coefficients}
\end{equation}
with the vacuum coefficient $\gamma_6(3/2,0)=-4F(1/2)^2/\pi$ of
\eqref{eq:paper-gamma6-k3-period}.
Table~\ref{tab:paper-charged-mellin-examples} collects five pairs.

\begin{table}[t]
\centering
\renewcommand{\arraystretch}{1.65}
\setlength{\tabcolsep}{4.5pt}
\small
\begin{tabular}{@{}c|c|c|c|c@{}}
 $S$ & $(\dot c_{-1}^{(0)})^2$
 & $\dot q_{1,0}^\downarrow(i/4)$
 & $-\dfrac{\pi\gamma_6(\Delta_0,S,\dot c_{-1}^{(0)})}{F(1/2)^2}$
 & $\chi(S,\dot c_{-1}^{(0)})$\\ \hline
 $3$&$1155/64$&$-\dot c_{-1}^{(0)}/77$&$5/24$&$611/1500$\\
 $5$&$5643/64$&$105\dot c_{-1}^{(0)}/14212$&$65/448$&$77296829/479115000$\\
 $6$&$21507/16$&$945/27968$&$221/3584$&$914392795019/1246178115000$\\
 $7$&$17043/64$&$-77\dot c_{-1}^{(0)}/6992$&$1105/9856$&$4384177729447/178203470445000$\\
 $8$&$51435/16$&$-675675/5293312$&$27625/551936$&$7521377465701907/10725208869375000$
\end{tabular}
\caption{The single-trace charged pairs studied in
Section~\ref{sec:odd-spin}, with $\Delta_0=3/2+S$ and
$c_{-1}^{(0)}=0$. Each row includes both signs of the dotted charge;
$\dot q_{1,0}^\downarrow$ is the first dotted Q-function of the pair at
zero coupling, $\gamma_6(\Delta_0,S,\dot c_{-1}^{(0)})$ its leading
coefficient, from \eqref{eq:paper-charged-leading-mellin}, and
$\chi(S,\dot c_{-1}^{(0)})$ the rational number in its next-to-leading
coefficient \eqref{eq:paper-other-pairs-second-order}.}
\label{tab:paper-charged-mellin-examples}
\end{table}

\begin{figure}[t]
\centering
\includegraphics[width=\textwidth]{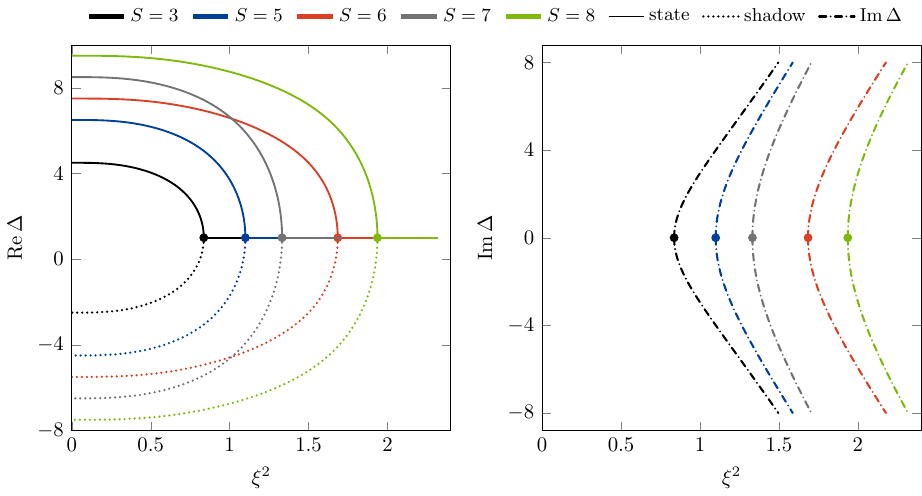}
\caption{The 2D charged pairs of
  Table~\ref{tab:paper-charged-mellin-examples} for $S=3$, $5$, $6$,
  $7$ and $8$ at finite coupling. The left panel shows the real part of
  $\Delta$ against $\xi^2$ for the states (solid) and their shadows
  (dotted), with $\Delta_{\text{shadow}}=2-\Delta$. The right panel
  shows both branches of the imaginary part as dot-dashed curves. For the values of the coupling greater than the critical value where the physical dimensions and shadows are both equal to 1, the dimensions have the form   $\Delta = 1\pm i \Im \Delta$. In this regime, the distinction between physical and shadow states is arbitrary.}
\label{fig:paper-charged}
\end{figure}

\begin{figure}[t]
\centering
\includegraphics[width=\textwidth]{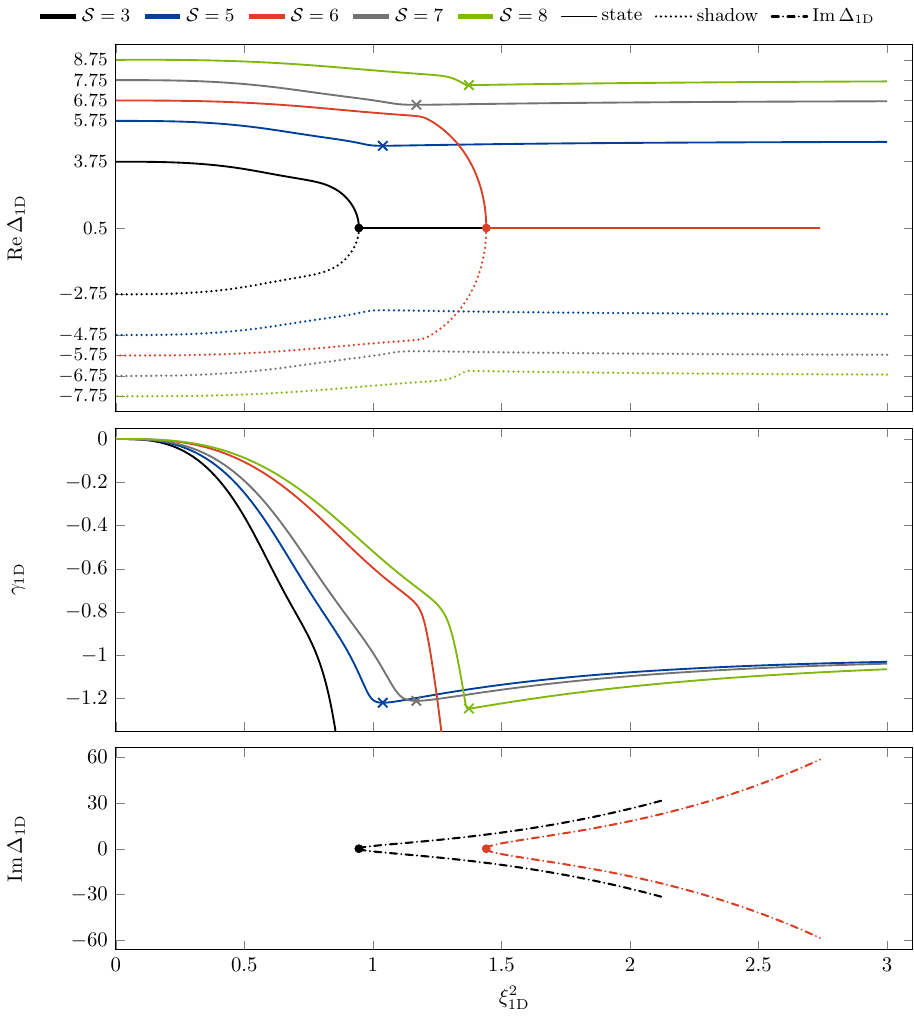}
\caption{The 1D charged pairs at finite coupling, against $\xiD^2$. The top panel shows the
real parts of $\Delta_{\mathrm{1D}}$ for the five states (solid) and of
$1-\Delta_{\mathrm{1D}}$ for their shadows (dotted). The states start
at their free dimensions $3/4+\mathcal S$ and the shadows at $1/4-\mathcal S$. The middle panel shows the anomalous dimensions
$\gamma_{\mathrm{1D}}=\Delta_{\mathrm{1D}}-3/4-\mathcal S$ of the states on an expanded scale.
The bottom panel shows both branches of $\mathrm{Im}\,\Delta_{\mathrm{1D}}$ as dot-dashed curves. The pairs with $\mathcal S=3$ and $\mathcal S=6$ meet their shadows at
$\Delta_{\mathrm{1D}}=1/2$, at $\xiD^2=0.9456$ and $1.4412$, where a point marks the meeting,
and their dimensions are complex beyond these points. The pairs with $\mathcal S=5$, $7$ and $8$ do not
reach their shadows: their dimensions have a minimum, marked by a cross, at $\xiD^2=1.039$,
$1.169$ and $1.374$, where $\Delta_{\mathrm{1D}}=4.531$, $6.540$ and $7.505$, and they stay
real up to $\xiD^2=3$, where our data end.}
\label{fig:paper-charged-1d}
\end{figure}

We find that the ratios of the leading coefficients of the 1D charged pairs and that of the
1D vacuum are the same as their 2D counterparts:
\begin{equation}
  \frac{\gamma_6(3/2+S,S,\dot c_{-1}^{(0)})}{\gamma_6(3/2,0)}
  =
 \frac{\gamma_{6,\mathrm{1D}}(3/4+ S,c^{(0)}_{-1,\mathrm{1D}})}{\gamma_{6,\mathrm{1D}}(3/4)},
 \label{eq:paper-dc-charged-ratio-1d}
\end{equation}
where the 1D pair has $\mathcal S=S$ and $\eta=0$. The ratios are one quarter of the values shown in the fourth column of
Table~\ref{tab:paper-charged-mellin-examples}: $5/96$, $65/1792$, $221/14336$,
$1105/39424$ and $27625/2207744$ for the five pairs.
Figures~\ref{fig:paper-charged} and~\ref{fig:paper-charged-1d} show the charged pairs of Table~\ref{tab:paper-charged-mellin-examples} of both theories at finite coupling.

The 1D pairs with $\mathcal S=5$, $7$ and $8$, which do not meet their shadows, extrapolate to
$\Delta_{0,\mathrm{1D}}-1$ at infinite coupling, like the zero-charge states with $\mathcal S\geq2$.
There are further charged states in both theories, at $S,\mathcal S\geq9$ and with $\eta=1$.
In 1D we find numerically one pair with $\eta=1$ at each $\mathcal S=1,\ldots,6$, which starts at
$\Delta_{0,\mathrm{1D}}=5/4+\mathcal S$ and moves down with the coupling. For example, the pair
with $\mathcal S=1$ has $c^{(0)}_{-1,\mathrm{1D}}=\pm\sqrt{15}/8$. In 2D there are also states with
both sectors charged at zero coupling~\cite{Ekhammar2025}.

\subsection{The next-to-leading order}
\label{sec:spin-three-second-order}

In this subsection we explicitly compute the next-to-leading order for
the particular value of the spin $S=3$, following the construction of
Section~\ref{sec:solution-geometry} in both sectors. For the other four pairs we use Multiple Gamma Sums, and we give the result
at the end of this subsection, together with the 1D one. Remarkably, periods of the same type
enter the anomalous dimensions at different spins and charges at
this order.

The prefactors in
\eqref{eq:paper-charged-cauchy-amplitudes} depend only on $d$, so at
order $\xi^6$ the relative change of each value at $u=-i/4$ is the change
of the logarithm of its prefactor plus the relative change of
$\alpha_{\rm g}$ or $\alpha_{\rm d}$,
\begin{equation}
 \begin{aligned}[b]
 \frac{q_1^\downarrow(-i/4)}{q_{1,0}^\downarrow(-i/4)}
 &=1+\left(\frac1{d+1/2}+\frac{i\pi}4
          +\frac12\psi\Bigl(\frac{1-d}2\Bigr)\right)
   \gamma_6(9/2,3,\dot c_{-1}^{(0)})\xi^6
+\frac{\delta\alpha_{\rm d}}{\alpha_{\rm d}^{(0)}}+O(\xi^{12}),\\
 \frac{q_2^\downarrow(-i/4)}{q_{2,0}^\downarrow(-i/4)}
 &=1+\left(\frac1{d+1/2}-\frac{i\pi}4
          -\frac12\psi\Bigl(1+\frac d2\Bigr)\right)
   \gamma_6(9/2,3,\dot c_{-1}^{(0)})\xi^6
+\frac{\delta\alpha_{\rm g}}{\alpha_{\rm g}^{(0)}}+O(\xi^{12}),
 \end{aligned}
 \label{eq:paper-odd-value-changes}
\end{equation}
where  $\alpha_{\rm g}^{(0)}$ and
$\alpha_{\rm d}^{(0)}$ are the coefficients at zero coupling, and
$\delta\alpha_{\rm g}$ and $\delta\alpha_{\rm d}$ are their first-order
changes.
Here $d$ takes its zero-coupling value $0$ in the undotted sector and
$6$ in the dotted one, where the same relations hold for
$\dot q_1^\downarrow$ and $\dot q_2^\downarrow$. The new input at this
order is therefore $\delta\alpha_{\rm g}$ and $\delta\alpha_{\rm d}$.

In the undotted sector, $d=\gamma_6(9/2,3,\dot c_{-1}^{(0)})\xi^6$ and
$c_{-1}=c_{-1}^{(1)}\xi^6$, so
both expansion parameters of \eqref{eq:paper-geometric-iterated-transport}
are of order $\xi^6$. The solution $Q_{\rm reg}$ solves the Mellin
equation with the opposite charge and
equals $\pi^{3/2}H$ at zero coupling, where
$\mathbf f=(\pi^{3/2},0,0)^{\top}$. To first order
\begin{equation}
 \mathbf f(\omega)={}\pi^{3/2}\begin{pmatrix}1\\0\\0\end{pmatrix}
 -\pi^{3/2}\xi^6\int_1^\omega\left(
   \frac{\gamma_6(9/2,3,\dot c_{-1}^{(0)})}4
   \begin{pmatrix}\tilde\lambda_2/2\\-\tilde\lambda_1\\\tilde\lambda_0\end{pmatrix}
   +ic_{-1}^{(1)}
   \begin{pmatrix}\lambda_2/2\\-\lambda_1\\\lambda_0\end{pmatrix}\right)
 +O(\xi^{12}),
 \label{eq:paper-odd-first-order-density}
\end{equation}
where $\lambda_n$ and $\tilde\lambda_n$ are the vacuum letters
\eqref{eq:paper-k3-letters}. The coefficients $\alpha_{\rm g}$ and $\alpha_{\rm d}$ follow from the values of
$v_1$ and $v_2$ of \eqref{eq:paper-geometric-endpoint-coefficients} at
$\omega=0$, and we show in Appendix~\ref{app:odd-dotted-green} that the derivatives entering the ratios (\ref{eq:paper-odd-value-changes}) are
\begin{equation}
 \begin{aligned}
 \frac{\delta\alpha_{\rm d}}{\alpha_{\rm d}^{(0)}}
 &=-\frac{\gamma_6(9/2,3,\dot c_{-1}^{(0)})\xi^6}8\,
   \int_1^0\bigl(\tilde\lambda_2-\pi^2\tilde\lambda_0\bigr)
   -\frac{ic_{-1}^{(1)}\xi^6}2\int_1^0\bigl(\lambda_2-\pi^2\lambda_0\bigr),\\
 \frac{\delta\alpha_{\rm g}}{\alpha_{\rm g}^{(0)}}
 &=-\frac{\gamma_6(9/2,3,\dot c_{-1}^{(0)})\xi^6}8\left(
   \int_1^0\bigl(\tilde\lambda_2+2\pi\tilde\lambda_1
                                +\pi^2\tilde\lambda_0\bigr)+12\right)\\
 &\quad-\frac{ic_{-1}^{(1)}\xi^6}2\int_1^0\bigl(\lambda_2+2\pi\lambda_1
                                           +\pi^2\lambda_0\bigr).
 \end{aligned}
 \label{eq:paper-odd-undotted-alpha}
\end{equation}
For three of these integrals we find the following exact expressions,
\begin{equation}
 \begin{gathered}
 \int_1^0\bigl(\tilde\lambda_2-\pi^2\tilde\lambda_0\bigr)=16+2\pi,\\
 \int_1^0\bigl(\tilde\lambda_2+2\pi\tilde\lambda_1+\pi^2\tilde\lambda_0\bigr)
 =4\pi-4\log2-12,\\
 \int_1^0\bigl(\lambda_2-\pi^2\lambda_0\bigr)=-\frac23F(1/2)^2.
 \end{gathered}
 \label{eq:paper-odd-undotted-finite-parts}
\end{equation}
With
$\psi(1)=-\gamma_{\rm E}$ and $\psi(1/2)=-\gamma_{\rm E}-2\log2$, where
$\gamma_{\rm E}$ is Euler's constant, \eqref{eq:paper-odd-value-changes} at
$d=0$ gives the undotted values
\begin{equation}
 \begin{aligned}
 \frac{q_1^\downarrow(-i/4)}{q_{1,0}^\downarrow(-i/4)}
 &=1+\xi^6\Bigl(\frac{i\pi}4-\frac\pi4-\frac{\gamma_{\rm E}}2-\log2\Bigr)
       \gamma_6(9/2,3,\dot c_{-1}^{(0)})\\
 &\quad+\frac{iF(1/2)^2}3\,c_{-1}^{(1)}\xi^6+O(\xi^{12}),\\
 \frac{q_2^\downarrow(-i/4)}{q_{2,0}^\downarrow(-i/4)}
 &=1+\xi^6\Bigl(2-\frac{i\pi}4-\frac\pi2+\frac{\gamma_{\rm E}}2
                        +\frac{\log2}2\Bigr)
       \gamma_6(9/2,3,\dot c_{-1}^{(0)})\\
 &\quad-\frac{ic_{-1}^{(1)}\xi^6}2\int_1^0\bigl(\lambda_2+2\pi\lambda_1
                                     +\pi^2\lambda_0\bigr)
   +O(\xi^{12}).
 \end{aligned}
 \label{eq:paper-odd-undotted-values}
\end{equation}

Through order $\xi^6$ the dotted Baxter equation has the parameter
$d+2S=6+\gamma_6(9/2,3,\dot c_{-1}^{(0)})\xi^6$ and the charge
$\dot c_{-1}=\dot c_{-1}^{(0)}+\dot c_{-1}^{(1)}\xi^6$. The gluing
equation $\dot\Omega_1{}^2=c\,\Omega_2{}^1$ at order $\xi^6$ fixes
\begin{equation}
 \dot c_{-1}^{(1)}=\frac{1079}{2310}\,\dot c_{-1}^{(0)}
                    \gamma_6(9/2,3,\dot c_{-1}^{(0)}).
 \label{eq:paper-odd-b1}
\end{equation}
To first
order the deviations \eqref{eq:paper-dotted-deviations} are
$\delta\kappa=13\gamma_6(9/2,3,\dot c_{-1}^{(0)})\xi^6/4$ and
$\delta c=-\dot c_{-1}^{(1)}\xi^6$, and the connection
\eqref{eq:paper-dotted-connection} gives
\begin{equation}
 \begin{aligned}
 \mathbf f(\omega)={}&\pi^{3/2}\begin{pmatrix}1\\0\\0\end{pmatrix}
 +\gamma_6(9/2,3,\dot c_{-1}^{(0)})\,\xi^6\int_\omega^1
   \frac{\dif\omega'}{(\omega')^2}\,
   \Phi^{-1}\begin{pmatrix}g_1\\g_2\\g_3\end{pmatrix}\\
 &\times\left(\frac{13}4\left(\frac1{\omega'}-\frac14
       +(\omega'-1)\partial_{\omega'}\right)+\frac{1079\,i\dot c_{-1}^{(0)}}{2310}\right)
   G\bigl(\pi^{3/2}H\bigr)+O(\xi^{12}),
 \end{aligned}
 \label{eq:paper-odd-dotted-density}
\end{equation}
with the column \eqref{eq:paper-charged-dotted-column}. The operator in
parentheses acts on $G(\pi^{3/2}H)$, and all functions are taken at
$\omega'$. By studying the solution at $\omega=0$, the growing and decaying constants at zero coupling are related to the change of basis vector
\eqref{eq:paper-geometric-endpoint-coefficients}, which at zero coupling is
$(v_1^{(0)},v_2^{(0)},v_3^{(0)})=(F(1/2),\allowbreak-2\sqrt\pi,\pi/F(1/2))$, by
\begin{equation}
 \alpha_{\rm g}^{(0)}=\frac{4i\dot c_{-1}^{(0)}}3\,v_1^{(0)}+\frac{462}5\,v_3^{(0)},\qquad
 \alpha_{\rm d}^{(0)}=\frac{8i\dot c_{-1}^{(0)}}{15015}\,v_2^{(0)} .
 \label{eq:paper-odd-dotted-alpha}
\end{equation}
We
write the relative changes as
\begin{equation}
 \frac{\delta\alpha_{\rm g}}{\alpha_{\rm g}^{(0)}}
 =\mathcal D_{\rm g}\,\gamma_6(9/2,3,\dot c_{-1}^{(0)})\,\xi^6,\qquad
 \frac{\delta\alpha_{\rm d}}{\alpha_{\rm d}^{(0)}}
 =\mathcal D_{\rm d}\,\gamma_6(9/2,3,\dot c_{-1}^{(0)})\,\xi^6.
 \label{eq:paper-odd-dotted-D-definition}
\end{equation}
In Appendix~\ref{app:odd-dotted-green} we show that $\mathcal D_{\rm g}$
and $\mathcal D_{\rm d}$ follow from the values of
\eqref{eq:paper-odd-dotted-alpha} at $\omega=0$,
\begin{equation}
 \begin{aligned}
 \frac{4i\dot c_{-1}^{(0)}}3\,v_1(0)+\frac{462}5\,v_3(0)
 &=\alpha_{\rm g}^{(0)}\left(1+\left(\mathcal D_{\rm g}+\frac{21}{104}\right)
     \gamma_6(9/2,3,\dot c_{-1}^{(0)})\xi^6\right)+O(\xi^{12}),\\
 v_2(0)
 &=-2\sqrt\pi\left(1+\left(\mathcal D_{\rm d}+\frac{18}{65}\right)
     \gamma_6(9/2,3,\dot c_{-1}^{(0)})\xi^6\right)+O(\xi^{12}),
 \end{aligned}
 \label{eq:paper-odd-dotted-constants}
\end{equation}
where $v_j(0)$ are the (regularised) values at $\omega=0$ of the
coefficients $v_j$ of the first-order solution
\eqref{eq:paper-odd-dotted-density}, and $\alpha_{\rm g}^{(0)}$ is the
zero-coupling value
\eqref{eq:paper-charged-free-endpoint-readout}. In the basis of the K3
periods $Q_j^{(0)}$, the last column of the inverse of the matrix of
these periods and their Euler derivatives is
$2\omega\bigl(Q_3^{(0)},-2Q_2^{(0)},Q_1^{(0)}\bigr)^{\top}$, by
\eqref{eq:paper-charged-cusp-decomposition}. With
\eqref{eq:paper-odd-dotted-density},
\eqref{eq:paper-geometric-endpoint-coefficients} and
\eqref{eq:paper-odd-dotted-constants}, the two constants are therefore
integrals of K3 periods,
\begin{equation}
 \begin{aligned}[b]
 \mathcal D_{\rm g}&=-\frac{21}{104}+\frac{2}{\alpha_{\rm g}^{(0)}}\int_0^1
   \frac{\dif\omega}{\omega^2}\,
   \mathcal V\Bigl(\omega\Bigl(\frac{4i\dot c_{-1}^{(0)}}{3}Q_3^{(0)}
     +\frac{462}{5}Q_1^{(0)}\Bigr)\Bigr)\,\mathcal J,\\
 \mathcal D_{\rm d}&=-\frac{18}{65}+\frac{2}{\sqrt\pi}\int_0^1
   \frac{\dif\omega}{\omega^2}\,
   \mathcal V\bigl(\omega Q_2^{(0)}\bigr)\,\mathcal J,
 \end{aligned}
 \label{eq:paper-odd-dotted-D-letters}
\end{equation}
regularised as in Section~\ref{sec:iterated-k3-periods}. Here
\begin{equation}
 \mathcal V:=g_3-g_2\left(\vartheta+\frac{3(1-\omega)}{2\omega}\right)
   +g_1\left(\vartheta\left(\vartheta+\frac{3(1-\omega)}{2\omega}\right)
   -\frac{3(1-\omega)}{4\omega}\right)
\end{equation}
is the operator of \eqref{eq:paper-charged-dotted-column}, and
\begin{equation}
 \mathcal J:=\left(\frac{13}4\left(\frac1\omega-\frac14
       +\vartheta\right)+\frac{1079\,i\dot c_{-1}^{(0)}}{2310}\right)
   G\bigl(\pi^{3/2}H\bigr)
\end{equation}
is the function on which the column acts in
\eqref{eq:paper-odd-dotted-density}. Written out with
\eqref{eq:paper-tau-derivative} and \eqref{eq:paper-elliptic-picard-fuchs},
both integrands are combinations of the K3 letters
\eqref{eq:paper-dotted-letters} with $l\le2$, $n\le2-l$ and $j\le4-l$,
with coefficients rational in $\omega$. With $\psi(4)=11/6-\gamma_{\rm E}$ and
$\psi(-5/2)=46/15-\gamma_{\rm E}-2\log2$,
\eqref{eq:paper-odd-value-changes} at $d=6$ gives the dotted values
\begin{equation}
 \begin{aligned}
 \frac{\dot q_1^\downarrow(-i/4)}{\dot q_{1,0}^\downarrow(-i/4)}
 &=1+\xi^6\gamma_6(9/2,3,\dot c_{-1}^{(0)})
   \left(\mathcal D_{\rm d}+\frac2{13}+\frac{23}{15}
         -\frac{\gamma_{\rm E}}2-\log2+\frac{i\pi}4\right)+O(\xi^{12}),\\
 \frac{\dot q_2^\downarrow(-i/4)}{\dot q_{2,0}^\downarrow(-i/4)}
 &=1+\xi^6\gamma_6(9/2,3,\dot c_{-1}^{(0)})
   \left(\mathcal D_{\rm g}+\frac2{13}-\frac{11}{12}
         +\frac{\gamma_{\rm E}}2-\frac{i\pi}4\right)+O(\xi^{12}).
 \end{aligned}
 \label{eq:paper-odd-dotted-values}
\end{equation}

With these values, the gluing equations \eqref{eq:paper-gluing-components}
and the coupling and cyclicity conditions
\eqref{eq:paper-source-residues} at order $\xi^{12}$ fix the new
coefficients $\gamma_{12}(9/2,3,\dot c_{-1}^{(0)})$ and
$c^{(2)}$. The anomalous dimension depends on the two
constants
\begin{equation}
 \begin{aligned}[b]
 \mathcal C&\mathrel{:=}\pi F(1/2)\int_1^0\bigl(\lambda_1+\pi\lambda_0\bigr)
 =\frac{F(1/2)^3}3+\frac{F(1/2)}2\int_1^0\bigl(\lambda_2+2\pi\lambda_1
                                             +\pi^2\lambda_0\bigr),\\
 \mathcal D&\mathrel{:=}
 \frac{125F(1/2)^7}{8316\pi^3}\biggl(\frac{1914}{1625}+\frac{3\pi}4-\frac{\log2}2
 {}+\operatorname{Re}
 \left(                        \mathcal D_{\rm g}+ \mathcal D_{\rm d}- \left(\frac{96i\pi\dot c_{-1}^{(0)}}{25F(1/2)^2}\right)
                        (\mathcal D_{\rm g}-                        \mathcal D_{\rm d})
                      \right)\biggr),
 \end{aligned}
 \label{eq:paper-odd-C-integral}
\end{equation}
and we find
\begin{equation}
 \gamma_{12}(9/2,3,\dot c_{-1}^{(0)})={}
 -\gamma_6(9/2,3,\dot c_{-1}^{(0)})^2\left(\log2+\frac{611}{1500}\right)
 +\frac{4F(1/2)}{\pi}\bigl(c_{-1}^{(1)}\bigr)^2\,\bigl(\mathcal C+\mathcal D\bigr).
 \label{eq:paper-odd-two-period-coefficient}
\end{equation}

We can also write $\mathcal C$ and $\mathcal D$ in terms of integrals over
the modular parameter $\tau$ of \eqref{eq:paper-periods}, with new letters
in place of the K3 letters. This change of letters will be
useful in Section~\ref{sec:paper-sv-iterated} to understand the
single-valuedness of the spectrum. With $m$, $\omega=(1-2m)^2$ and $H$ the
functions of $\tau$ of Section~\ref{sec:free-elliptic-periods}, we define
\begin{equation}
 \begin{gathered}
 f_{\mathcal C}:=\sqrt{1-\omega}\,H^3\biggl((1-2m)-\frac{2}{1-2m}\biggr),\\
 f_{\mathcal D}:=\sqrt{1-\omega}\,H^3\biggl(3(1-2m)-\frac{150}{1-2m}
   +\frac{432}{(1-2m)^3}-\frac{288}{(1-2m)^5}\biggr),
 \end{gathered}
 \label{eq:paper-odd-CD-forms}
\end{equation}
where $\sqrt{1-\omega}$ is continued analytically from its positive values at
$0<\omega<1$, and find
\begin{equation}
 \begin{gathered}
 \mathcal C=-\frac{i\pi F(1/2)}{2}\int_{i\infty}^{i}
   f_{\mathcal C}(\tau)\,(\pi+i\pi\tau)^2\,\dif\tau,\\
 \mathcal D=\frac{2F(1/2)^5}{\pi^2}-\frac{11F(1/2)^7}{72\pi^3}
   -\frac{iF(1/2)^5}{288\pi}\int_{i\infty}^{i}
   f_{\mathcal D}(\tau)\,(\pi-i\pi\tau)^2\,\dif\tau,
 \end{gathered}
 \label{eq:paper-odd-CD-modular}
\end{equation}
along the imaginary axis, with the second integral regularised by
\eqref{eq:paper-regularization}.

We also find the following exact relations for $\mathcal D_{\rm d}$
and $\mathcal D$,
\begin{equation}
 \begin{aligned}[b]
 \mathcal D_{\rm d}&=-\frac\pi4-\frac{5168}{3003}
   +\frac{8i\pi^2\dot c_{-1}^{(0)}}{25F(1/2)^2},\\
 \mathcal D&=
   -\frac{F(1/2)^3}3+\frac{125F(1/2)^7}{8316\pi^3}\biggl(-\frac{15682}{28875}+\frac\pi2-\frac{\log2}2
   {}+\operatorname{Re}\left(\left(1-\frac{96i\pi\dot c_{-1}^{(0)}}{25F(1/2)^2}\right)
                        \mathcal D_{\rm g}\right)\biggr).
 \end{aligned}
 \label{eq:paper-odd-Dd-value}
\end{equation}

At leading order the K3 period $H$ enters only through its value at
$\omega=0$. At next-to-leading order the anomalous dimension also
contains $\mathcal C$ and $\mathcal D$. Here $\mathcal C$ and the
Multiple Gamma Sum inside $\mathcal D$ are values at $\omega=0$ of
length-one iterated integrals of the K3 letters, and we have not
expressed them through the constants of the zero-charge spectrum. With
the kernel $g$ of \eqref{eq:paper-gamma-kernel}, they are the Multiple
Gamma Sums
\begin{equation}
  \begin{aligned}[b]
 \mathcal C={}&\sum_{n\geq0}g(n+1)
       \left(\sum_{j=0}^ng\bigl(j+\tfrac12\bigr)\right)^2,\\
 \mathcal D={} &\frac{F(1/2)^6}{\pi^3}\left(\frac{\pi}{F(1/2)}
   +\sum_{n\geq0}\Bigl(n+\frac34\Bigr)g(n+1)
   \left(\sum_{j=0}^n\Bigl(j+\frac14\Bigr)g\bigl(j+\tfrac12\bigr)\right)^2             \right)
 \end{aligned}
  \label{eq:paper-odd-CD-gamma-sum}\\
\end{equation}
where the last sum diverges and we regularise it according to \eqref{eq:paper-mgs-finite-part}. Numerically, we have
\begin{equation}
 \begin{gathered}
 \int_1^0\bigl(\lambda_2+2\pi\lambda_1+\pi^2\lambda_0\bigr)\simeq-7.08756,\qquad
 \mathcal D_{\rm g}\simeq0.61288\pm0.18882\,i,\\
 \mathcal C\simeq128.13943,\qquad
 \mathcal D\simeq1037.04368,\qquad
 \frac{\gamma_{12}(9/2,3,\dot c_{-1}^{(0)})}
      {\gamma_6(9/2,3,\dot c_{-1}^{(0)})^2}\simeq 0.3208.
 \end{gathered}
 \label{eq:paper-odd-numerical-ratio}
\end{equation}

Solving the other four pairs of Table~\ref{tab:paper-charged-mellin-examples}
by Multiple Gamma Sums, we find the following result\footnote{The proof is a long and currently unilluminating calculation, which we do not give here.} for the next-to-leading
term of each of the five pairs,
\begin{equation}
 \gamma_{12}(\Delta_0,S,\dot c_{-1}^{(0)})={}-\gamma_6(\Delta_0,S,\dot c_{-1}^{(0)})^2
   \bigl(\log2+\chi(S,\dot c_{-1}^{(0)})\bigr)
 +\frac{4F(1/2)}{\pi}\bigl(c_{-1}^{(1)}\bigr)^2
 \left(\mathcal C+\mathcal D\right),
 \label{eq:paper-other-pairs-second-order}
\end{equation}
where, besides the first-order coefficients, only the rational number
$\chi(S,\dot c_{-1}^{(0)})$ depends on the pair, through its spin and its
charge. The values of $\chi(S,\dot c_{-1}^{(0)})$ are reported for these five pairs in Table~\ref{tab:paper-charged-mellin-examples}.

The 1D quantisation conditions give for the charged pairs
\begin{equation}
\begin{aligned}[b]
 \gamma_{12,\mathrm{1D}}(\Delta_{0,\mathrm{1D}},c^{(0)}_{-1,\mathrm{1D}})
 ={}&-\gamma_{6,\mathrm{1D}}(\Delta_{0,\mathrm{1D}},c^{(0)}_{-1,\mathrm{1D}})^2
   \left(\log2+\frac{11\pi}{36}+2\chi(S,\dot c_{-1}^{(0)})\right)\\
 &+\frac{288}{\pi F(1/2)}\bigl(c_{-1}^{(1)}\bigr)^2
  \left(\frac{5F(1/2)^3}{18}+\mathcal D\right),
 \end{aligned}
 \label{eq:paper-dc-second-order}
\end{equation}
where $\chi(S,\dot c_{-1}^{(0)})$ and $c_{-1}^{(1)}$ are those of the
2D pair with $S=\mathcal S$. Written with these 2D numbers, \eqref{eq:paper-dc-second-order} is exact
at $\mathcal S=3$, and holds numerically to 51 digits at $\mathcal S=5,\ldots,8$.

\section{Single-valued 2D spectrum as a double copy of 1D}
\label{sec:even-spin-single-valuedness}

In four dimensions the weak-coupling coefficients of the $J=3$ vacuum were observed to be single-valued Multiple Zeta
Values~\cite{Gurdogan2021CosmicWheels}. Single-valued polylogarithms also
enter the representation of wheel periods by graphical
functions~\cite{Schnetz2014Graphical}. In~\cite{DoroudianiGurdoganJulius2026KZ} the authors have shown that the anomalous
dimensions are  single-valued for any $J$ because of the gluing condition of the
QSC~\cite{Gromov2018Fishnet}. The Mellin densities of
the four-dimensional Q-functions solve a Knizhnik--Zamolodchikov
equation, and the gluing condition amounts to a single-valued pairing of
its solutions. This pairing results in the single-valued versions of the
periods, here the single-valued Multiple Zeta
Values~\cite{BrownSVPeriods,BrownDupont2021DoubleCopy}.

The two-dimensional QSC follows a similar structure. In
Section~\ref{sec:iterated-k3-periods} we wrote the Mellin equation as a
first-order system that resembles a Knizhnik--Zamolodchikov equation,
with coefficients built from periods of the family of K3 surfaces. The eigenvalue
$\mathbb Q_+$ of the Baxter Q-operator \eqref{eq:paper-q-operator}
combines an undotted and a dotted sector in a particular way prescribed by the gluing conditions. In this section we investigate the
single-valuedness of the periods that we come across in the 2D spectrum and how the single-valued map is a result of a double copy procedure
relating the 1D spectrum to the 2D one.

In particular, in Section~\ref{sec:paper-sv-map} we review the
single-valued map, which takes a period to its single-valued avatar. At
zero charge we observe that the 2D weak-coupling coefficients are
single-valued periods. This relies on conspiracies between the (non-single-valued)
Q-functions that enter the gluing conditions. Expanded in $d$, the
values \eqref{eq:paper-V} of the individual Q-functions contain
Euler's constant and powers of $\pi$. Gluing combines the two sectors
in the spectral equation \eqref{eq:paper-gamma-curve}, and in the
normalised coefficients \eqref{eq:paper-sv-result} these constants
cancel, leaving only $\log2$, even Dirichlet beta values and odd zeta
values. We show that these numbers are values of single-valued
polylogarithms, and that the leading coefficient is rational or a
rational multiple of the square of a single-valued elliptic
period. For the charged pairs of Section~\ref{sec:odd-spin} that we study perturbatively the same
holds for the leading coefficient. At the next order the map
  takes the constant $\mathcal D$, an iterated integral of the K3
  letters, to $\mathcal C+\mathcal D$, which is again a single-valued period.

We then compare the 2D spectrum with the 1D one. In
Sections~\ref{sec:paper-dc-product} and~\ref{sec:paper-dc-factorised} we find
double-copy relations, in which the 2D coupling is a product of two factors
from the 1D theory. In
Sections~\ref{sec:paper-dc-sv-map} and~\ref{sec:paper-dc-charged} we show
that, as a result, the single-valued map
takes the 1D coefficients to the 2D ones, for the lowest zero-charge states
at every order and for the charged pairs at next-to-leading order. A similar phenomenon has been observed in the context of Feynman graphs. The propagator is $|x|^{-1}$ in 2D and
$|x|^{-1/2}$ in 1D, so the integrand of a 2D graph is the modulus squared of that of the
same graph in 1D~\cite{DuhrPorkert2024,FerrandoEtAl2026}. The integrability of the fishnet model explains this single-valued map for wheel periods with three spokes in terms of a double-copy procedure that pairs particular 1D states with one another.

\subsection{The single-valued map on periods}
\label{sec:paper-sv-map}

The single-valued map $\operatorname{sv}$ takes a period to a
single-valued period~\cite{BrownSVPeriods,BrownDupont2021DoubleCopy}.
The notion of single-valuedness of numbers is defined as follows. The
periods we consider are special values of functions that in general
have non-trivial monodromies. The map combines these functions with
their complex conjugates in a way that these monodromies cancel. The
single-valued periods refer to special values of such single-valued
functions. In this subsection we introduce the map for the values of
polylogarithms, for the K3 periods and for their iterated integrals discussed in Section \ref{sec:spin-three-second-order}.

\subsubsection{Single-valued polylogarithms}
\label{sec:paper-sv-polylogarithms}

We begin our review of single-valued periods with the simplest instances, namely special values of classical polylogarithms.
The numbers in \eqref{eq:paper-sv-result} and in the normalised 1D
coefficients \eqref{eq:paper-dc-vacuum-1d} are values of the classical
polylogarithm~\cite{DLMF}
\begin{equation}
 \operatorname{Li}_k(z):=\sum_{j\geq1}\frac{z^j}{j^k},
 \qquad  |z|\leq1,\quad k\geq1,\quad (k,z)\neq(1,1),
 \label{eq:paper-sv-polylog-definition}
\end{equation}
at the fourth roots of unity,
\begin{equation}
 \log2=-\operatorname{Li}_1(-1),\qquad
 \zeta(k)=\operatorname{Li}_k(1),\qquad
 \beta(k)=\frac{\operatorname{Li}_k(i)-\operatorname{Li}_k(-i)}{2i},
 \quad k>1.
 \label{eq:paper-sv-cyclotomic-values}
\end{equation}
Such values are called cyclotomic Multiple Zeta Values of level
four~\cite{Deligne2010,Glanois2016}, and they can be written as iterated
integrals of $\dif z/z$ and $\dif z/(z-a)$ with $a^4=1$.

The polylogarithms themselves are multi-valued. Single-valued versions of
the classical polylogarithms go back to the Bloch--Wigner--Ramakrishnan
functions~\cite{Zagier1990BWR}, and Brown constructed them for all
multiple polylogarithms of one
variable~\cite{Brown2004SV,BrownSVHyperlogs}. They combine the
polylogarithms with their complex conjugates, so that the continuation
around a singular point returns the original value. For the classical
polylogarithms Brown's construction gives
\begin{equation}
 \operatorname{Li}^{\mathrm{sv}}_k(z):=\operatorname{Li}_k(z)
 -\sum_{j=0}^{k-1}\frac{(-1)^{k-j}}{j!}
       \log^j|z|^2\,\operatorname{Li}_{k-j}(\bar z),
 \label{eq:paper-sv-classical}
\end{equation}
where $\bar z$ is the complex conjugate of $z$.
On the unit circle $\log|z|^2=0$, so that
$\operatorname{Li}^{\mathrm{sv}}_k(z)=\operatorname{Li}_k(z)
-(-1)^k\operatorname{Li}_k(\bar z)$, and with
\eqref{eq:paper-sv-cyclotomic-values} the values at $z=-1$, $i$ and $1$
give
\begin{equation}
 \begin{gathered}
 \log2=-\tfrac12\operatorname{Li}^{\mathrm{sv}}_1(-1),\\
 \beta(2r)=\frac{\operatorname{Li}^{\mathrm{sv}}_{2r}(i)}{2i},\qquad
 \zeta(2r+1)=\tfrac12\operatorname{Li}^{\mathrm{sv}}_{2r+1}(1),
 \qquad r\geq1.
 \end{gathered}
 \label{eq:paper-sv-generators}
\end{equation}

The single-valued map replaces each value $\operatorname{Li}_k(z)$ of
\eqref{eq:paper-sv-cyclotomic-values} by $\operatorname{Li}^{\mathrm{sv}}_k(z)$
of \eqref{eq:paper-sv-classical}, and it respects sums and products. For the observables considered here it acts on the numbers in a $\mathbb{Q}$-linear fashion by the following replacements:
\begin{equation}
 \begin{gathered}
 \operatorname{sv}(\log2)=2\log2,\qquad
 \operatorname{sv}(\pi)=0,\\
 \operatorname{sv}\bigl(\beta(2r)\bigr)=2\beta(2r),\qquad
 \operatorname{sv}\bigl(\zeta(2r+1)\bigr)=2\zeta(2r+1).
 \end{gathered}
 \label{eq:paper-dc-sv-map}
\end{equation}
In particular it sends
$\pi=2i(\operatorname{Li}_1(-i)-\operatorname{Li}_1(i))$ to zero, since
$\operatorname{Li}^{\mathrm{sv}}_1(i)=\operatorname{Li}^{\mathrm{sv}}_1(-i)$.

Unlike the values \eqref{eq:paper-sv-cyclotomic-values} of the ordinary
polylogarithms, those of $\operatorname{Li}^{\mathrm{sv}}_k$ at the
fourth roots of unity contain no even zeta values and no odd beta values,
which are rational multiples of powers of $\pi$. These are the constants
that cancel in the coefficients $\ell_k$ of
Section~\ref{sec:even-weak-coupling}. Since sums and products preserve
single-valuedness, every normalised 2D coefficient
\eqref{eq:paper-sv-result} has a single-valued period representation.

\subsubsection{Single-valued K3 periods}
\label{sec:paper-sv-elliptic}

At zero charge the K3 periods enter the weak-coupling coefficients only
through the leading anomalous dimension. On the sequence $\eta=1$ the 2D leading-order anomalous dimension \eqref{eq:paper-zero-charge-all-leading} is rational, and no
K3 period appears. On the sequence $\eta=0$ it is the
vacuum coefficient $\gamma_6(3/2,0)=-64K(1/2)^4/\pi^2$ of
\eqref{eq:paper-vacuum-d1}, divided by rational numbers. We now show
that $\gamma_6(3/2,0)$ is $-4$ times the square of a single-valued period of
the elliptic curve at $\tau=i$.

The elliptic curve at $\tau=i$ is the Legendre curve $E_{1/2}$ of
\eqref{eq:paper-geometric-kummer}. In Weierstrass form, with
$x=X+1/2$ and $y=Y/2$, it reads
\begin{equation}
 E:\ Y^2=4X^3-X,
 \label{eq:paper-sv-elliptic-curve}
\end{equation}
and the periods of its differential $\dif X/Y$ are $2K(1/2)$ and
$2iK(1/2)$. For such periods the single-valued map replaces the integral
over a loop by an integral over the whole curve. Pairing this differential with its complex conjugate gives
the single-valued elliptic area period, based on the single-valued
integration of Brown and Dupont~\cite{BrownDupont2021DoubleCopy},
\begin{equation}
 A_E:=\frac1{2\pi i}\int_{E(\mathbb C)}
       \frac{\dif X}{Y}\wedge\overline{\left(\frac{\dif X}{Y}\right)}
     =-\frac{4K(1/2)^2}{\pi}=-\pi H(0),
 \label{eq:paper-sv-elliptic-area}
\end{equation}
where $E(\mathbb C)$ is the square torus \eqref{eq:paper-elliptic-torus}
at $\tau=i$. Comparing with \eqref{eq:paper-vacuum-d1}, we find
\begin{equation}
 \gamma_6(3/2,0)=-4A_E^2,
 \label{eq:paper-sv-scalar-normalization}
\end{equation}
and the leading coefficients of the two sequences become
\begin{equation}
 \gamma_6(\Delta_0,S)=
 \begin{cases}
 -\dfrac{4A_E^2}{R_{2n}(0)R_{2n+S}(0)},&\eta=0,\\[6pt]
 \dfrac{16}{R_{2n}(1)R_{2n+S}(1)},&\eta=1,
 \end{cases}
 \label{eq:paper-sv-all-normalizations}
\end{equation}
where the factors $R_{2n}$ and $R_{2n+S}$ of \eqref{eq:paper-rational-spin}
are non-zero rational numbers. Every
weak-coupling coefficient of the 2D zero-charge states therefore has a
single-valued period representation, with powers of $A_E$ on the
sequence $\eta=0$ and only single-valued polylogarithms at fourth roots
of unity on the sequence $\eta=1$.

For the 2D charged pairs of Section~\ref{sec:odd-spin} the same K3
period appears at leading order. By Table~\ref{tab:paper-charged-mellin-examples}
their leading coefficients are rational multiples of $F(1/2)^2/\pi$,
which is $A_E^2$ by \eqref{eq:paper-sv-elliptic-area}.
At the next order inverse powers of $A_E$ appear as well.

Unlike $A_E$, its inverse is not obviously a period. On the square torus,
however, Legendre's relation~\cite{DLMF} between the periods of $\dif X/Y$ and
of $X\dif X/Y$ on the curve \eqref{eq:paper-sv-elliptic-curve} gives
\begin{equation}
 \frac1{A_E}=-\frac1\pi\left(\oint X\,\frac{\dif X}{Y}\right)^2,
 \label{eq:paper-sv-inverse-area}
\end{equation}
with the integral over the cycle on which $\dif X/Y$ has the period
$2K(1/2)$. Up to sign this is the single-valued period of $X\dif X/Y$, as
$A_E$ of \eqref{eq:paper-sv-elliptic-area} is that of
$\dif X/Y$~\cite{BrownDupont2021DoubleCopy}, so the inverse powers of $A_E$
are single-valued periods as well.

\subsubsection{Single-valued iterated K3 integrals}
\label{sec:paper-sv-iterated}

At next-to-leading order the coefficients of the charged pairs
also contain the constants $\mathcal C$ and $\mathcal D$ of
\eqref{eq:paper-odd-C-integral}, values at $\omega=0$ of length-one
iterated integrals of the K3 letters. Up to rational factors, the normalised 2D
coefficient \eqref{eq:paper-other-pairs-second-order} contains
$\pi^3(\mathcal C+\mathcal D)/F(1/2)^7$ and the 1D one
\eqref{eq:paper-dc-second-order} contains $\pi^3\mathcal D/F(1/2)^7$. In the following we show that the
single-valued map takes the 1D coefficient to the 2D coefficient.

With the integral representations \eqref{eq:paper-odd-CD-modular} we
show that adding $\mathcal C$ to $\mathcal D$ is a single-valued completion. The functions
$f_{\mathcal C}$ and $f_{\mathcal D}$ of \eqref{eq:paper-odd-CD-forms} are
meromorphic modular forms of weight six. They are multiplied by $\tau^6$
under $\tau\mapsto-1/\tau$ and by $-1$ under $\tau\mapsto\tau+2$, and their
poles lie at $\tau=i$, where $\omega=0$, and at its images, with order one
for $f_{\mathcal C}$ and five for $f_{\mathcal D}$. We denote the monodromy around $\tau=i$ by $\operatorname{Mon}_i$. For every polynomial $P(\tau)$ of degree at most four, we find
\begin{equation}
 \begin{gathered}
 \operatorname{Mon}_i\int_{i\infty}^{\tau}f_{\mathcal C}(z)\,P(z)\,\dif z
   =\frac{8F(1/2)^2}{\pi^3}\,P(i),\\
 \operatorname{Mon}_i\int_{i\infty}^{\tau}f_{\mathcal D}(z)\,P(z)\,\dif z
   =\frac{1152}{\pi F(1/2)^2}\,P(-i).
 \end{gathered}
 \label{eq:paper-dc-monodromies}
\end{equation}

Adding the complex conjugate of the integral in $\mathcal C$ to the integral in
$\mathcal D$  thus
gives the function
\begin{equation}
 \begin{aligned}
 \mathcal G(\tau):=-\frac{i\pi}{2}\biggl(&\frac{F(1/2)^4}{144\pi^2}
 \int_{i\infty}^{\tau}f_{\mathcal D}(z)\,(\pi-i\pi z)^2\,\dif z\\
 &-\overline{\int_{i\infty}^{\tau}f_{\mathcal C}(z)\,(\pi+i\pi z)^2\,\dif z}\biggr),
 \end{aligned}
 \label{eq:paper-dc-green}
\end{equation}
which returns to its original value around every pole, as
$\operatorname{Li}^{\mathrm{sv}}_k$ does around its singular points.

Brown and Fonseca construct single-valued functions of this kind from
meromorphic modular forms, and show that their values at algebraic points
where they are finite are single-valued periods~\cite{BrownFonseca2025}. We
regularise $\mathcal G$ at $\tau=i$, where it diverges, as we did the
integral in $\mathcal D$, by the constant term of its expansion in the
algebraic coordinate $\sqrt\omega=1-2m$. As for polylogarithms at their
singular points, the regularised value $\mathcal G(i)$ is again a
single-valued period. On the
imaginary axis both integrals are imaginary, so $\mathcal G$ is real there,
and the representations of $\mathcal C$ and $\mathcal D$ give
\begin{equation}
 \frac{\pi^3(\mathcal C+\mathcal D)}{F(1/2)^7}
 =\frac{2}{A_E^2}-\frac{11}{72}+\frac{\mathcal G(i)}{A_E^6}.
 \label{eq:paper-dc-green-value}
\end{equation}
The inverse powers of $A_E$ are single-valued periods as well, by
\eqref{eq:paper-sv-inverse-area}. Every term on the right-hand
side of \eqref{eq:paper-dc-green-value} is therefore single-valued, and so are the next-to-leading coefficients of the 2D charged pairs, as at zero
charge. We note that the single-valued completion we described is unique, since no other form has the
monodromies \eqref{eq:paper-dc-monodromies} of $f_{\mathcal C}$, poles of order at most five at the same points and the
transformations of $f_{\mathcal D}$, also under $\tau\mapsto(\tau-1)/(\tau+1)$. This map completes the integral in $\mathcal D$ to $\mathcal G$ and keeps the
powers of $A_E$. It therefore acts on $\mathcal D$ as
\begin{equation}
 \operatorname{sv}\biggl(\frac{\pi^3\mathcal D}{F(1/2)^7}\biggr)
 =\frac{\pi^3(\mathcal C+\mathcal D)}{F(1/2)^7}.
 \label{eq:paper-sv-map-iterated}
\end{equation}

\subsection{Zero-charge states as a double copy}
\label{sec:paper-dc-product}

In what follows, we will compare the spectrum of 2D with that of 1D. We will see how the spectrum of the 2D fishnet theory may be obtained via single-valued pairings of 1D states.

Let us first consider the zero-charge states. For a 2D state with $S=0$ whose coupling is given by $ \varepsilon_0(d)$ from \eqref{eq:paper-epsilon-S}, we find
\begin{equation}
 \varepsilon_0(d)=8\,\varepsilon^+_{\mathrm{1D}}(d)\,\varepsilon^-_{\mathrm{1D}}(d).
 \label{eq:paper-dc-product}
\end{equation}
Here, $\varepsilon^-_{\mathrm{1D}}(d)$ and $\varepsilon^+_{\mathrm{1D}}(d)$ label the couplings of two 1D states from \eqref{eq:paper-dc-spectral}. They are taken at $d_{\mathrm{1D}}=d$, that is at $\Delta_{\mathrm{1D}}=h$.
As mentioned in Section~\ref{sec:even-exact-spectrum}, the state whose coupling is given by $\varepsilon^-_{\mathrm{1D}}(d)$ is the state that goes down to $d_{\mathrm{1D}}=0$ at zero coupling, \textit{i.e.} it is a state with free dimension $3/4$ and therefore belongs to the $\eta = 0$ sequence. In contrast, $\varepsilon^+_{\mathrm{1D}}(d)$ is the coupling of the state with free dimension $5/4$, of the $\eta = 1$ sequence, after the maximum of its dimension; this state goes down to $d_{\mathrm{1D}}=1$ at zero coupling on $\varepsilon^-_{\mathrm{1D}}$.

The relation \eqref{eq:paper-dc-product} is easily extended to 2D states with non-zero spin $S$. We find
\begin{equation}
 \varepsilon_S(d)=8\,\varepsilon^+_{\mathrm{1D}}(d)\,\varepsilon^-_{\mathrm{1D}}(d+2S)
 =8\,\varepsilon^-_{\mathrm{1D}}(d)\,\varepsilon^+_{\mathrm{1D}}(d+2S).
 \label{eq:paper-dc-product-spin}
\end{equation}
Here the two 1D couplings are taken at $d_{\mathrm{1D}}=d$ and at $d_{\mathrm{1D}}=d+2S$, that is at
$\Delta_{\mathrm{1D}}=h$ and $\dot h$.
In Table~\ref{tab:paper-dc-pairs}, we summarise which 1D states should be paired to generate a given 2D state.

\begin{table}[t]
\centering
\renewcommand{\arraystretch}{1.4}
\setlength{\tabcolsep}{3pt}
\footnotesize
\begin{tabular}{c|c|c|c|c}
 2D state $(S,n,\eta)$ & $\Delta_0$ & $(h_0,\dot h_0)$
 & $(\mathcal S,\eta)$ on $\varepsilon^-_{\mathrm{1D}}$ & $(\mathcal S,\eta)$ on $\varepsilon^+_{\mathrm{1D}}$\\ \hline
 vacuum, $(0,0,0)$ & $3/2$ & $(3/4,\,3/4)$ & $(0,0)$ & $(0,1)$\\
 $(S,n,0)$ & $3/2+S+4n$ & $(3/4+2n,\,3/4+2n+S)$ & $(2n,0)$ & $(2n+S,1)$\\
 $(S,n,1)$ & $5/2+S+4n$ & $(5/4+2n,\,5/4+2n+S)$ & $(2n,1)$ & $(2n+S,1)$
\end{tabular}
\caption{The 2D zero-charge states of \eqref{eq:paper-zero-charge-labels} and the two 1D
states whose couplings are multiplied in \eqref{eq:paper-dc-product-spin}, at the weights $h$
and $\dot h$. Each 1D state is given by its labels $(\mathcal S,\eta)$ of
\eqref{eq:paper-1d-labels}. Where the 2D state is at weak coupling, the 1D state on
$\varepsilon^-_{\mathrm{1D}}$ is at weak coupling as well, and the one on
$\varepsilon^+_{\mathrm{1D}}$ is past the maximum of its dimension. The table follows the
second form of \eqref{eq:paper-dc-product-spin}. In the first form the 1D state on
$\varepsilon^-_{\mathrm{1D}}$ has $\mathcal S=2n+S$ and the $\eta$ of the 2D
state, and the one on $\varepsilon^+_{\mathrm{1D}}$ has $\mathcal S=2n$ and
$\eta=1$.}
\label{tab:paper-dc-pairs}
\end{table}

\begin{figure}[t]
\centering
\includegraphics[width=\textwidth]{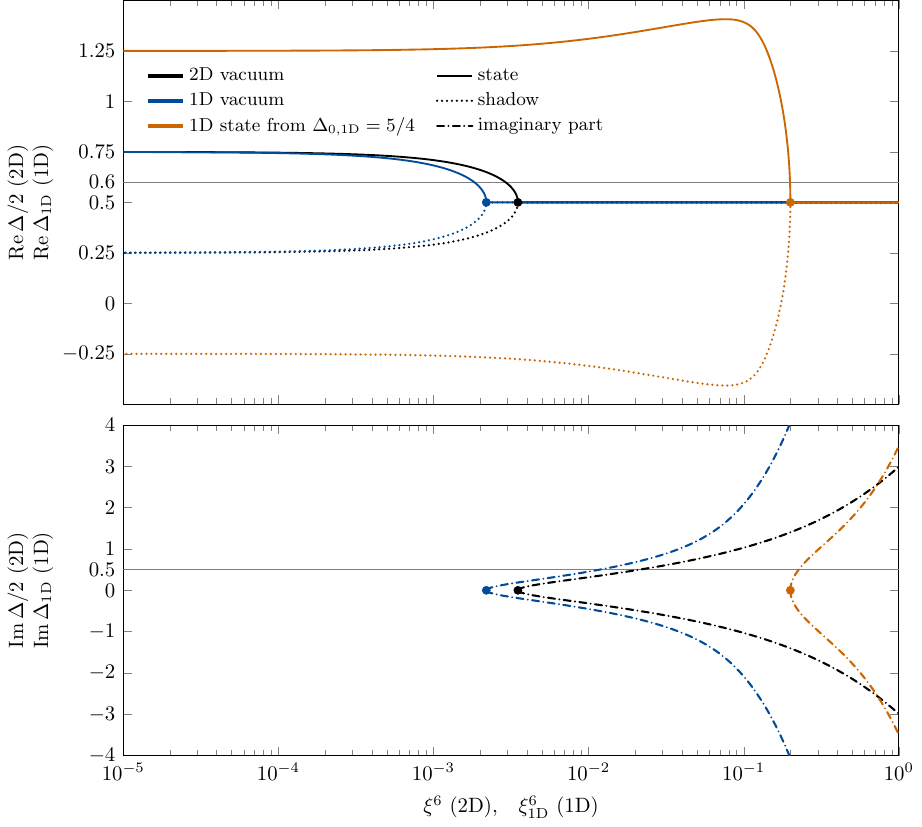}
\caption{The pairing of the 2D vacuum with two 1D states, at real and at complex dimension.
We plot $\Delta/2$ of the 2D vacuum against $\xi^6$, and $\Delta_{\mathrm{1D}}$ of the 1D vacuum and
of the 1D state with $\Delta_{0,\mathrm{1D}}=5/4$ against $\xiD^6$. A solid curve shows a state and a dotted curve its shadow.
At the three meeting points of a state and its shadow, the respective couplings give
$0.0035006\ldots=8\times0.0021899\ldots\times0.19981\ldots$, as \eqref{eq:paper-dc-product}
requires. The grey lines each cross the
three curves at one common value of $d$. At these crossings the 2D coupling is eight times the product of the two 1D
couplings.}
\label{fig:paper-dc-collision}
\end{figure}

We emphasise that the pairing is a finite coupling phenomenon,
and Figure~\ref{fig:paper-dc-collision}
illustrates it non-perturbatively for the vacuum. On a horizontal line of the figure the
three states have the same weight, and hence $d_{\mathrm{1D}}=d$. For every weight between $1/2$
and $3/4$, the coupling of the 2D vacuum is eight times the product of the couplings of the
1D vacuum and of the 1D state with $\Delta_{0,\mathrm{1D}}=5/4$, which is past the maximum
of its dimension. The pairing also holds after the three states have met their shadows,
where their dimensions are complex, since \eqref{eq:paper-dc-product} is an identity
between analytic functions of $d$.

\subsection{Switching on the transfer charge}
\label{sec:paper-dc-factorised}

In Section~\ref{sec:paper-dc-product} we read the pairing off the closed forms of the two
spectral equations. For a state with non-zero transfer charges $c_{-1}$ and $\dot c_{-1}$ no
closed form is available. However, the pairing has a counterpart that holds for every 2D
state, with or without charges: the 2D coupling $\xi^6$ is a product of two factors, one from each
sector, each built from 1D Q-functions:
\begin{equation}
 \xi^6=\pi^3\left[\frac{\langle\kq_1^\uparrow\rangle_+}{\kq_1^\uparrow(i/4)}\right]_{h,\,c_{-1}}
 \left[\frac{\langle\kq_2^\downarrow\rangle_-}{\kq_2^\downarrow(-i/4)}\right]_{\dot h,\,\dot c_{-1}},
 \label{eq:paper-dc-factorised}
\end{equation}
with the pole coefficients $\langle f\rangle_\pm$ of \eqref{eq:paper-pole-coefficient},
wherever the denominators do not vanish. The subscript on a square bracket gives the 1D
dimension and charge at which the 1D Q-functions inside it are taken.

This relation follows from the quantisation conditions of
Section~\ref{sec:review-qsc-fishnet}. The coupling condition \eqref{eq:paper-source-residues}
contains $\mathbb Q_+$, which mixes the undotted and the dotted Q-functions.
However, to obtain \eqref{eq:paper-dc-factorised}, we need to
write its right-hand side as an undotted number times a dotted number.

Let us start with the numerator. At $u=3i/4$ the functions $q_i^\uparrow$ and
$\dot q_i^\uparrow$ have a pole, while $q_i^\downarrow$ and $\dot q_i^\downarrow$ are regular.
The first representation in \eqref{eq:paper-q-operator} therefore gives
\begin{equation}
 \langle\mathbb Q_+\rangle_+\propto
 q_1^\downarrow(\tfrac{3i}4)\,\langle\dot q_1^\uparrow\rangle_+
 +c\,q_2^\downarrow(\tfrac{3i}4)\,\langle\dot q_2^\uparrow\rangle_+,
 \label{eq:paper-dc-numerator}
\end{equation}
which is a sum of two products. Since $q_i^\uparrow=\Omega_i{}^jq_j^\downarrow$ by
\eqref{eq:paper-connections} and $q_j^\downarrow$ is regular at $3i/4$, the pole is contained in
 $\Omega$. Since $\Omega$ is $i$-periodic, it has the same pole at $u=-i/4$, where
$q_i^\uparrow$ is regular. This is possible only if the pole coefficient of $\Omega$ gives
zero on the vector $\bigl(q_1^\downarrow(-\tfrac i4),q_2^\downarrow(-\tfrac i4)\bigr)$. Each of
its rows is then proportional to
$\bigl(q_2^\downarrow(-\tfrac i4),-q_1^\downarrow(-\tfrac i4)\bigr)$, and we get
\begin{equation}
 \langle\Omega_i{}^1\rangle_+
 =\frac{\langle q_i^\uparrow\rangle_+}{W^\downarrow(i/4)}\,q_2^\downarrow(-\tfrac i4),
 \qquad
 \langle\Omega_i{}^2\rangle_+
 =-\frac{\langle q_i^\uparrow\rangle_+}{W^\downarrow(i/4)}\,q_1^\downarrow(-\tfrac i4),
 \label{eq:paper-dc-omega-pole}
\end{equation}
with the Wronskian $W^\downarrow$ of \eqref{eq:paper-W}. The same holds for $\dot\Omega$,
with the dotted functions and their Wronskian $\dot W^\downarrow$. The gluing equations
\eqref{eq:paper-gluing-components} relate the two matrices. Their first and third equations
give
\begin{align}
\langle\dot q_1^\uparrow\rangle_+=
\frac{
\dot W^\downarrow(\tfrac i4)\,\langle q_1^\uparrow\rangle_+}
{W^\downarrow(\tfrac i4)\,\dot q_2^\downarrow(-\tfrac i4)}
\,q_2^\downarrow(-\tfrac i4) \quad\text{and}\quad
c\,\langle\dot q_2^\uparrow\rangle_+=
-
\frac{
\dot W^\downarrow(\tfrac i4)\,\langle q_1^\uparrow\rangle_+}
{W^\downarrow(\tfrac i4)\,\dot q_2^\downarrow(-\tfrac i4)}
\,q_1^\downarrow(-\tfrac i4).
\end{align}
The two terms of
\eqref{eq:paper-dc-numerator} thus combine,
and we find for the numerator of the quantisation condition
\begin{equation}
 \langle\mathbb Q_+\rangle_+\propto\dot W^\downarrow(\tfrac i4)\,
 \frac{\langle q_1^\uparrow\rangle_+}{\dot q_2^\downarrow(-i/4)}.
 \label{eq:paper-dc-numerator-product}
\end{equation}
The denominator is treated in the same way. At $u=-3i/4$ the functions $q_i^\downarrow$
have their pole and $q_i^\uparrow$ are regular. The value of $\Omega$ there, which is also its
value at $u=i/4$, therefore gives zero on the vector
$\bigl(\langle q_1^\downarrow\rangle_-,\langle q_2^\downarrow\rangle_-\bigr)$, and the same
steps give for the denominator
\begin{equation}
 \mathbb Q_+(\tfrac i4)\propto
 \lim_{\epsilon\to0}\epsilon^3\dot W^\downarrow(-i/4+i\epsilon)\,
 \frac{q_1^\uparrow(i/4)}{\langle\dot q_2^\downarrow\rangle_-},
 \label{eq:paper-dc-denominator-product}
\end{equation}
with the same constant of proportionality.
Noting that \eqref{eq:paper-W} implies that
\begin{align}
\dot W^\downarrow(i/4) = \pi^3
\lim_{\epsilon\to0}
\epsilon^3\dot W^\downarrow(-i/4+i\epsilon)
,
\end{align}
we see that the ratio of
\eqref{eq:paper-dc-numerator-product} and \eqref{eq:paper-dc-denominator-product}
gives
\eqref{eq:paper-dc-factorised}, since $q_1^\uparrow$ is $\kq_1^\uparrow$ at $(h,c_{-1})$ and
$\dot q_2^\downarrow$ is $\kq_2^\downarrow$ at $(\dot h,\dot c_{-1})$.

At zero charge and $h=3/4+d_{\mathrm{1D}}/2$ we find
\begin{equation}
 \begin{aligned}
 \left[\frac{\langle\kq_1^\uparrow\rangle_+}
 {\kq_1^\uparrow(\tfrac i4)}\right]_{h,0}
 &=-\bigl(\cos\tfrac{\pi d_{\mathrm{1D}}}2+\sin\tfrac{\pi d_{\mathrm{1D}}}2-1\bigr)\,
    \frac{\mathcal P(d_{\mathrm{1D}})}{\pi^{5/2}\Gamma(\tfrac14)^2},\\
 \left[\frac{\langle\kq_2^\downarrow\rangle_-}{\kq_2^\downarrow(-\tfrac i4)}\right]_{h,0}
 &=\bigl(\cos\tfrac{\pi d_{\mathrm{1D}}}2+\sin\tfrac{\pi d_{\mathrm{1D}}}2+1\bigr)\,
    \frac{\mathcal P(d_{\mathrm{1D}})}{\pi^{5/2}\Gamma(\tfrac14)^2}.
 \end{aligned}
 \label{eq:paper-dc-zero-charge-factors}
\end{equation}

Evaluating the first expression above at $d_{\mathrm{1D}}=d$ and the second one at $d_{\mathrm{1D}}=d+2S$, and multiplying the product by $\pi^3$, gives us back the zero-charge pairing \eqref{eq:paper-dc-product-spin}.

\subsection{The single-valued map at zero charge}
\label{sec:paper-dc-sv-map}

We now show that, as a result of \eqref{eq:paper-dc-product}, the single-valued map of Section
\ref{sec:paper-sv-map} takes the 1D coefficients of Section~\ref{sec:even-weak-coupling} to the
2D ones, for the lowest 2D state of each even spin.
Let us first explain why powers of $\pi$ appear in the 1D coefficients
\eqref{eq:paper-dc-vacuum-1d} and are absent from the 2D coefficients
\eqref{eq:paper-sv-result}. The argument has five steps:
\begin{itemize}
\item In both theories the coupling is a trigonometric function times Gamma functions. In 2D it is $\varepsilon_S(d)$ of \eqref{eq:paper-epsilon-S}, and in 1D it is a root of
\eqref{eq:paper-dc-spectral}.
\item The Gamma functions produce powers of $\pi$ through the even zeta values. Around $d=0$,
the coefficient of $d^k$ in $\log\mathcal P(d)$ is $(\zeta(k)-\beta(k))/k$ for even $k$, and
$\zeta(k)$ is then a rational multiple of $\pi^k$.
\item In 2D the sine cancels them. The coefficient of $d^k$ in
$\log\bigl(\sin(\pi d)/(\pi d)\bigr)$ is $-2\zeta(k)/k$ for even $k$. This removes the even
zeta values of the two factors $\mathcal P$ and leaves $-2\beta(k)/k$, as in
\eqref{eq:paper-vacuum-h}.
\item Let us consider the 1D case now.
Define the ratio between the roots of \eqref{eq:paper-dc-spectral} as
$\Lambda(d_{\mathrm{1D}}):=\varepsilon^-_{\mathrm{1D}}(d_{\mathrm{1D}})/\varepsilon^+_{\mathrm{1D}}(d_{\mathrm{1D}})$.
Evaluating it at $d_{\mathrm{1D}}=d$, the pairing relation \eqref{eq:paper-dc-product} from Section~\ref{sec:paper-dc-product} gives
\begin{equation}
 \varepsilon^\mp_{\mathrm{1D}}(d)^2=\tfrac18\,\varepsilon_0(d)\,\Lambda(d)^{\pm1}.
 \label{eq:paper-dc-root-squared}
\end{equation}
The first factor is the 2D coupling at $S=0$, and the coefficients
of its logarithm contain no power of $\pi$, by \eqref{eq:paper-vacuum-h}.
The second factor follows from \eqref{eq:paper-dc-spectral}, and $\mathcal P$ drops out of it:
\begin{equation}
 \Lambda(d)=\frac{a(d)-\sqrt{a(d)^2+\tfrac12\sin(\pi d)}}{a(d)+\sqrt{a(d)^2+\tfrac12\sin(\pi d)}},
 \qquad a(d):=2+\cos\frac{\pi d}2-\sin\frac{\pi d}2.
 \label{eq:paper-dc-lambda}
\end{equation}
Expanding it around $d=0$ gives
\begin{equation}
 \log\Lambda(d)=\log\Bigl(-\frac{\pi d}{72}\Bigr)+\frac{11}{36}\,\pi d
 -\frac{37}{576}\,(\pi d)^2+\ldots,
 \label{eq:paper-dc-lambda-series}
\end{equation}
a series in $\pi d$ with rational coefficients. These are the powers of $\pi$ of the 1D
coefficients.
\item Taking the logarithm of \eqref{eq:paper-dc-root-squared}, we get
\begin{equation}
 \log\varepsilon^\mp_{\mathrm{1D}}(d)=\tfrac12\log\varepsilon_0(d)\pm\tfrac12\log\Lambda(d)
 -\tfrac12\log8.
 \label{eq:paper-dc-log-root}
\end{equation}
\end{itemize}

We now apply the single-valued map \eqref{eq:paper-dc-sv-map}. For any even $S$ we
compare the 1D state with $\Delta_{0,\mathrm{1D}}=3/4+S$ and the 2D state with
$\Delta_0=3/2+S$. By \eqref{eq:paper-dc-all-exact-1d} and
\eqref{eq:paper-zero-charge-all-exact}, their couplings are
$\varepsilon^-_{\mathrm{1D}}(d)R_S(d)$ at $d=2\gamma_{\mathrm{1D}}$ and
$\varepsilon_0(d)R_S(d)$ at $d=\gamma$. From \eqref{eq:paper-dc-log-root} we find
\begin{equation}
 \left.\log\frac{\varepsilon^-_{\mathrm{1D}}(d)R_S(d)}d\right|_{d^k}
 =\tfrac12\,\ell_k(3/2,0)+\tfrac12\left.\log\frac{\Lambda(d)}d\right|_{d^k}
 +\left.\log R_S(d)\right|_{d^k},\qquad k\geq1.
 \label{eq:paper-dc-log-coefficients}
\end{equation}
By \eqref{eq:paper-vacuum-h}, $\ell_k(3/2,0)$ is a rational multiple of $\log2$, $\beta(k)$ or
$\zeta(k)$, so the map doubles it. By \eqref{eq:paper-dc-lambda-series}, the second term is a
rational multiple of $\pi^k$, so the map sends it to zero. The last term is rational, and the
map keeps it. The result is $\ell_k(3/2+S,S)$, the same coefficient for the 2D coupling.

By \eqref{eq:paper-lagrange}, the normalised coefficients of $2\gamma_{\mathrm{1D}}$ and
of $\gamma$ are the same polynomials in these numbers. The map therefore takes the first to
the second, and for every $m\geq1$
\begin{equation}
 \operatorname{sv}\biggl(\frac{\gamma_{6m,\mathrm{1D}}(3/4+S)}{\gamma_{6,\mathrm{1D}}(3/4+S)^m}\biggr)
 =2^{m-1}\,\frac{\gamma_{6m}(3/2+S,S)}{\gamma_6(3/2+S,S)^m},
 \label{eq:paper-dc-sv-lowest}
\end{equation}
where the factor $2^{m-1}$ comes from $d=2\gamma_{\mathrm{1D}}$. For example, for $S=2$ and
$m=2$ we get
\begin{equation}
 \operatorname{sv}\bigl(\tfrac{11}6-\log2-\tfrac{11}{36}\pi\bigr)=\tfrac{11}6-2\log2.
 \label{eq:paper-dc-example-spin}
\end{equation}

The leading coefficients drop out of \eqref{eq:paper-dc-sv-lowest}. They contain the K3
period $H(0)$ once in 1D and twice in 2D,
\begin{equation*}
 \gamma_{6,\mathrm{1D}}(3/4)=-24\sqrt\pi\,H(0),\qquad
 \gamma_6(3/2,0)=-4\pi^2H(0)^2.
\end{equation*}

In \eqref{eq:paper-dc-log-coefficients} the rational factor $R_S$ comes from the dotted
sector. For all other zero-charge states both sectors of 2D have such a factor and 1D has only
one, so no single 1D series is mapped to the 2D one.

\subsection{The single-valued map for the charged pairs}
\label{sec:paper-dc-charged}

We now apply the factorisation \eqref{eq:paper-dc-factorised} to the charged
pairs of Section~\ref{sec:odd-spin}. At leading order, by
\eqref{eq:paper-dc-charged-ratio-1d}, the coefficient of each pair divided by that of
the vacuum is the same rational number in 2D and in 1D, and the map keeps it.
At next-to-leading order the constants $\mathcal C$
and $\mathcal D$ of Section~\ref{sec:spin-three-second-order} appear. We
show that \eqref{eq:paper-dc-sv-lowest} still holds at that order, with the map
acting on $\mathcal D$ as in \eqref{eq:paper-sv-map-iterated}.

By \eqref{eq:paper-dc-factorised} the 2D coupling of a charged pair is
again a product of one factor from each sector, and the coefficients follow
from its logarithm, so the coefficient
\eqref{eq:paper-other-pairs-second-order} splits into one part from each
sector. Table~\ref{tab:paper-dc-second-order} compares the 1D coefficient
\eqref{eq:paper-dc-second-order} with the 2D one term by term, in the normalisation of
\eqref{eq:paper-dc-sv-lowest}, and gives the two parts of each 2D term. The undotted
sector is the vacuum at zero coupling and contributes $\mathcal C$. The
dotted sector carries the charge and contributes $\chi$ and $\mathcal D$. The 1D coefficient
has the same $\chi$ and $\mathcal D$, with the same prefactor, but no
$\mathcal C$.

\begin{table}[t]
\centering
\renewcommand{\arraystretch}{1.6}
\small
\begin{tabular}{c|c||c|c}
 \multicolumn{2}{c||}{the single-valued map} & \multicolumn{2}{c}{the 2D term by sector}\\
 1D term $x$ & 2D term $\operatorname{sv}(x)$ & undotted & dotted\\ \hline
 $-\log2$ & $-2\log2$ & $-\log2$ & $-\log2$\\
 $-\tfrac{11\pi}{36}+\tfrac{20F(1/2)^4}{9\pi}\bigl(c_{-1}^{(1)}/\gamma_6\bigr)^2$ & $0$
   & $\tfrac{\pi}2$ & $-\tfrac{\pi}2$\\
 $-2\chi(S,\dot c_{-1}^{(0)})$ & $-2\chi(S,\dot c_{-1}^{(0)})$ & $0$
   & $-2\chi(S,\dot c_{-1}^{(0)})$\\
 $2\,\mathcal D$ & $2\,(\mathcal C+\mathcal D)$ & $2\,\mathcal C$ & $2\,\mathcal D$
\end{tabular}
\caption{The next-to-leading coefficient of the charged pairs under the single-valued map.
Each row takes a term $x$ of $\gamma_{12,\mathrm{1D}}/\gamma_{6,\mathrm{1D}}^2$ in
\eqref{eq:paper-dc-second-order} to the term $\operatorname{sv}(x)$ of $2\gamma_{12}/\gamma_6^2$ in
\eqref{eq:paper-other-pairs-second-order}, which the last two columns split into its two sectors.
The last row multiplies $(4F(1/2)/\pi)(c_{-1}^{(1)}/\gamma_6)^2$, with $\chi$,
$c_{-1}^{(1)}$ and $\gamma_6$ of the 2D pair.}
\label{tab:paper-dc-second-order}
\end{table}

Away from $\mathcal C$ and $\mathcal D$ the map acts on these coefficients as
at zero charge. Written through the single-valued elliptic period $A_E$ with
\eqref{eq:paper-gamma6-k3-period} and \eqref{eq:paper-sv-scalar-normalization},
the 1D term with $F(1/2)^4$ in the second row of Table~\ref{tab:paper-dc-second-order}
is a rational multiple of $\pi/A_E^4$. By \eqref{eq:paper-sv-inverse-area} the
inverse of $A_E$ is a single-valued period, so the map sends this term to
zero, as it does the other powers of $\pi$. What remains is
$\mathcal D$ in 1D and
$\mathcal C+\mathcal D$ in 2D, with the same prefactor, and by
\eqref{eq:paper-sv-map-iterated} the map takes the first to the second.
It therefore takes the 1D coefficient \eqref{eq:paper-dc-second-order} to the 2D
coefficient \eqref{eq:paper-other-pairs-second-order},
\begin{equation}
 \operatorname{sv}\biggl(\frac{\gamma_{12,\mathrm{1D}}(3/4+S,c^{(0)}_{-1,\mathrm{1D}})}
      {\gamma_{6,\mathrm{1D}}(3/4+S,c^{(0)}_{-1,\mathrm{1D}})^2}\biggr)
 =\frac{2\gamma_{12}(3/2+S,S,\dot c_{-1}^{(0)})}{\gamma_6(3/2+S,S,\dot c_{-1}^{(0)})^2},
 \label{eq:paper-dc-sv-charged}
\end{equation}
which is \eqref{eq:paper-dc-sv-lowest} at next-to-leading order for the
charged pairs. The dotted sector, shared with 1D, provides the integral of
$f_{\mathcal D}$, and the vacuum sector of 2D provides its completion. In 2D
the quantisation conditions combine the two sectors with exactly the weight that
makes $\mathcal G$ of \eqref{eq:paper-dc-green} single-valued, as gluing combines the solutions of the
Knizhnik--Zamolodchikov equation into single-valued periods in four
dimensions~\cite{DoroudianiGurdoganJulius2026KZ}.

\section{Conclusions}
\label{sec:discussion}

In this paper we presented an approach to solving the Baxter equation of the QSC for one- and two-dimensional Fishnet Theories, focussing on operators with length $J=3$. Our approach makes manifest the underlying geometry of the observables and it allows the production of exact analytic results. We made a connection between our approach and established ways of solving the Baxter equation perturbatively by defining a new class of functions generalising Multiple Hurwitz Zeta Functions. Furthermore, we made observations on the single-valuedness of the ``exotic'' periods we encountered, and how anomalous dimensions of the one-dimensional Fishnet Theory pair up to reproduce single-valued anomalous dimensions in two dimensions.

The approach of converting the Baxter FDE to a Fuchsian differential equation exposes the underlying K3 geometry of the iterated integrals that enter the anomalous dimensions. For certain states, namely with zero charge, exact solutions to the Fuchsian system can be expressed in terms of known special functions to generate results to all orders, some of which were noted in \cite{Bercini2026}.

The punctured Riemann sphere is the underlying geometry of anomalous dimensions in four-dimensional integrable theories with a considerable universality, but such a picture is lacking in other dimensions. We have taken a preliminary step towards such a picture in lower dimensions by identifying K3 geometries in the $J=3$ spectrum. The complexity of lower-dimensional observables is in striking contrast with the simplicity of their four-dimensional analogues. A point of view that mitigates this disparity is still lacking.

For the operators with non-zero transfer charge studied here, the Baxter differential equation describing the Mellin densities of Q-functions is more complicated, and we solved this system perturbatively in the wrapping order, in terms of iterated integrals of K3 forms. With our motivation to explore the landscape of periods that enter QFT observables, this is one of our major findings. However we should note that our calculations are relevant for $J=3$, and a complete set of forms that describe anomalous dimensions at all lengths and to all wrappings is an open problem. Moreover not all forms that describe the Q-functions survive in the observables at one wrapping, and it is also an open question what iterated integrals describe anomalous dimensions at all wrapping orders and fixed $J$.

(Not necessarily single-valued) K3 iterated integrals show up in other areas of research in perturbative QFT, namely in the three-loop banana integral~\cite{BlochKerrVanhove2015,BroedelEtAl2019Banana,PogelWangWeinzierl2022}, in the photon self-energy of QED at three loops~\cite{FornerNegaTancredi2025} and in the post-Minkowskian expansion of black-hole scattering~\cite{KlemmNegaSauerPlefka2024}. The two-dimensional fishnet model that we studied, whose Feynman integrals can be written in terms of periods and iterated integrals attached to Calabi--Yau varieties~\cite{DuhrEtAl2023,DuhrEtAl2024BassoDixon}, is a laboratory for studying single-valued K3 iterated integrals. In fact, to our knowledge, it is the first setting where they are observed to describe a whole family of quantities, akin to genus-zero closed-string amplitudes, whose low-energy expansion contains only single-valued MZVs~\cite{SchlottererStieberger2013,Stieberger2014,StiebergerTaylor2014,SchlottererSchnetz2019,VanhoveZerbini2022,BrownDupont2021Strings}. It would be interesting to find a general formalism for single-valued K3 iterated integrals and their coaction, similar to the one that ref.~\cite{Claasen2026Feynman} proposes for Feynman integrals.

Single-valuedness of observables is a particularly interesting phenomenon. In a separate work \cite{DoroudianiGurdoganJulius2026KZ}, we related this property in four dimensions to the quantisation conditions of the QSC. When this manuscript was in preparation the authors of \cite{Bercini2026} noted in parallel that this principle applies to two dimensions as well. It would be very interesting to elucidate the interplay of this way of thinking about quantisation conditions with existing heuristic understanding of single-valuedness through worldsheet and OPE arguments.

\acknowledgments

We thank Nikolay Gromov for extensive discussions on the Quantum
Spectral Curve, Oliver Schlotterer for suggesting the relation to
elliptic multiple polylogarithms, and Sara Maggio and Yoann Sohnle for
useful discussions. \"OCG acknowledges the support of the Royal
Society University Research Fellowship URF\textbackslash
R1\textbackslash221236 as well as the STFC consolidated grant
ST/X000583/1. MD is supported by the ERE grant RF\textbackslash
ERE\textbackslash221103 associated with the Royal Society University
Research Fellowship URF\textbackslash R1\textbackslash221236, and in
part by a grant of access to OpenAI models through the ChatGPT for Academic
Researchers program.
The work of JJ is supported by the European Union (ERC, FUNBOOTS, project number 101043588).
JJ thanks the University of Southampton for hospitality during the initial phase of the collaboration.
JJ expresses gratitude to the people of India for
their continuing support towards the study of basic sciences.

\paragraph{Statement on the use of Artificial Intelligence:} The approach and the ideas presented in this manuscript are the authors' own. The assistance of the LLMs of Anthropic and OpenAI was used in mathematical proofs as well as the implementation of the methodology using computer algebra and numerical checks. AI was also used in the derivation of the Quantisation Condition for the 1D theory from the results of \cite{KirchManashov2004}. The contents of this manuscript represent the authors' own understanding of the results.

\appendix

\section{Mellin integrals at the endpoints}
\label{app:mellin-endpoints}

In this appendix we define the normalised Mellin transforms
\eqref{eq:paper-mellin-normalized-endpoint} when they diverge at
$\omega=0$, and show that the definition produces contact terms at this
endpoint. We also evaluate the values at $u=i/4$ of the zero-charge
Q-functions with Barnes' second lemma.

\subsection{Regularisation at \texorpdfstring{$\omega=0$}{omega=0} and contact terms}
\label{app:mellin-regularization}

With $y=-\log(1-\omega)$ as in \eqref{eq:paper-mellin-leading-watson}, the
Mellin integral of a solution that behaves as $\omega^\rho$ at
$\omega=0$ is a Laplace integral
$\int_0^\infty e^{iuy}y^{\rho-1}f(y)\,\dif y$. Here $f$ is analytic at
$y=0$, and $f(0)$ is the leading coefficient of the solution. The
integral converges at $y=0$ only for $\operatorname{Re}\rho>0$. For the
other exponents we define it by analytic continuation in $\rho$ at fixed
$f$, and every Mellin integral of this paper that diverges at $\omega=0$
is understood in this sense. For $\operatorname{Im}u>0$, any integer
$N\geq0$ and $\operatorname{Re}\rho>-N$,
\begin{equation}
 \begin{aligned}
 \frac1{\Gamma(\rho)}\int_0^\infty e^{iuy}y^{\rho-1}f(y)\,\dif y
 ={}&\sum_{n=0}^{N-1}\frac{f^{(n)}(0)}{n!}\,(\rho)_n\,(-iu)^{-\rho-n}\\
 &+\frac1{\Gamma(\rho)}\int_0^\infty e^{iuy}y^{\rho-1}
   \biggl(f(y)-\sum_{n=0}^{N-1}\frac{f^{(n)}(0)}{n!}y^n\biggr)\dif y,
 \end{aligned}
 \label{eq:paper-endpoint-regularization}
\end{equation}
where $f^{(n)}(0)/n!$ are the Taylor coefficients of $f$ at $y=0$. The
normalised integral at fixed $f$ is an entire function of $\rho$. In the Mellin rule
\eqref{eq:paper-mellin-rule}, both sides are continued from the domain of
integration by parts before specialising $\rho$.

At $\rho=-m$ for $m=0,1,\ldots$, the normalised integral comes only from
$y=0$, that is, from $\omega=0$. Since $(-m)_n$ vanishes for $n>m$ and
$1/\Gamma(-m)=0$, the right-hand side of
\eqref{eq:paper-endpoint-regularization} with $N>m$ reduces to the
polynomial
\begin{equation}
 \sum_{n=0}^{m}\frac{f^{(n)}(0)}{n!}\,(-m)_n\,(-iu)^{m-n}.
 \label{eq:paper-contact-polynomial}
\end{equation}
These are the contact terms. A limit $\rho\to-m$ taken inside an ordinary
integral loses them, because $y^{\rho-1}/\Gamma(\rho)$ tends to zero at
every $y>0$. We therefore keep them before expanding in the parameters.
For the vacuum at zero coupling $\rho_1=0$, and with $m=0$ the
polynomial is the leading coefficient $f(0)=1$ of $Q_1^{(0)}$, which
gives \eqref{eq:paper-vacuum-free-q1}. In the dotted sector of a charged
state at zero coupling the first exponent is $-S$, and with $m=S$ the
polynomial multiplied by $e^{i\pi S/2}$ is $\dot q_{1,0}^\downarrow$.

\subsection{The values at \texorpdfstring{$u=i/4$}{u=i/4} at zero charge}
\label{app:zero-charge-values}

At zero charge the reflection \eqref{eq:paper-charge-reflection} gives
$q_j^\uparrow(i/4;d)=e^{i\pi\rho_j}q_j^\downarrow(-i/4;d)$. At
$u=-i/4$ the kernel $(1-\omega)^{-iu-1/4}$ of the normalised
transform becomes $(1-\omega)^{-1/2}$, and the two phases combine into
\begin{equation*}
 q_j^\uparrow(i/4;d)=\frac{e^{i\pi\rho_j/2}}{\Gamma(\rho_j)}
 \int_0^1\dlog\omega\,\frac{Q_j(\omega;d)}{\sqrt{1-\omega}}.
\end{equation*}
The integral converges for $a_j>1/4$. We write the ${}_3F_2$ of the
density \eqref{eq:paper-endpoint-hg} as a Mellin--Barnes
integral~\cite{DLMF}. For $1/4<a_j<3/4$ the contour
$\operatorname{Re}s=1/8-a_j/2$ separates the poles, and we find
\begin{equation}
 \begin{aligned}
 \int_0^1\dlog\omega\,\frac{Q_j(\omega;d)}{\sqrt{1-\omega}}
 &=\frac{\Gamma(2a_j+1/4)\Gamma(2a_j-1/2)}
                   {\Gamma(a_j)^3\Gamma(a_j-1/4)}\\
 &\quad\times\int_{1/8-a_j/2-i\infty}^{1/8-a_j/2+i\infty}\frac{\dif s}{2\pi i}
 \frac{\Gamma(a_j+s)^2\Gamma(a_j-1/4+s)
              \Gamma(-s)\Gamma(1/2-a_j-s)}{\Gamma(2a_j+1/4+s)}\\
 &=\frac{\pi\Gamma(1/4)\Gamma(2a_j+1/4)\Gamma(2a_j-1/2)}
          {\Gamma(a_j)\Gamma(a_j+1/2)\Gamma(a_j+1/4)^2},
 \end{aligned}
 \label{eq:paper-barnes}
\end{equation}
where the second equality is Barnes' second lemma~\cite{Jantzen2013}.
Multiplying by $e^{i\pi\rho_j/2}/\Gamma(\rho_j)$, where
$\Gamma(\rho_j)=\Gamma(2a_j-1/2)$ cancels, we obtain \eqref{eq:paper-V}.
Both sides are meromorphic in $d$, so the formula holds for all $d$.

\section{Perturbative solutions in \texorpdfstring{$u$}{u} space in terms of Multiple Gamma Sums}
\label{sec:multiple-gamma-sums}
\label{sec:mgs-regularization}
In this appendix we take a step back from the Mellin approach and
introduce a type of nested sums, which we call Multiple Gamma Sums.
These become the building blocks of perturbative solutions to the
one- and two-dimensional Baxter equations when working in the spectral parameter
space. We illustrate the mechanism in which these sums arise by
considering the first orders in the perturbative setup \emph{without}
resorting to Mellin transforms. While we end up solving the perturbative
spin-three charged pair using Mellin densities, it is instructive to contrast the
$u$-space solutions with the well-known four-dimensional setup.

For this purpose we expand the Q-functions $q_i^\downarrow$ in the
charge $c_{-1}$ and in the anomalous dimension $\gamma$,
\begin{equation}
 q_i^\downarrow(u;\gamma,c_{-1})=\sum_{m,n\geq0}
       \gamma^m c_{-1}^{n}q_i^{(m,n)}(u),
 \label{eq:paper-mgs-parameter-expansion}
\end{equation}
so that $q_i^{(0,0)}$ are the Q-functions $q_{i,0}^\downarrow$ at zero
coupling. On the lowest family of spin zero, where $d=\gamma$, and for the 1D vacuum,
with $2\gamma_{\mathrm{1D}}$ in place of $\gamma$, the
components $q_i^{(m,n)}$ satisfy the perturbative form of the Baxter
equation
\begin{equation}
 \mathcal B_0q_i^{(m,n)}
 =-\frac u4\bigl(q_i^{(m-1,n)}+q_i^{(m-2,n)}\bigr)+q_i^{(m,n-1)},
 \qquad m+n>0,
 \label{eq:paper-mgs-parameter-recursion}
\end{equation}
where we defined the operator
\begin{equation}
 (\mathcal B_0f)(u):=(u-\tfrac i4)^3\bigl(f(u-i)-f(u)\bigr)
   +(u+\tfrac i4)^3\bigl(f(u+i)-f(u)\bigr).
 \label{eq:paper-mgs-free-baxter-operator}
\end{equation}

It is well known that the perturbative solutions to the Baxter equations
describing four-dimensional quantities are expressed in terms of Multiple
Hurwitz Zeta Functions, also known as $\eta$
functions~\cite{LeurentVolin2013,MarboeVolin2015}. At depth $r$ they are
defined as
\begin{equation}
 \eta_{s_1,\ldots,s_r}(u):=
 \sum_{n_1>\cdots>n_r\geq0}^\infty
 \frac{1}{(u+i n_1)^{s_1}\cdots(u+i n_r)^{s_r}}.
 \label{eq:paper-mhzf}
\end{equation}
The discrete derivative reduces these functions to rational combinations
of lower depth, for example
\begin{equation*}
  \eta_{s_1,s_2}(u+i)-\eta_{s_1,s_2}(u)
  =\frac{1}{u^{s_1+s_2}}-\frac{1}{u^{s_2}}\eta_{s_1}(u).
\end{equation*}
Leading-order solutions that are Laurent monomials in $u$ therefore lead
to perturbative solutions expressed in terms of Multiple Hurwitz Zeta
Functions. This is a special case of the nested
sums~\cite{Vermaseren1999,MochUwerWeinzierl2002,Schneider2013NestedSums}
\begin{equation}
  \mathcal{G}_{f_1,f_2,\dotsc, f_r}(\uhat)
  :=\sum_{n_1>\cdots>n_r\geq0}^\infty
  \prod_{j=1}^r f_j(\uhat+n_j),
  \label{eq:paper-mgs-definition}
\end{equation}
which, when convergent, solve the difference equations
\begin{equation}
  \mathcal{G}_{f_1,f_2,\dotsc, f_r}(\uhat)
  -\mathcal{G}_{f_1,f_2,\dotsc, f_r}(\uhat+1)
  =f_r(\uhat)\,\mathcal{G}_{f_1,f_2,\dotsc, f_{r-1}}(\uhat+1),
\end{equation}
where $r$ is the \emph{depth} of the nested sum and $\mathcal G_\varnothing:=1$.
In the solutions below the sums are evaluated at
\begin{equation*}
 \uhat:=\frac34-iu.
\end{equation*}
In four
dimensions the functions $f_j$ are positive powers of the reciprocal
function. To describe the functions needed in one and two dimensions, we use the
same framework and list the functions $f_j$, the letters, that are
sufficient to construct the perturbative solutions to the Baxter equation
as such nested sums.

Depending on the letters, a nested sum may fail to converge; for example
this is the case for all $\eta_{1,\ldots}$. For a divergent sum we take
the constant term of its expansion at a large cutoff $N$ on the outermost
index,
\begin{equation}
 \mathcal G_w(\uhat)
 :=\left.\mathcal G_w^{<N}(\uhat)\right|_{N^0(\log N)^0},
 \label{eq:paper-mgs-finite-part}
\end{equation}
where $w=f_1,\ldots,f_r$ is the word of letters and $\mathcal G_w^{<N}$ is
the sum \eqref{eq:paper-mgs-definition} with $n_1<N$.

\subsection{Leading order solutions}
\label{sec:generalised-mhzf}
At leading order for the one- and two-dimensional vacuum we have $\gamma=c_{-1}=0$,
and the Q-functions at zero coupling satisfy
\begin{equation}
  \mathcal{B}_0 q_{i,0}^\downarrow = 0.
\end{equation}
Its two solutions with the correct asymptotics are
\begin{equation}
  q_{1,0}^\downarrow=1,
\qquad
  q_{2,0}^\downarrow=\frac{e^{-i\pi/4}}{2}\,\mathcal{G}_{g}(\uhat),
  \label{eq:paper-mgs-free-solutions}
\end{equation}
where we introduced the analogue of a single Hurwitz Zeta Function
\begin{gather}
  \mathcal{G}_g(\uhat)
  :=\sum_{n=0}^{\infty}g(n+\uhat),\qquad \uhat\neq0,-1,-2,\ldots,
  \label{eq:paper-mgs-single-sum}\\
  g(\uhat):=\frac{\Gamma(\uhat)^3}{\Gamma(\uhat+1/2)^3}.
  \label{eq:paper-gamma-kernel}
\end{gather}
The function $\mathcal{G}_{g}$ satisfies the identity
\begin{equation}
    \mathcal{G}_g(\uhat)-\mathcal{G}_g(\uhat+1)=g(\uhat).
\end{equation}
This is the first step of the construction in which the perturbative
solutions to the Baxter equation are expressed in terms of nested sums
built with powers of $g$.

Comparing with the four-dimensional setup we see that the function $g$
plays the role of a Laurent monomial, and $\mathcal G_g$ is the analogue
of $\eta$, which sums over $g$ with shifted arguments. The prefactor
$e^{-i\pi/4}/2$ ensures the canonically normalised large-$u$ expansion
for $\operatorname{Im}u>0$,
\begin{equation}
  q_{2,0}^\downarrow = u^{-1/2}\left(1+\frac{13}{320u^2}+\frac{101}{8192u^4}
  + \frac{304999}{34078720u^6} + \mathcal{O}(u^{-8})\right).
\end{equation}

At the points $u=ik$ with positive integers $k$, the convergent Multiple Hurwitz
Zeta Functions \eqref{eq:paper-mhzf} can be expressed in terms of
Multiple Zeta Values over $\mathbb Q(i)$~\cite{LeurentVolin2013}. This
in turn feeds into the phenomenon that perturbative coefficients of anomalous dimensions in four
dimensions obtained from the QSC can be expressed in terms of Multiple Zeta
Values~\cite{MarboeVolin2015,Gromov2018Fishnet}. In one and two dimensions the quantisation
conditions evaluate the Q-functions at $u=\pm i/4$, that is at
$\uhat=1$ and $\uhat=1/2$, for example
\begin{equation}
  \mathcal G_g\left(\tfrac12\right)
  =\pi^{3/2}\,
  {}_3F_2\left(\tfrac12,\tfrac12,\tfrac12;1,1;1\right)
  =\frac{\pi^{5/2}}{\Gamma(3/4)^4}.
 \label{eq:paper-dixon}
\end{equation}
In Section~\ref{sec:free-elliptic-periods} this number is identified as
$\pi^{3/2}H(0)$, where $H(0)$ is the K3 period $H$ at the endpoint
$\omega=0$ of the Mellin transform.

\subsection{The iteration at the subleading orders}
\label{sec:paper-mgs-pure-normalization}
Again, for illustration we focus on the vacuum with $S=0$, where
$d=\gamma$. At zero charge the perturbative iteration
\eqref{eq:paper-mgs-parameter-recursion} becomes
\begin{equation}
  \mathcal{B}_0 q_i^{(m,0)}
  = -\frac{u}{4}\left(q_i^{(m-1,0)}+q_i^{(m-2,0)}\right).
\end{equation}
At first order its solutions contain the depth-one sum
\begin{equation}
 T(\uhat):=\mathcal G_{(\uhat-1/4)g}(\uhat),
 \label{eq:paper-gsum-finite-part}
\end{equation}
whose partial sums grow as $2\sqrt N$ and require the regularisation
\eqref{eq:paper-mgs-finite-part}. We find
\begin{gather}
 q_1^{(1,0)}(u)=\frac{i\pi}{4}+\frac14
    \left.\sum_{n=0}^{N-1}g(\uhat+n)T(\uhat+n+1/2)
    \right|_{N^0(\log N)^0},
 \label{eq:paper-mgs-mellin-finite-part}\\
 \begin{aligned}
 q_2^{(1,0)}(u)={}&\bigl(q_1^{(1,0)}(u)+2\bigr)q_{2,0}^\downarrow(u)\\
 &-\frac{e^{-i\pi/4}}2\sum_{n\geq0}g(\uhat+n)
       \bigl(q_1^{(1,0)}(u+in)+q_1^{(1,0)}(u+i(n+1))\bigr).
 \end{aligned}
 \label{eq:paper-gsum-second-column}
\end{gather}

Similarly, at order $\gamma^0c_{-1}^1$ we have
\begin{gather}
   q_1^{(0,1)}(u)=i\bigl(\mathcal G_{g_{1/2},g}(\uhat)
                   +\mathcal G_{\uhat^{-3}}(\uhat)\bigr),
   \label{eq:paper-mgs-half-shift}\\
   \frac{2}{e^{-i\pi/4}}\,q_2^{(0,1)}(u)=i\bigl(
   \mathcal G_{g,g_{1/2},g}(\uhat)+\mathcal G_{g,\uhat^{-3}}(\uhat)\bigr),
   \nonumber
\end{gather}
where $g_{1/2}(\uhat):=g(\uhat+\tfrac12)$.

In general, we find from the perturbative equation
\eqref{eq:paper-mgs-parameter-recursion} that, at a finite cutoff $N$, a
solution follows from its values at $\uhat+N$ as a finite combination of
Multiple Gamma Sums with the ten letters
\begin{equation}
 \begin{gathered}
 \frac{1}{\uhat^a},\quad\frac{1}{(\uhat+1/2)^a}
       \qquad(a=1,2,3),\\
 \frac{g(\uhat)}{(\uhat+1/2)^a},\quad
 \uhat^{3-a}g(\uhat+1/2)
       \qquad(a=2,3).
 \end{gathered}
 \label{eq:paper-mgs-ten-letters}
\end{equation}
These sums are multiplied by polynomial and Gamma factors at $\uhat$ and
$\uhat+N$. If deeper sums are allowed, the kernel $g$ at $\uhat$ and $\uhat+1/2$, the
six rational letters of the first line and the constant letter $1$
suffice instead, as in \eqref{eq:paper-mgs-single-sum} and
\eqref{eq:paper-mgs-half-shift}.

By the Mellin-space analysis of Section~\ref{sec:solution-geometry}, the
values of these sums that the quantisation conditions need are integrals
of K3 periods, a form that makes the underlying geometry more
transparent. The sums themselves have an integral representation. When the letters
are Mellin transforms as in \eqref{eq:paper-mellin-transform},
\begin{equation}
 f_j(\uhat)=\int_0^1\dif\omega\,(1-\omega)^{\uhat-1}\check f_j(\omega),
 \label{eq:paper-mgs-letter-mellin}
\end{equation}
and the sums and integrals can be exchanged, summing over the ordered
indices gives, with $\omega_0:=0$,
\begin{equation}
 \mathcal G_{f_1,\ldots,f_r}(\uhat)
 =\int_{0<\omega_1<\cdots<\omega_r<1}
 (1-\omega_r)^{\uhat-1}\prod_{j=1}^r
 \check f_j\left(\frac{\omega_j-\omega_{j-1}}{1-\omega_{j-1}}\right)\dlog\omega_j.
 \label{eq:paper-mgs-ordered-integral}
\end{equation}
For the kernel $g$, the solution $q_{2,0}^\downarrow$ of
\eqref{eq:paper-mgs-free-solutions} is also the normalised transform
\eqref{eq:paper-mellin-normalized-endpoint} of the K3 period
$Q_2^{(0)}$, which gives
\begin{equation}
 \check g=\frac{2}{\sqrt\pi}\,Q_2^{(0)}.
 \label{eq:paper-mgs-kernel-period}
\end{equation}
The Multiple Gamma Sums with the letter $g$ are therefore ordered Mellin
convolutions of this K3 period,
\begin{equation}
 \mathcal G_{g,\ldots,g}(\uhat)
 =\Bigl(\frac{2}{\sqrt\pi}\Bigr)^{r}\int_{0<\omega_1<\cdots<\omega_r<1}
 (1-\omega_r)^{\uhat-1}\prod_{j=1}^r
 Q_2^{(0)}\left(\frac{\omega_j-\omega_{j-1}}{1-\omega_{j-1}}\right)\dlog\omega_j.
 \label{eq:paper-mgs-gamma-iterated}
\end{equation}

\section{Charged states in Mellin space}
\label{app:odd-mellin}

In this appendix we construct the maps from the K3 periods to the Mellin
densities of the charged states. We then prove the relations of
Section~\ref{sec:charged-values} between the values at $u=-i/4$ and the
endpoint $\omega=0$, and derive the correction from the dependence of the
exponents on $d$ to the first-order values.

\subsection{Rational maps from the K3 periods}
\label{app:odd-mellin-free}

For a pair with spin $S$ and zero-coupling charge $\dot c_{-1}^{(0)}$, the
polynomials $p_j$ of the map \eqref{eq:paper-odd-mellin-map} follow from
the condition \eqref{eq:paper-odd-mellin-map-property} with
$c_0=\dot c_{-1}^{(0)}$, a finite linear system for their coefficients with
a unique normalised solution for each pair in Table~\ref{tab:paper-charged-mellin-examples}. Here we solve it at $S=3$, where $d=2S=6$ and the
Mellin operator \eqref{eq:paper-joint-operator} is
\begin{equation}
 \mathcal L_{6,\dot c_{-1}^{(0)}}
 =\mathcal L_0-\frac{1-\omega}{\omega}\left[
 \frac{21}{2}\left(\vartheta+\frac1\omega-\frac14\right)
 -i\dot c_{-1}^{(0)}\right].
 \label{eq:paper-charged-L6}
\end{equation}
The polynomials have degree three,
\begin{equation}
 p_j(\omega)=\sum_{k=0}^{3}p_{jk}\,\omega^k,\qquad \sum_{k=0}^3p_{0k}=1,
 \label{eq:paper-charged-S3-coefficients}
\end{equation}
with eleven independent coefficients $p_{jk}$. We apply
\eqref{eq:paper-charged-L6} to $G_{3,\dot c_{-1}^{(0)}}(Q)$ and reduce the
Euler derivatives of $Q$ of order three and higher with the vacuum
equation,
\begin{equation}
 \vartheta^3Q=\frac{1-\omega}{\omega}
 \left(\frac32\,\vartheta^2+\frac34\,\vartheta+\frac18\right)Q.
 \label{eq:paper-charged-vacuum-reduction}
\end{equation}
Since the condition holds for all three K3 periods, the coefficients of
$Q$, $\vartheta Q$ and $\vartheta^2Q$ in the result vanish,
\begin{equation}
 \left.\mathcal L_{6,\dot c_{-1}^{(0)}}G_{3,\dot c_{-1}^{(0)}}(Q)
 \right|_{\vartheta^jQ}=0,\qquad j=0,1,2.
 \label{eq:paper-charged-S3-system}
\end{equation}
These
coefficients are rational functions of $\omega$, linear in the $p_{jk}$,
and the powers of $\omega$ in their numerators give a linear system for
the $p_{jk}$. For both signs of $\dot c_{-1}^{(0)}=\pm\sqrt{1155}/8$ its
unique solution is
\begin{gather*}
 \begin{aligned}
 30\,p_0&=-693+1603\omega-1029\omega^2+149\omega^3\\
 &\quad+8i\dot c_{-1}^{(0)}(1-\omega)(3\omega^2-4\omega-5)
 \end{aligned}\\
 \begin{aligned}
 15\,p_1&=-1386+3465\omega-2317\omega^2+343\omega^3\\
 &\quad+8i\dot c_{-1}^{(0)}\,\omega(-13+21\omega-7\omega^2)
 \end{aligned}\\
 \begin{aligned}
 15\,p_2&=28\omega\bigl(99(1-\omega)+16\omega^2\bigr)\\
 &\quad+64i\dot c_{-1}^{(0)}\,\omega^2(2-\omega).
 \end{aligned}
\end{gather*}
At any other spin $S$ we must solve the same system, with $S(2S+1)/2$ in place
of $21/2$ in \eqref{eq:paper-charged-L6} and with polynomials $p_j$ of
degree $S$, which have $3S+2$ unknown coefficients.

\subsection{The generating function of the values}
\label{app:charged-cauchy}

In this subsection we prove the Mellin equation
\eqref{eq:paper-charged-cauchy-source} of $\mathcal N_q$, the relation
\eqref{eq:paper-charged-cauchy-regular} between $\mathcal N_q$ and
$Q_{\rm reg}$, and the values \eqref{eq:paper-charged-cauchy-amplitudes}
at $u=-i/4$. Let $q$ be a solution of the Baxter equation \eqref{eq:paper-baxter} with
the parameter $d$ and the charge $c_{-1}$ that is analytic in the upper
half-plane. At the points $u=i(n-1/4)$ the Baxter equation becomes
\begin{equation}
 \begin{aligned}
 &n^3q\bigl(i(n+\tfrac34)\bigr)+(n-\tfrac12)^3q\bigl(i(n-\tfrac54)\bigr)\\
 &\qquad=\left(2(n-\tfrac14)^3+
       \left(\frac38+\frac{d(d+1)}4\right)(n-\tfrac14)+ic_{-1}\right)
   q\bigl(i(n-\tfrac14)\bigr).
 \end{aligned}
 \label{eq:paper-charged-cauchy-check}
\end{equation}
The generating function $\mathcal N_q$ of \eqref{eq:paper-charged-cauchy} is related to the following generating function,
\begin{equation}
 \sum_{n\geq0}q\bigl(i(n-\tfrac14)\bigr)\,(1-\omega)^n
 =\frac{q(-i/4)-(1-\omega)\mathcal N_q(\omega)}{\omega}.
 \label{eq:paper-charged-cauchy-values}
\end{equation}
We multiply \eqref{eq:paper-charged-cauchy-check} by $(1-\omega)^n$ and sum
over $n\geq1$. This turns $n$ into $\vartheta$ and the shifts into
powers of $1-\omega$, and with \eqref{eq:paper-charged-cauchy-values} it
gives \eqref{eq:paper-charged-cauchy-source}, whose right-hand side comes
from the terms with $q(-i/4)$.

In the combination on the left of \eqref{eq:paper-charged-cauchy-regular}
the sources cancel, so it is a power series in $1-\omega$ that solves
$\mathcal L_{d,-c_{-1}}Q=0$. At $\omega=1$ the indicial equation of this
operator has a triple root at zero, as shown before
\eqref{eq:paper-general-cusp-poles}, so this power series is a multiple of
$Q_{\rm reg}$. Since $\mathcal N_q(1)=q(-i/4)-q(3i/4)$, its value at
$\omega=1$ is
\begin{equation*}
 W^\downarrow(i/4)=(d+1/2)\,e^{-i\pi/4}\pi^{3/2},
\end{equation*}
with the Wronskian~\cite{Ekhammar2025}
\begin{equation}
 W^\downarrow(u):=q_1^\downarrow(u+\tfrac i2)q_2^\downarrow(u-\tfrac i2)
  -q_1^\downarrow(u-\tfrac i2)q_2^\downarrow(u+\tfrac i2)
 =ie^{-3\pi i/4}\left(d+\frac12\right)
       \left(\frac{\Gamma(1/4-i u)}{\Gamma(3/4-i u)}\right)^3,
 \label{eq:paper-W}
\end{equation}
and $Q_{\rm reg}(1)=\pi^{3/2}$ gives
\eqref{eq:paper-charged-cauchy-regular}.

Near $\omega=0$ the non-analytic part of $\mathcal N_q$ comes from
$\omega'\to0$ in \eqref{eq:paper-charged-cauchy}. For $q=q_j^\downarrow$
the density behaves there as $(\omega')^{\rho_j}$, and with
$y=-\log(1-\omega')$,
\begin{equation}
 \mathcal N_{q_j^\downarrow}\simeq
 \frac{e^{-i\pi\rho_j/2}}{\Gamma(\rho_j)}\int_0^\infty
       \frac{y^{\rho_j}\,\dif y}{\omega+y}
 =-e^{-i\pi\rho_j/2}\Gamma(1-\rho_j)\,\omega^{\rho_j},
 \label{eq:paper-charged-cauchy-watson}
\end{equation}
continued in $\rho_j$ from $-1<\operatorname{Re}\rho_j<0$. Matching the
coefficients of $\omega^{\rho_1}$ and $\omega^{\rho_2}$ on the two
sides of \eqref{eq:paper-charged-cauchy-regular} gives
\eqref{eq:paper-charged-cauchy-amplitudes}.

\subsection{The first-order changes at \texorpdfstring{$\omega=0$}{omega=0}}
\label{app:odd-dotted-green}

In this subsection we prove the relations
\eqref{eq:paper-odd-dotted-constants} in the dotted sector and the
first-order changes \eqref{eq:paper-odd-undotted-alpha} in the undotted
sector. Both concern the coefficients $\alpha_{\rm g}$ and
$\alpha_{\rm d}$ of the growing power $\omega^{-d/2}$ and the decaying
power $\omega^{(1+d)/2}$ of $Q_{\rm reg}$ in
\eqref{eq:paper-charged-growing-amplitude}, with $d$ replaced by $d+2S$ in
the dotted sector. We read them off from the values of the $v_j$ at
$\omega=0$, regularised by \eqref{eq:paper-regularization}. Because the
exponents depend on $d$, a term $\log\omega$ appears at first order,
and these values then differ from $\alpha_{\rm g}^{(0)}+\delta\alpha_{\rm g}$
and $\alpha_{\rm d}^{(0)}+\delta\alpha_{\rm d}$.

The $v_j$ are the coefficients of $Q_{\rm reg}$ in a basis $N_j$ of
zero-coupling solutions, $N_j=Q_j^{(0)}$ in the undotted sector and
$N_j=G(Q_j^{(0)})$ in the dotted one,
\begin{equation*}
 \vartheta^kQ_{\rm reg}=\sum_{j=1}^3v_j\,\vartheta^kN_j,\qquad
 k=0,1,2.
\end{equation*}
We use the same three equations to define the coefficients of any
function of $\omega$. At $\omega=0$ the zero-coupling solutions have the exponents
$-d/2$, $1$ and $(1+d)/2$ of \eqref{eq:paper-omega-one-indicial}, which
are $0$, $1$ and $1/2$ in the undotted sector and $-3$, $1$ and $7/2$ in
the dotted one. We change to the basis of solutions
$\omega^e\bigl(1+O(\omega)\bigr)$, one for each exponent $e$. The
coefficient along the growing power is then $v_1$ in the undotted sector
and $(4i\dot c_{-1}^{(0)}/3)v_1+(462/5)v_3$ in the dotted one, by
\eqref{eq:paper-odd-dotted-alpha}, and the coefficient along the decaying
power is proportional to $v_2$. For a power $\omega^\mu$ we find the
coefficients along the three basis solutions,
\begin{equation}
 \omega^{\mu-e}\bigl(\ell_e(\mu)+O(\omega)\bigr),\qquad
 \ell_e(\mu):=\prod_{e'\neq e}\frac{\mu-e'}{e-e'},
 \label{eq:paper-charged-indicial}
\end{equation}
since the coefficient of $\omega^{e-k}$ in $\vartheta^k\omega^e$ is a polynomial
of degree $k$ in $e$, and the Lagrange polynomials $\ell_e$ satisfy
$\sum_e\ell_e(\mu)P(e)=P(\mu)$ for every polynomial $P$ of degree at most
two.

At first order the exponent $\rho$ of the growing or decaying power becomes $\rho+\delta\rho$. Since $d+2S=6+\gamma_6(9/2,3,\dot c_{-1}^{(0)})\xi^6$ in
the dotted sector and $d=\gamma_6(9/2,3,\dot c_{-1}^{(0)})\xi^6$ in the
undotted one, $\delta\rho=-\gamma_6(9/2,3,\dot c_{-1}^{(0)})\xi^6/2$ for the
growing power and $\delta\rho=\gamma_6(9/2,3,\dot c_{-1}^{(0)})\xi^6/2$ for the
decaying one. The first-order term of $Q_{\rm reg}$ near $\omega=0$ is
\begin{equation*}
 \bigl(\delta\alpha+\alpha^{(0)}\delta\rho\,\log\omega\bigr)\omega^\rho+\cdots,
\end{equation*}
with $\alpha=\alpha_{\rm g}$ or $\alpha_{\rm d}$, where the dots have
exponents that differ from $\rho$ by positive integers or by
half-integers. As $\omega^\rho\log\omega=\partial_\mu\omega^\mu$
at $\mu=\rho$, we differentiate \eqref{eq:paper-charged-indicial} with
respect to $\mu$ and find its coefficient along the basis solution with
exponent $\rho$, $\log\omega+\ell_\rho'(\rho)$ at order $\omega^0$. By \eqref{eq:paper-charged-indicial}
the dots give no constant term in the four projections below. The regularised value of the coefficient along this
solution is therefore
\begin{equation}
 \delta\alpha+\ell_\rho'(\rho)\,\delta\rho\,\alpha^{(0)},\qquad
 \ell_\rho'(\rho)=\sum_{e\neq\rho}\frac1{\rho-e}.
 \label{eq:paper-charged-exponent-correction}
\end{equation}
\enlargethispage{2\baselineskip}
For the four powers we find
\begin{equation*}
 \setlength{\arraycolsep}{9pt}
 \begin{array}{lcccc}
  & \rho & e\neq\rho & \ell_\rho'(\rho)
  & \dfrac{\ell_\rho'(\rho)\,\delta\rho}{\gamma_6(9/2,3,\dot c_{-1}^{(0)})\xi^6}\\[2pt] \hline
  \text{dotted, growing} & -3 & 1,\ 7/2 & -21/52 & 21/104\\
  \text{dotted, decaying} & 7/2 & -3,\ 1 & 36/65 & 18/65\\
  \text{undotted, growing} & 0 & 1/2,\ 1 & -3 & 3/2\\
  \text{undotted, decaying} & 1/2 & 0,\ 1 & 0 & 0
 \end{array}
\end{equation*}

In the dotted sector
$\delta\alpha_{\rm g}/\alpha_{\rm g}^{(0)}
=\mathcal D_{\rm g}\gamma_6(9/2,3,\dot c_{-1}^{(0)})\xi^6$ and
$\delta\alpha_{\rm d}/\alpha_{\rm d}^{(0)}
=\mathcal D_{\rm d}\gamma_6(9/2,3,\dot c_{-1}^{(0)})\xi^6$ by
\eqref{eq:paper-odd-dotted-D-definition}. With the first two rows,
\eqref{eq:paper-charged-exponent-correction} gives the regularised
coefficients
$\alpha_{\rm g}^{(0)}\bigl(1+\allowbreak(\mathcal D_{\rm g}+21/104)\allowbreak\gamma_6(9/2,3,\dot c_{-1}^{(0)})\xi^6\bigr)$
and
$\alpha_{\rm d}^{(0)}\bigl(1+\allowbreak(\mathcal D_{\rm d}+18/65)\allowbreak\gamma_6(9/2,3,\dot c_{-1}^{(0)})\xi^6\bigr)$,
which are the two lines of \eqref{eq:paper-odd-dotted-constants}. In the
undotted sector, inserting the first-order $\mathbf f$ of
\eqref{eq:paper-odd-first-order-density} into $v_1$ and $v_2$ of
\eqref{eq:paper-geometric-endpoint-coefficients} gives the regularised
values
\begin{equation*}
 \begin{aligned}
 \frac{v_1(0)}{F(1/2)}-1
 &=-\frac{\gamma_6(9/2,3,\dot c_{-1}^{(0)})\xi^6}8
   \int_1^0\bigl(\tilde\lambda_2+2\pi\tilde\lambda_1+\pi^2\tilde\lambda_0\bigr)
   -\frac{ic_{-1}^{(1)}\xi^6}2\int_1^0\bigl(\lambda_2+2\pi\lambda_1
                                           +\pi^2\lambda_0\bigr),\\
 \frac{v_2(0)}{-2\sqrt\pi}-1
 &=-\frac{\gamma_6(9/2,3,\dot c_{-1}^{(0)})\xi^6}8
   \int_1^0\bigl(\tilde\lambda_2-\pi^2\tilde\lambda_0\bigr)
   -\frac{ic_{-1}^{(1)}\xi^6}2\int_1^0\bigl(\lambda_2-\pi^2\lambda_0\bigr),
 \end{aligned}
\end{equation*}
where $F(1/2)$ and $-2\sqrt\pi$ are $\alpha_{\rm g}^{(0)}$ and
$\alpha_{\rm d}^{(0)}$. By \eqref{eq:paper-charged-exponent-correction}
and the last two rows, the left-hand sides are
$\delta\alpha_{\rm g}/\alpha_{\rm g}^{(0)}+(3/2)\gamma_6(9/2,3,\dot c_{-1}^{(0)})\xi^6$
and $\delta\alpha_{\rm d}/\alpha_{\rm d}^{(0)}$ and this gives
\eqref{eq:paper-odd-undotted-alpha}.

\providecommand{\href}[2]{#2}\begingroup\raggedright\endgroup
\end{document}